\documentclass[12pt,a4paper]{article}
\usepackage[T1]{fontenc}
\usepackage{lmodern,amsmath,amssymb,mathtools,booktabs}
\usepackage[text={450pt,650pt},centering]{geometry}
\usepackage{microtype,graphicx,float}
\usepackage[hidelinks]{hyperref}
\usepackage{tikz}
\usetikzlibrary{calc,decorations.pathmorphing,decorations.markings,decorations.pathreplacing}
\tikzset{
 scalar/.style={thick,double},
 fermion/.style={thick,double,dashed},
 gluon/.style={thick,double,decorate,decoration={snake,amplitude=.25mm,segment length=1.25mm,post length=.2mm,pre length=.2mm}},
 hyp scalar/.style={thick},
 hyp fermion/.style={thick,dashed},
 aux/.style={thick,double,dotted},
 induced/.style={thick,double}}
\newcommand{\tins}[1]{%
 \draw[thick,fill=white] (#1) circle[radius=.09cm];
 \draw[thick] ($(#1)+(-.064cm,-.064cm)$)--($(#1)+(.064cm,.064cm)$);
 \draw[thick] ($(#1)+(-.064cm,.064cm)$)--($(#1)+(.064cm,-.064cm)$);}
\newcommand{\vins}[1]{\fill (#1) circle[radius=.045cm];}
\newcommand{\jins}[1]{%
 \draw[thick,fill=white] (#1) circle[radius=.09cm];
 \fill (#1) circle[radius=.03cm];}
\newcommand{\diagramlegend}{%
Single solid and dashed lines are $H$ and $\lambda_{L,R}$, respectively.
Double solid, dashed, wavy and dotted lines are the induced propagators
of $\phi$, $\psi_{L,R}$, $A$ and $D$, not colour double lines. A
circled cross is a stress insertion on $H$ or $\lambda_L$, and a circled
cross at an interaction vertex is the $hA$ or $hAA$ vertex it is
labelled with. A shaded blob is a sum of fundamental loops, given in the
caption. All diagrams include the source placements, reversed
orientations and component weights specified in their captions.
Numbers give the contribution in units of $p_-^4/(12\pi p^2)$ in the
DDR limit, and a number attached to a bracket belongs to that complete
sum.}
\newcommand{\drawExcludeda}{%
\begin{tikzpicture}[font=\scriptsize,every node/.style={inner sep=1pt}]
\path[use as bounding box] (-1.65,-1.60) rectangle(1.65,1.60);
\draw[thick] (0,0) circle(.62);\tins{0,.62}\tins{0,-.62}\vins{.62,0}\draw[aux] (.62,0)--(1.45,0);\node[] at (1.25,0.3) {$D$};
\end{tikzpicture}}

\newcommand{\drawExcludedb}{%
\begin{tikzpicture}[font=\scriptsize,every node/.style={inner sep=1pt}]
\path[use as bounding box] (-1.65,-1.60) rectangle(1.65,1.60);
\draw[thick] (0,0) circle(.62);\tins{0,.62}\tins{0,-.62}\vins{.62,0}\draw[scalar] (.62,0)--(1.45,0);\node[] at (1.25,0.3) {$\phi$};
\end{tikzpicture}}

\newcommand{\drawExcludedc}{%
\begin{tikzpicture}[font=\scriptsize,every node/.style={inner sep=1pt}]
\path[use as bounding box] (-1.65,-1.60) rectangle(1.65,1.60);
\draw[thick] (0,0) circle(.62);\tins{0,.62}\tins{0,-.62}\vins{.62,0}\draw[fermion] (.62,0)--(1.45,0);\node[] at (1.25,0.3) {$\psi_{L,R}$};
\end{tikzpicture}}

\newcommand{\drawExcludedd}{%
\begin{tikzpicture}[font=\scriptsize,every node/.style={inner sep=1pt}]
\path[use as bounding box] (-1.65,-1.60) rectangle(1.65,1.60);
\draw[thick] (0,0) circle(.62);\tins{0,.62}\tins{0,-.62}\vins{.62,0}\draw[gluon] (.62,0)--(1.45,0);\node[] at (1.25,0.3) {$A$};
\end{tikzpicture}}

\newcommand{\drawExcludede}{%
\begin{tikzpicture}[font=\scriptsize,every node/.style={inner sep=1pt}]
\path[use as bounding box] (-1.65,-1.60) rectangle(1.65,1.60);
\draw[thick] (-.8,0) circle(.44);\tins{-.8,.44}
\draw[induced] (-.36,0)--(.55,0);
\draw[induced] (.55,0) to[out=55,in=-55] (1.05,.80) to[out=125,in=125] (.55,0);
\draw[thick,fill=white] (.55,0) circle(.12);
\node at (-.8,-.85) {one leg: $0$};\node at (.75,-.55) {three legs};
\end{tikzpicture}}

\newcommand{\drawExcludedf}{%
\begin{tikzpicture}[font=\scriptsize,every node/.style={inner sep=1pt}]
\path[use as bounding box] (-1.65,-1.60) rectangle(1.65,1.60);
\draw[thick,dotted] (0,0) circle(.8);
\draw[gray] (-.22,.8)--(.22,.8);\draw[gray] (0,.58)--(0,1.02);
\draw[gray] (-.22,-.8)--(.22,-.8);\draw[gray] (0,-.58)--(0,-1.02);
\node at (1.10,0) {$c,\bar c$};
\end{tikzpicture}}

\newcommand{\drawScalarLefta}{%
\begin{tikzpicture}[font=\scriptsize,every node/.style={inner sep=1pt}]
\path[use as bounding box] (-1.65,-1.60) rectangle(1.65,1.60);
\draw[hyp fermion] (45:.82) arc(45:315:.82);
\draw[hyp fermion] (315:.82) arc(315:405:.82);
\draw[scalar] (45:.82)--(315:.82);\vins{45:.82}\vins{315:.82}
\tins{0.0000,0.8200}
\tins{-0.0000,-0.8200}
\node[] at (-1.12,0) {$\lambda_L$};
\node[] at (0.12,0) {$\phi$};
\node[] at (1.17,0) {$\lambda_R$};
\end{tikzpicture}}

\newcommand{\drawScalarLeftb}{%
\begin{tikzpicture}[font=\scriptsize,every node/.style={inner sep=1pt}]
\path[use as bounding box] (-1.65,-1.60) rectangle(1.65,1.60);
\draw[hyp scalar] (0,-.35) ellipse[x radius=.72,y radius=.50];\tins{-.65,-.57}\tins{.65,-.57}\draw[scalar] (0,.15) to[out=40,in=-40] (0,1.1) to[out=140,in=220] (0,.15);\vins{0,.15}\node[] at (1.1,0.2) {$\phi\phi$};
\node[] at (-0.95,-0.35) {$H$};
\end{tikzpicture}}

\newcommand{\drawScalarLeftc}{%
\begin{tikzpicture}[font=\scriptsize,every node/.style={inner sep=1pt}]
\path[use as bounding box] (-1.65,-1.60) rectangle(1.65,1.60);
\draw[hyp scalar] (45:.82) arc(45:315:.82);
\draw[hyp fermion] (315:.82) arc(315:405:.82);
\draw[fermion] (45:.82)--(315:.82);\vins{45:.82}\vins{315:.82}
\tins{0.0000,0.8200}
\tins{-0.0000,-0.8200}
\node[] at (-1.12,0) {$H$};
\node[] at (0.12,0) {$\psi_L$};
\node[] at (1.17,0) {$\lambda_R$};
\end{tikzpicture}}

\newcommand{\drawScalarLeftd}{%
\begin{tikzpicture}[font=\scriptsize,every node/.style={inner sep=1pt}]
\path[use as bounding box] (-1.65,-1.60) rectangle(1.65,1.60);
\coordinate (tL) at (-.57,0.42);\coordinate (tR) at (.57,0.42);\coordinate (tT) at (0,1.22);
\draw[hyp fermion] (tL)--(tT)--(tR);\draw[hyp fermion] (tL)--(tR);\tins{tT}\vins{tL}\vins{tR}
\node[] at (0,0.18) {$\lambda_R$};
\coordinate (bL) at (-.57,-0.42);\coordinate (bR) at (.57,-0.42);\coordinate (bT) at (0,-1.22);
\draw[hyp fermion] (bL)--(bT)--(bR);\draw[hyp fermion] (bL)--(bR);\tins{bT}\vins{bL}\vins{bR}
\node[] at (0,-0.18) {$\lambda_R$};
\draw[scalar] (tL)--(bL);\draw[scalar] (tR)--(bR);
\node[] at (-1.1,0) {$\phi$};
\node[] at (1.1,0) {$\phi$};
\end{tikzpicture}}

\newcommand{\drawScalarLefte}{%
\begin{tikzpicture}[font=\scriptsize,every node/.style={inner sep=1pt}]
\path[use as bounding box] (-1.65,-1.60) rectangle(1.65,1.60);
\coordinate (tL) at (-.57,0.42);\coordinate (tR) at (.57,0.42);\coordinate (tT) at (0,1.22);
\draw[hyp fermion] (tL)--(tT)--(tR);\draw[hyp fermion] (tL)--(tR);\tins{tT}\vins{tL}\vins{tR}
\node[] at (0,0.18) {$\lambda_R$};
\coordinate (bL) at (-.57,-0.42);\coordinate (bR) at (.57,-0.42);\coordinate (bT) at (0,-1.22);
\coordinate (bL) at (0,-0.42);\coordinate (bR) at (0,-0.42);\draw[hyp scalar] (0,-0.82) ellipse[x radius=.50,y radius=.40];\tins{bT}\vins{bL}
\node[] at (0.88,-0.88) {$H$};
\draw[scalar] (tL) to[out=220,in=140] (bL);\draw[scalar] (tR) to[out=-40,in=40] (bR);
\node[] at (-1.1,0) {$\phi$};
\node[] at (1.1,0) {$\phi$};
\end{tikzpicture}}

\newcommand{\drawScalarLeftf}{%
\begin{tikzpicture}[font=\scriptsize,every node/.style={inner sep=1pt}]
\path[use as bounding box] (-1.65,-1.60) rectangle(1.65,1.60);
\coordinate (tL) at (-.57,0.42);\coordinate (tR) at (.57,0.42);\coordinate (tT) at (0,1.22);
\coordinate (tL) at (0,0.42);\coordinate (tR) at (0,0.42);\draw[hyp scalar] (0,0.82) ellipse[x radius=.50,y radius=.40];\tins{tT}\vins{tL}
\node[] at (0.88,0.88) {$H$};
\coordinate (bL) at (-.57,-0.42);\coordinate (bR) at (.57,-0.42);\coordinate (bT) at (0,-1.22);
\coordinate (bL) at (0,-0.42);\coordinate (bR) at (0,-0.42);\draw[hyp scalar] (0,-0.82) ellipse[x radius=.50,y radius=.40];\tins{bT}\vins{bL}
\node[] at (0.88,-0.88) {$H$};
\draw[scalar] (tL) to[out=220,in=140] (bL);\draw[scalar] (tR) to[out=-40,in=40] (bR);
\node[] at (-1.1,0) {$\phi$};
\node[] at (1.1,0) {$\phi$};
\end{tikzpicture}}

\newcommand{\drawScalarLeftg}{%
\begin{tikzpicture}[font=\scriptsize,every node/.style={inner sep=1pt}]
\path[use as bounding box] (-1.65,-1.60) rectangle(1.65,1.60);
\coordinate (tL) at (-.57,0.42);\coordinate (tR) at (.57,0.42);\coordinate (tT) at (0,1.22);
\draw[hyp scalar] (tL)--(tT)--(tR);\draw[hyp fermion] (tL)--(tR);\tins{tT}\vins{tL}\vins{tR}
\node[] at (0,0.18) {$\lambda_R$};
\coordinate (bL) at (-.57,-0.42);\coordinate (bR) at (.57,-0.42);\coordinate (bT) at (0,-1.22);
\draw[hyp scalar] (bL)--(bT)--(bR);\draw[hyp fermion] (bL)--(bR);\tins{bT}\vins{bL}\vins{bR}
\node[] at (0,-0.18) {$\lambda_R$};
\draw[fermion] (tL)--(bL);\draw[fermion] (tR)--(bR);
\node[] at (-1.1,0) {$\psi_L$};
\node[] at (1.1,0) {$\psi_L$};
\end{tikzpicture}}

\newcommand{\drawRighta}{%
\begin{tikzpicture}[font=\scriptsize,every node/.style={inner sep=1pt}]
\path[use as bounding box] (-1.65,-1.60) rectangle(1.65,1.60);
\draw[hyp fermion] (45:.82) arc(45:315:.82);
\draw[hyp scalar] (315:.82) arc(315:405:.82);
\draw[fermion] (45:.82)--(315:.82);\vins{45:.82}\vins{315:.82}
\tins{0.0000,0.8200}
\tins{-0.0000,-0.8200}
\node[] at (-1.12,0) {$\lambda_L$};
\node[] at (0.12,0) {$\psi_R$};
\node[] at (1.17,0) {$H$};
\end{tikzpicture}}

\newcommand{\drawRightb}{%
\begin{tikzpicture}[font=\scriptsize,every node/.style={inner sep=1pt}]
\path[use as bounding box] (-1.65,-1.60) rectangle(1.65,1.60);
\draw[hyp scalar] (45:.82) arc(45:315:.82);
\draw[hyp fermion] (315:.82) arc(315:405:.82);
\draw[fermion] (45:.82)--(315:.82);\vins{45:.82}\vins{315:.82}
\tins{0.0000,0.8200}
\tins{-0.0000,-0.8200}
\node[] at (-1.12,0) {$H$};
\node[] at (0.12,0) {$\psi_R$};
\node[] at (1.17,0) {$\lambda_L$};
\end{tikzpicture}}

\newcommand{\drawRightc}{%
\begin{tikzpicture}[font=\scriptsize,every node/.style={inner sep=1pt}]
\path[use as bounding box] (-1.65,-1.60) rectangle(1.65,1.60);
\draw[hyp fermion] (45:.82) arc(45:315:.82);
\draw[hyp scalar] (315:.82) arc(315:405:.82);
\draw[fermion] (45:.82)--(315:.82);\vins{45:.82}\vins{315:.82}
\tins{-0.8200,0.0000}
\tins{0.8200,0.0000}
\node[] at (-1.12,0) {$\lambda_L$};
\node[] at (0.12,0) {$\psi_R$};
\node[] at (1.17,0) {$H$};
\end{tikzpicture}}

\newcommand{\drawRightd}{%
\begin{tikzpicture}[font=\scriptsize,every node/.style={inner sep=1pt}]
\path[use as bounding box] (-1.65,-1.60) rectangle(1.65,1.60);
\coordinate (tL) at (-.57,0.42);\coordinate (tR) at (.57,0.42);\coordinate (tT) at (0,1.22);
\draw[hyp fermion] (tL)--(tT)--(tR);\draw[hyp scalar] (tL)--(tR);\tins{tT}\vins{tL}\vins{tR}
\node[] at (0,0.18) {$H$};
\coordinate (bL) at (-.57,-0.42);\coordinate (bR) at (.57,-0.42);\coordinate (bT) at (0,-1.22);
\draw[hyp fermion] (bL)--(bT)--(bR);\draw[hyp scalar] (bL)--(bR);\tins{bT}\vins{bL}\vins{bR}
\node[] at (0,-0.18) {$H$};
\draw[fermion] (tL)--(bL);\draw[fermion] (tR)--(bR);
\node[] at (-1.1,0) {$\psi_R$};
\node[] at (1.1,0) {$\psi_R$};
\end{tikzpicture}}

\newcommand{\drawRighte}{%
\begin{tikzpicture}[font=\scriptsize,every node/.style={inner sep=1pt}]
\path[use as bounding box] (-1.65,-1.60) rectangle(1.65,1.60);
\coordinate (tL) at (-.57,0.42);\coordinate (tR) at (.57,0.42);\coordinate (tT) at (0,1.22);
\draw[hyp scalar] (tL)--(tT)--(tR);\draw[hyp fermion] (tL)--(tR);\tins{tT}\vins{tL}\vins{tR}
\node[] at (0,0.18) {$\lambda_L$};
\coordinate (bL) at (-.57,-0.42);\coordinate (bR) at (.57,-0.42);\coordinate (bT) at (0,-1.22);
\draw[hyp scalar] (bL)--(bT)--(bR);\draw[hyp fermion] (bL)--(bR);\tins{bT}\vins{bL}\vins{bR}
\node[] at (0,-0.18) {$\lambda_L$};
\draw[fermion] (tL)--(bL);\draw[fermion] (tR)--(bR);
\node[] at (-1.1,0) {$\psi_R$};
\node[] at (1.1,0) {$\psi_R$};
\end{tikzpicture}}

\newcommand{\drawRightf}{%
\begin{tikzpicture}[font=\scriptsize,every node/.style={inner sep=1pt}]
\path[use as bounding box] (-1.65,-1.60) rectangle(1.65,1.60);
\coordinate (tL) at (-.57,0.42);\coordinate (tR) at (.57,0.42);\coordinate (tT) at (0,1.22);
\draw[hyp fermion] (tL)--(tT)--(tR);\draw[hyp scalar] (tL)--(tR);\tins{tT}\vins{tL}\vins{tR}
\node[] at (0,0.18) {$H$};
\coordinate (bL) at (-.57,-0.42);\coordinate (bR) at (.57,-0.42);\coordinate (bT) at (0,-1.22);
\draw[hyp scalar] (bL)--(bT)--(bR);\draw[hyp fermion] (bL)--(bR);\tins{bT}\vins{bL}\vins{bR}
\node[] at (0,-0.18) {$\lambda_L$};
\draw[fermion] (tL)--(bL);\draw[fermion] (tR)--(bR);
\node[] at (-1.1,0) {$\psi_R$};
\node[] at (1.1,0) {$\psi_R$};
\end{tikzpicture}}

\newcommand{\drawGaugeTwoa}{%
\begin{tikzpicture}[font=\scriptsize,every node/.style={inner sep=1pt}]
\path[use as bounding box] (-1.65,-1.60) rectangle(1.65,1.60);
\draw[gluon] (-1.25,-.40)--(-.55,-.40);\draw[gluon] (.55,-.40)--(1.25,-.40);\draw[hyp scalar] (-.55,-.40)--(0,.65)--(.55,-.40);\draw[hyp scalar] (-.55,-.40)--(.55,-.40);\tins{0,.65}\vins{-.55,-.40}\vins{.55,-.40}\node[] at (-1.3,-0.73) {$A$};
\node[] at (1.3,-0.73) {$A$};
\end{tikzpicture}}

\newcommand{\drawGaugeTwob}{%
\begin{tikzpicture}[font=\scriptsize,every node/.style={inner sep=1pt}]
\path[use as bounding box] (-1.65,-1.60) rectangle(1.65,1.60);
\draw[gluon] (-1.25,-.40)--(0,-.40)--(1.25,-.40);\draw[hyp scalar] (0,.15) ellipse[x radius=.55,y radius=.55];\tins{0,.70}\vins{0,-.40}\node[] at (0,-0.72) {$AA$};
\node[] at (-1.3,-0.73) {$A$};
\node[] at (1.3,-0.73) {$A$};
\end{tikzpicture}}

\newcommand{\drawGaugeTwoc}{%
\begin{tikzpicture}[font=\scriptsize,every node/.style={inner sep=1pt}]
\path[use as bounding box] (-1.65,-1.60) rectangle(1.65,1.60);
\draw[gluon] (-1.25,-.40)--(-.55,-.40);\draw[gluon] (.55,-.40)--(1.25,-.40);\draw[hyp scalar] (-.55,-.40) to[out=65,in=115] (.55,-.40);\draw[hyp scalar] (-.55,-.40) to[out=-65,in=-115] (.55,-.40);\tins{-.55,-.40}\vins{.55,-.40}\node[] at (-0.72,0.35) {$hA$};
\node[] at (-1.3,-0.73) {$A$};
\node[] at (1.3,-0.73) {$A$};
\end{tikzpicture}}

\newcommand{\drawGaugeTwod}{%
\begin{tikzpicture}[font=\scriptsize,every node/.style={inner sep=1pt}]
\path[use as bounding box] (-1.65,-1.60) rectangle(1.65,1.60);
\draw[gluon] (-1.25,-.40)--(-.55,-.40);\draw[gluon] (.55,-.40)--(1.25,-.40);\draw[hyp fermion] (-.55,-.40)--(0,.65)--(.55,-.40);\draw[hyp fermion] (-.55,-.40)--(.55,-.40);\tins{0,.65}\vins{-.55,-.40}\vins{.55,-.40}\node[] at (-1.3,-0.73) {$A$};
\node[] at (1.3,-0.73) {$A$};
\end{tikzpicture}}

\newcommand{\drawGaugeTwoe}{%
\begin{tikzpicture}[font=\scriptsize,every node/.style={inner sep=1pt}]
\path[use as bounding box] (-1.65,-1.60) rectangle(1.65,1.60);
\draw[gluon] (-1.25,-.40)--(-.55,-.40);\draw[gluon] (.55,-.40)--(1.25,-.40);\draw[hyp fermion] (-.55,-.40) to[out=65,in=115] (.55,-.40);\draw[hyp fermion] (-.55,-.40) to[out=-65,in=-115] (.55,-.40);\tins{-.55,-.40}\vins{.55,-.40}\node[] at (-0.72,0.35) {$hA$};
\node[] at (-1.3,-0.73) {$A$};
\node[] at (1.3,-0.73) {$A$};
\end{tikzpicture}}

\newcommand{\drawGaugeTwof}{%
\begin{tikzpicture}[font=\scriptsize,every node/.style={inner sep=1pt}]
\path[use as bounding box] (-1.65,-1.60) rectangle(1.65,1.60);
\draw[gluon] (0,1) to[out=200,in=160] (0,-1);
\draw[gluon] (0,1) to[out=-20,in=20] (0,-1);
\draw[thick,fill=black!20] (0,1) circle(.15);
\draw[thick,fill=black!20] (0,-1) circle(.15);
\draw[->] (0,1.55)--(0,1.17);\draw[->] (0,-1.55)--(0,-1.17);
\node at (.48,1.14) {$K_h$};\node at (.48,-1.14) {$K_h$};
\node at (-1.14,0) {$A$};\node at (1.14,0) {$A$};
\end{tikzpicture}}

\newcommand{\drawGaugeOnea}{%
\begin{tikzpicture}[font=\scriptsize,every node/.style={inner sep=1pt}]
\path[use as bounding box] (-1.65,-1.60) rectangle(1.65,1.60);
\draw[hyp scalar] (45:.82) arc(45:315:.82);
\draw[hyp scalar] (315:.82) arc(315:405:.82);
\draw[gluon] (45:.82)--(315:.82);\vins{45:.82}\vins{315:.82}
\tins{0.0000,0.8200}
\tins{-0.0000,-0.8200}
\node[] at (-1.12,0) {$H$};
\node[] at (0.12,0) {$A$};
\end{tikzpicture}}

\newcommand{\drawGaugeOneb}{%
\begin{tikzpicture}[font=\scriptsize,every node/.style={inner sep=1pt}]
\path[use as bounding box] (-1.65,-1.60) rectangle(1.65,1.60);
\draw[hyp scalar] (45:.82) arc(45:315:.82);
\draw[hyp scalar] (315:.82) arc(315:405:.82);
\draw[gluon] (45:.82)--(315:.82);\vins{45:.82}\vins{315:.82}
\tins{-0.8200,0.0000}
\tins{0.8200,0.0000}
\node[] at (-1.12,0) {$H$};
\node[] at (0.12,0) {$A$};
\end{tikzpicture}}

\newcommand{\drawGaugeOnec}{%
\begin{tikzpicture}[font=\scriptsize,every node/.style={inner sep=1pt}]
\path[use as bounding box] (-1.65,-1.60) rectangle(1.65,1.60);
\draw[hyp fermion] (45:.82) arc(45:315:.82);
\draw[hyp fermion] (315:.82) arc(315:405:.82);
\draw[gluon] (45:.82)--(315:.82);\vins{45:.82}\vins{315:.82}
\tins{-0.8200,0.0000}
\tins{0.8200,0.0000}
\node[] at (-1.12,0) {$\lambda_L$};
\node[] at (0.12,0) {$A$};
\end{tikzpicture}}

\newcommand{\drawGaugeOned}{%
\begin{tikzpicture}[font=\scriptsize,every node/.style={inner sep=1pt}]
\path[use as bounding box] (-1.65,-1.60) rectangle(1.65,1.60);
\draw[hyp scalar] (-.72,-.45)--(.72,-.45)--(0,.85)--cycle;\draw[gluon] (-.72,-.45) to[out=-65,in=-115] (.72,-.45);\tins{0,.85}\vins{.72,-.45}\tins{-.72,-.45}\node[] at (-1.06,-0.58) {$hA$};
\node[] at (1.0,-0.58) {$A$};
\node[] at (0,-1.05) {$A$};
\end{tikzpicture}}

\newcommand{\drawGaugeOnee}{%
\begin{tikzpicture}[font=\scriptsize,every node/.style={inner sep=1pt}]
\path[use as bounding box] (-1.65,-1.60) rectangle(1.65,1.60);
\draw[hyp fermion] (-.72,-.45)--(.72,-.45)--(0,.85)--cycle;\draw[gluon] (-.72,-.45) to[out=-65,in=-115] (.72,-.45);\tins{0,.85}\vins{.72,-.45}\tins{-.72,-.45}\node[] at (-1.06,-0.58) {$hA$};
\node[] at (1.0,-0.58) {$A$};
\node[] at (0,-1.05) {$A$};
\end{tikzpicture}}

\newcommand{\drawGaugeOnef}{%
\begin{tikzpicture}[font=\scriptsize,every node/.style={inner sep=1pt}]
\path[use as bounding box] (-1.65,-1.60) rectangle(1.65,1.60);
\draw[hyp scalar] (0,0) circle(.80);\draw[gluon] (-.8,0)--(.8,0);\tins{-.8,0}\tins{.8,0}\node[] at (-1.1,0.25) {$hA$};
\node[] at (1.1,0.25) {$hA$};
\end{tikzpicture}}

\newcommand{\drawGaugeOneg}{%
\begin{tikzpicture}[font=\scriptsize,every node/.style={inner sep=1pt}]
\path[use as bounding box] (-1.65,-1.60) rectangle(1.65,1.60);
\draw[hyp scalar] (0,-.35) ellipse[x radius=.72,y radius=.50];\tins{0,-.85}\draw[gluon] (0,.15) to[out=40,in=-40] (0,1.1) to[out=140,in=220] (0,.15);\tins{0,.15}\node[] at (1.0,0.2) {$hAA$};
\node[] at (-0.95,-0.35) {$H$};
\end{tikzpicture}}

\newcommand{\drawGaugeOneh}{%
\begin{tikzpicture}[font=\scriptsize,every node/.style={inner sep=1pt}]
\path[use as bounding box] (-1.65,-1.60) rectangle(1.65,1.60);
\draw[hyp scalar] (0,-.35) ellipse[x radius=.72,y radius=.50];\tins{-.65,-.57}\tins{.65,-.57}\draw[gluon] (0,.15) to[out=40,in=-40] (0,1.1) to[out=140,in=220] (0,.15);\vins{0,.15}\node[] at (1.1,0.2) {$AA$};
\node[] at (-0.95,-0.35) {$H$};
\end{tikzpicture}}

\newcommand{\drawAuxa}{%
\begin{tikzpicture}[font=\scriptsize,every node/.style={inner sep=1pt}]
\path[use as bounding box] (-1.65,-1.60) rectangle(1.65,1.60);
\draw[hyp scalar] (45:.82) arc(45:315:.82);
\draw[hyp scalar] (315:.82) arc(315:405:.82);
\draw[aux] (45:.82)--(315:.82);\vins{45:.82}\vins{315:.82}
\tins{0.0000,0.8200}
\tins{-0.0000,-0.8200}
\node[] at (-1.12,0) {$H$};
\node[] at (0.12,0) {$D$};
\end{tikzpicture}}

\newcommand{\drawAuxb}{%
\begin{tikzpicture}[font=\scriptsize,every node/.style={inner sep=1pt}]
\path[use as bounding box] (-1.65,-1.60) rectangle(1.65,1.60);
\draw[hyp scalar] (45:.82) arc(45:315:.82);
\draw[hyp scalar] (315:.82) arc(315:405:.82);
\draw[aux] (45:.82)--(315:.82);\vins{45:.82}\vins{315:.82}
\tins{-0.8200,0.0000}
\tins{0.8200,0.0000}
\node[] at (-1.12,0) {$H$};
\node[] at (0.12,0) {$D$};
\end{tikzpicture}}

\newcommand{\drawAuxc}{%
\begin{tikzpicture}[font=\scriptsize,every node/.style={inner sep=1pt}]
\path[use as bounding box] (-1.65,-1.60) rectangle(1.65,1.60);
\coordinate (tL) at (-.57,0.42);\coordinate (tR) at (.57,0.42);\coordinate (tT) at (0,1.22);
\draw[hyp scalar] (tL)--(tT)--(tR);\draw[hyp scalar] (tL)--(tR);\tins{tT}\vins{tL}\vins{tR}
\node[] at (0,0.18) {$H$};
\coordinate (bL) at (-.57,-0.42);\coordinate (bR) at (.57,-0.42);\coordinate (bT) at (0,-1.22);
\draw[hyp scalar] (bL)--(bT)--(bR);\draw[hyp scalar] (bL)--(bR);\tins{bT}\vins{bL}\vins{bR}
\node[] at (0,-0.18) {$H$};
\draw[aux] (tL)--(bL);\draw[aux] (tR)--(bR);
\node[] at (-1.1,0) {$D$};
\node[] at (1.1,0) {$D$};
\end{tikzpicture}}

\newcommand{\drawFreea}{%
\begin{tikzpicture}[font=\scriptsize,every node/.style={inner sep=1pt}]
\path[use as bounding box] (-1.65,-1.60) rectangle(1.65,1.60);
\draw[hyp scalar] (0,0) circle(.82);\tins{0,.82}\tins{0,-.82}
\node[] at (-1.15,0) {$H$};
\node[] at (0.25,0.98) {$\mathcal T$};
\node[] at (0.25,-0.98) {$\mathcal T$};
\end{tikzpicture}}

\newcommand{\drawFreeb}{%
\begin{tikzpicture}[font=\scriptsize,every node/.style={inner sep=1pt}]
\path[use as bounding box] (-1.65,-1.60) rectangle(1.65,1.60);
\draw[hyp fermion] (0,0) circle(.82);\tins{0,.82}\tins{0,-.82}
\node[] at (-1.15,0) {$\lambda_L$};
\node[] at (0.25,0.98) {$\mathcal T$};
\node[] at (0.25,-0.98) {$\mathcal T$};
\end{tikzpicture}}

\newcommand{\smallgraph}[1]{\vcenter{\hbox{\resizebox{1.02cm}{!}{#1}}}}

\newcommand{\overviewRighta}{%
\begin{tikzpicture}[font=\scriptsize,every node/.style={inner sep=1pt}]
\path[use as bounding box] (-1.05,-1.30) rectangle(1.05,1.30);
\draw[hyp fermion] (45:.82) arc(45:315:.82);
\draw[hyp scalar] (315:.82) arc(315:405:.82);
\draw[fermion] (45:.82)--(315:.82);\vins{45:.82}\vins{315:.82}
\tins{0.0000,0.8200}
\tins{-0.0000,-0.8200}
\end{tikzpicture}}

\newcommand{\overviewRightb}{%
\begin{tikzpicture}[font=\scriptsize,every node/.style={inner sep=1pt}]
\path[use as bounding box] (-1.05,-1.30) rectangle(1.05,1.30);
\draw[hyp scalar] (45:.82) arc(45:315:.82);
\draw[hyp fermion] (315:.82) arc(315:405:.82);
\draw[fermion] (45:.82)--(315:.82);\vins{45:.82}\vins{315:.82}
\tins{0.0000,0.8200}
\tins{-0.0000,-0.8200}
\end{tikzpicture}}

\newcommand{\overviewRightc}{%
\begin{tikzpicture}[font=\scriptsize,every node/.style={inner sep=1pt}]
\path[use as bounding box] (-1.05,-1.30) rectangle(1.05,1.30);
\draw[hyp fermion] (45:.82) arc(45:315:.82);
\draw[hyp scalar] (315:.82) arc(315:405:.82);
\draw[fermion] (45:.82)--(315:.82);\vins{45:.82}\vins{315:.82}
\tins{-0.8200,0.0000}
\tins{0.8200,0.0000}
\end{tikzpicture}}

\newcommand{\overviewRightd}{%
\begin{tikzpicture}[font=\scriptsize,every node/.style={inner sep=1pt}]
\path[use as bounding box] (-1.05,-1.30) rectangle(1.05,1.30);
\coordinate (tL) at (-.57,0.42);\coordinate (tR) at (.57,0.42);\coordinate (tT) at (0,1.22);
\draw[hyp fermion] (tL)--(tT)--(tR);\draw[hyp scalar] (tL)--(tR);\tins{tT}\vins{tL}\vins{tR}

\coordinate (bL) at (-.57,-0.42);\coordinate (bR) at (.57,-0.42);\coordinate (bT) at (0,-1.22);
\draw[hyp fermion] (bL)--(bT)--(bR);\draw[hyp scalar] (bL)--(bR);\tins{bT}\vins{bL}\vins{bR}

\draw[fermion] (tL)--(bL);\draw[fermion] (tR)--(bR);
\end{tikzpicture}}

\newcommand{\overviewRighte}{%
\begin{tikzpicture}[font=\scriptsize,every node/.style={inner sep=1pt}]
\path[use as bounding box] (-1.05,-1.30) rectangle(1.05,1.30);
\coordinate (tL) at (-.57,0.42);\coordinate (tR) at (.57,0.42);\coordinate (tT) at (0,1.22);
\draw[hyp scalar] (tL)--(tT)--(tR);\draw[hyp fermion] (tL)--(tR);\tins{tT}\vins{tL}\vins{tR}

\coordinate (bL) at (-.57,-0.42);\coordinate (bR) at (.57,-0.42);\coordinate (bT) at (0,-1.22);
\draw[hyp scalar] (bL)--(bT)--(bR);\draw[hyp fermion] (bL)--(bR);\tins{bT}\vins{bL}\vins{bR}

\draw[fermion] (tL)--(bL);\draw[fermion] (tR)--(bR);
\end{tikzpicture}}

\newcommand{\overviewRightf}{%
\begin{tikzpicture}[font=\scriptsize,every node/.style={inner sep=1pt}]
\path[use as bounding box] (-1.05,-1.30) rectangle(1.05,1.30);
\coordinate (tL) at (-.57,0.42);\coordinate (tR) at (.57,0.42);\coordinate (tT) at (0,1.22);
\draw[hyp fermion] (tL)--(tT)--(tR);\draw[hyp scalar] (tL)--(tR);\tins{tT}\vins{tL}\vins{tR}

\coordinate (bL) at (-.57,-0.42);\coordinate (bR) at (.57,-0.42);\coordinate (bT) at (0,-1.22);
\draw[hyp scalar] (bL)--(bT)--(bR);\draw[hyp fermion] (bL)--(bR);\tins{bT}\vins{bL}\vins{bR}

\draw[fermion] (tL)--(bL);\draw[fermion] (tR)--(bR);
\end{tikzpicture}}

\newcommand{\overviewCurrenta}{%
\begin{tikzpicture}[font=\scriptsize,every node/.style={inner sep=1pt}]
\path[use as bounding box] (-1.05,-1.30) rectangle(1.05,1.30);
\draw[hyp fermion] (45:.82) arc(45:315:.82);
\draw[hyp scalar] (315:.82) arc(315:405:.82);
\draw[fermion] (45:.82)--(315:.82);\vins{45:.82}\vins{315:.82}
\jins{0.0000,0.8200}
\jins{-0.0000,-0.8200}
\end{tikzpicture}}

\newcommand{\overviewCurrentb}{%
\begin{tikzpicture}[font=\scriptsize,every node/.style={inner sep=1pt}]
\path[use as bounding box] (-1.05,-1.30) rectangle(1.05,1.30);
\coordinate (tL) at (-.57,0.42);\coordinate (tR) at (.57,0.42);\coordinate (tT) at (0,1.22);
\draw[hyp fermion] (tL)--(tT)--(tR);\draw[hyp scalar] (tL)--(tR);\jins{tT}\vins{tL}\vins{tR}
\coordinate (bL) at (-.57,-0.42);\coordinate (bR) at (.57,-0.42);\coordinate (bT) at (0,-1.22);
\draw[hyp fermion] (bL)--(bT)--(bR);\draw[hyp scalar] (bL)--(bR);\jins{bT}\vins{bL}\vins{bR}
\draw[fermion] (tL)--(bL);\draw[fermion] (tR)--(bR);
\end{tikzpicture}}

\newcommand{\overviewGaugeTwof}{%
\begin{tikzpicture}[font=\scriptsize,every node/.style={inner sep=1pt}]
\path[use as bounding box] (-1.05,-1.30) rectangle(1.05,1.30);
\draw[gluon] (0,1) to[out=200,in=160] (0,-1);
\draw[gluon] (0,1) to[out=-20,in=20] (0,-1);
\draw[thick,fill=black!20] (0,1) circle(.15);
\draw[thick,fill=black!20] (0,-1) circle(.15);
\draw[->] (0,1.55)--(0,1.17);\draw[->] (0,-1.55)--(0,-1.17);
\end{tikzpicture}}

\newcommand{\overviewGaugeOnea}{%
\begin{tikzpicture}[font=\scriptsize,every node/.style={inner sep=1pt}]
\path[use as bounding box] (-1.05,-1.30) rectangle(1.05,1.30);
\draw[hyp scalar] (45:.82) arc(45:315:.82);
\draw[hyp scalar] (315:.82) arc(315:405:.82);
\draw[gluon] (45:.82)--(315:.82);\vins{45:.82}\vins{315:.82}
\tins{0.0000,0.8200}
\tins{-0.0000,-0.8200}
\end{tikzpicture}}

\newcommand{\overviewGaugeOneb}{%
\begin{tikzpicture}[font=\scriptsize,every node/.style={inner sep=1pt}]
\path[use as bounding box] (-1.05,-1.30) rectangle(1.05,1.30);
\draw[hyp scalar] (45:.82) arc(45:315:.82);
\draw[hyp scalar] (315:.82) arc(315:405:.82);
\draw[gluon] (45:.82)--(315:.82);\vins{45:.82}\vins{315:.82}
\tins{-0.8200,0.0000}
\tins{0.8200,0.0000}
\end{tikzpicture}}

\newcommand{\overviewGaugeOned}{%
\begin{tikzpicture}[font=\scriptsize,every node/.style={inner sep=1pt}]
\path[use as bounding box] (-1.05,-1.30) rectangle(1.05,1.30);
\draw[hyp scalar] (-.72,-.45)--(.72,-.45)--(0,.85)--cycle;\draw[gluon] (-.72,-.45) to[out=-65,in=-115] (.72,-.45);\tins{0,.85}\vins{.72,-.45}\tins{-.72,-.45}
\end{tikzpicture}}

\newcommand{\overviewGaugeOnee}{%
\begin{tikzpicture}[font=\scriptsize,every node/.style={inner sep=1pt}]
\path[use as bounding box] (-1.05,-1.30) rectangle(1.05,1.30);
\draw[hyp fermion] (-.72,-.45)--(.72,-.45)--(0,.85)--cycle;\draw[gluon] (-.72,-.45) to[out=-65,in=-115] (.72,-.45);\tins{0,.85}\vins{.72,-.45}\tins{-.72,-.45}
\end{tikzpicture}}

\newcommand{\overviewAuxa}{%
\begin{tikzpicture}[font=\scriptsize,every node/.style={inner sep=1pt}]
\path[use as bounding box] (-1.05,-1.30) rectangle(1.05,1.30);
\draw[hyp scalar] (45:.82) arc(45:315:.82);
\draw[hyp scalar] (315:.82) arc(315:405:.82);
\draw[aux] (45:.82)--(315:.82);\vins{45:.82}\vins{315:.82}
\tins{0.0000,0.8200}
\tins{-0.0000,-0.8200}
\end{tikzpicture}}

\newcommand{\overviewAuxb}{%
\begin{tikzpicture}[font=\scriptsize,every node/.style={inner sep=1pt}]
\path[use as bounding box] (-1.05,-1.30) rectangle(1.05,1.30);
\draw[hyp scalar] (45:.82) arc(45:315:.82);
\draw[hyp scalar] (315:.82) arc(315:405:.82);
\draw[aux] (45:.82)--(315:.82);\vins{45:.82}\vins{315:.82}
\tins{-0.8200,0.0000}
\tins{0.8200,0.0000}
\end{tikzpicture}}

\newcommand{\overviewAuxc}{%
\begin{tikzpicture}[font=\scriptsize,every node/.style={inner sep=1pt}]
\path[use as bounding box] (-1.05,-1.30) rectangle(1.05,1.30);
\coordinate (tL) at (-.57,0.42);\coordinate (tR) at (.57,0.42);\coordinate (tT) at (0,1.22);
\draw[hyp scalar] (tL)--(tT)--(tR);\draw[hyp scalar] (tL)--(tR);\tins{tT}\vins{tL}\vins{tR}

\coordinate (bL) at (-.57,-0.42);\coordinate (bR) at (.57,-0.42);\coordinate (bT) at (0,-1.22);
\draw[hyp scalar] (bL)--(bT)--(bR);\draw[hyp scalar] (bL)--(bR);\tins{bT}\vins{bL}\vins{bR}

\draw[aux] (tL)--(bL);\draw[aux] (tR)--(bR);
\end{tikzpicture}}

\newcommand{\overviewFreea}{%
\begin{tikzpicture}[font=\scriptsize,every node/.style={inner sep=1pt}]
\path[use as bounding box] (-1.05,-1.30) rectangle(1.05,1.30);
\draw[hyp scalar] (0,0) circle(.82);\tins{0,.82}\tins{0,-.82}
\end{tikzpicture}}

\newcommand{\overviewFreeb}{%
\begin{tikzpicture}[font=\scriptsize,every node/.style={inner sep=1pt}]
\path[use as bounding box] (-1.05,-1.30) rectangle(1.05,1.30);
\draw[hyp fermion] (0,0) circle(.82);\tins{0,.82}\tins{0,-.82}
\end{tikzpicture}}
\newcommand{\paperauthor}{Bogdan Stefa\'nski, jr.}
\hypersetup{pdftitle={Central charge of the induced gauge theory for the Higgs-branch CFT2},
  pdfauthor={Bogdan Stefa\'nski, jr.}}
\allowdisplaybreaks[2]
\numberwithin{equation}{section}

\newcommand{\tr}{\operatorname{tr}}
\newcommand{\Tr}{\operatorname{Tr}}
\newcommand{\Nc}{N_c}
\newcommand{\Nf}{N_f}
\newcommand{\dd}{\mathrm{d}}
\newcommand{\ii}{\mathrm{i}}
\newcommand{\eps}{\epsilon}
\newcommand{\om}{\omega}
\newcommand{\MS}{\operatorname{MS}}
\newcommand{\stressfactor}{\frac{p_-^4}{12\pi p^2}}
\newcommand{\ip}[2]{\int\!\frac{\dd^{#1}#2}{(2\pi)^{#1}}}

\begin{document}
\thispagestyle{empty}
\vspace*{2em}
\begin{center}
  \textbf{\Large\mathversion{bold}
  Central charge of the induced gauge theory \\[.5cm] for the Higgs-branch $\mathrm{CFT}_2$}

  \vspace{2em}
  \textrm{\large \paperauthor}

  \vspace{4em}
  \begingroup\itshape
  Centre for Mathematics Innovation,\\
  City St George's, University of London,\\
  Northampton Square, EC1V\,0HB, London, UK
  \par\endgroup

  \vspace{1em}
  \texttt{bogdan.stefanski.1@citystgeorges.ac.uk}
\end{center}
\vspace{3em}

\begin{abstract}\noindent
Witten's induced gauge theory describes the Higgs-branch
$\mathrm{CFT}_2$ of the two-dimensional $\mathcal N=(4,4)$ $U(\Nc)$
theory with $\Nf$ fundamental hypermultiplets and one adjoint
hypermultiplet. We calculate the central charge of this CFT from the
two-point function of its stress tensor, at fixed $\Nc$ and large
$\Nf$, and find $c_L=c_R=6\Nc\Nf+O(\Nc^3/\Nf)$. Since the vector
multiplet has no bare kinetic term, it has no stress tensor of its
own, but its induced exchanges give $-6\Nc^2$ and cancel the
contribution of the free adjoint hypermultiplet, so that $c$ counts the
dimension of the Higgs branch, as expected. While induced propagators
vanish in the two-dimensional limit, the exchanges survive because the
infrared poles of soft fundamental scalars compensate for the vanishing
propagators. Ward identities on matter lines show that the stress
tensor needs neither a finite renormalisation nor a finite improvement,
so the coefficient of its two-point function is the central charge.
The result agrees with $c=6k$, the relation that small $\mathcal N=4$
superconformal symmetry requires, where $k$ is the R-current level that
we derived recently with the same perturbative BRST methods.
\end{abstract}

\newpage
{\setcounter{tocdepth}{2}\footnotesize\tableofcontents}
\newpage

\section{Introduction}

Witten proposed that the Higgs-branch $\mathrm{CFT}_2$ of the
two-dimensional $\mathcal N=(4,4)$ $U(\Nc)$ gauge theory with $\Nf$
fundamental hypermultiplets and one adjoint hypermultiplet could be
described by an induced gauge theory~\cite{Witten97}. In the infrared
(IR) the vector multiplet has no bare kinetic term, and away from the
origin of the Higgs branch integrating it out imposes the D- and F-term
constraints and gives the ADHM sigma model.
If instead we integrate out the fundamental hypermultiplets, their
loops give the vector multiplet nonlocal kinetic terms and
interactions,\footnote{Matter loops also induce gauge kinetic terms in
QED$_3$ at large $\Nf$~\cite{ChesterPufu}, and gauge and gaugino
propagators in supersymmetric examples~\cite{BenvenutiKhachatryan}.}
and the theory acquires a $1/\Nf$ expansion in which its quantum
dynamics can be calculated directly. The BRST quantisation of this
induced theory and its double dimensional regularisation (DDR) were
developed in~\cite{BRST}, and the level of the left-moving $SU(2)$
R-current was calculated in~\cite{CurrentCalculation}. In this paper we
calculate the central charge.

The gauge theory describes $\Nc$ D1-branes and $\Nf$ D5-branes wrapped
on $T^4$, when the $T^4$ is decompactified so that the 5--5 strings
decouple. At a particular point of its moduli space, where the Ramond--Ramond
moduli vanish, the D1--D5 CFT is a sigma model on the moduli space of $\Nc$ instantons of $U(\Nf)$ on $T^4$~\cite{Dijkgraaf:1998gf}, and in the
decompactification limit it can be identified, for $\Nf>1$, with the Higgs-branch CFT of
the gauge theory~\cite{AharonyUrbach}. The sigma model is singular
where an instanton shrinks to zero size. There the Higgs branch meets
the Coulomb branch, and the CFT develops a semi-infinite
throat~\cite{Witten97,Diaconescu:1997gu,Seiberg:1999xz,Aharony:1999dw}.
Witten's induced theory describes the Higgs-branch CFT near this
small-instanton singularity, and it is the central charge of this CFT
that we calculate.

At finite volume of the $T^4$, the D1--D5 CFT, whose moduli are
discussed in~\cite{Larsen:1999uk,OhlssonSax:2018hgc}, is dual to string
theory on $\mathrm{AdS}_3\times S^3\times T^4$ with Ramond--Ramond
flux~\cite{Maldacena:1997re}. The worldsheet theory of these strings is
integrable~\cite{Babichenko:2009dk,OhlssonSax:2011ms}, its exact
S~matrix is
known~\cite{Borsato:2013qpa,Borsato:2014exa,Borsato:2014hja,Lloyd:2014bsa},
and the quantum spectral curve
(QSC)~\cite{Cavaglia:2021eqr,Ekhammar:2021pys,Ekhammar:2024kzp} gives
the dimensions of low-lying operators in its $\mathfrak{sl}(2)$ sector
at any coupling~\cite{Ekhammar:2026ykk}. At weak coupling the leading
anomalous dimensions are the energies of a homogeneous
nearest-neighbour integrable $\mathfrak{sl}(2)$ spin chain. In the induced theory the
planar one-loop dilatation operator of the $\mathfrak{so}(4)$ sector is
the Hamiltonian of a homogeneous nearest-neighbour integrable
$\mathfrak{so}(4)$ spin chain~\cite{OhlssonSax:2014jtq}. Integrable chains
of this type are fixed by their symmetry up to normalisation, so we expect
the $\mathfrak{sl}(2)$ sector of the induced theory to give the same chain
as the QSC. Before
such calculations, the induced theory should reproduce its most basic
observable, the central charge, which appears in the operator product
of the stress tensor with itself.

We know what the answer should be. The Higgs branch is the
hyperk\"ahler quotient~\cite{Hitchin:1986ea} of the $\Nc\Nf+\Nc^2$
hypermultiplets by $U(\Nc)$, the ADHM moduli space of $\Nc$ instantons
of $U(\Nf)$ on $\mathbb R^4$~\cite{Atiyah:1978ri}, and its quaternionic
dimension is $\Nc\Nf$. A sigma model on a hyperk\"ahler space has four
real scalars and two complex fermions of each chirality for every
quaternionic dimension, so its central charge is six times this
dimension, $c=6\Nc\Nf$. The small $\mathcal N=4$ relation $c=6k$, with
the R-current level $k=\Nc\Nf$~\cite{CurrentCalculation}, gives the same
value. How the
induced diagrams give this value is less obvious. At leading order
in $1/\Nf$ the hypermultiplets are free, and their central charge,
$6\Nc\Nf+6\Nc^2$, is that of one adjoint hypermultiplet too many, as
Witten noted for $U(1)$~\cite{Witten97}. Since the vector multiplet has
no bare kinetic term, it has no stress tensor of its own. The extra
$6\Nc^2$ must be removed by vector-multiplet exchanges in the
two-point function of the matter stress tensor.

Induced exchanges also correct the free value in large-$N$ vector
models continued to two dimensions, where the stress-tensor
coefficient $C_T$ is known at next-to-leading
order~\cite{Petkou:1995vu,Diab:2016spb}. In conformal QED continued to
$d=2$ the leading correction at large $\Nf$ lowers the free-fermion
central charge by one~\cite{Giombi:2016hkj}, but there the induced
photon inverts a fermion bubble, which stays finite in two dimensions.
In the $O(N)$ model just above two dimensions the leading correction is
$-1/N$ times the free value~\cite{Diab:2016spb}, and there, as here,
the induced field inverts a scalar bubble that diverges in two
dimensions, so its propagator vanishes as the dimension approaches
two.

Using the perturbative methods developed in~\cite{BRST}, we calculate
the two-point function of the stress tensor at the first induced-loop
order. Its coefficient $c_L$, defined in~\eqref{eq:TT}, comes from the
groups of diagrams that do not vanish,\footnote{Single lines denote
fundamental fields and double lines induced fields. Solid, dashed,
wavy and dotted lines denote scalars, fermions, the gauge field and
the auxiliary field. A circled cross is an insertion of the stress
tensor and a black dot an interaction vertex. In the diagram with two
induced gauge lines each shaded blob is the sum of the fundamental
loops with one stress insertion and two gauge legs,
Fig.~\ref{fig:gauge-two}(a)--(e), and the arrows mark the stress
source.}
\begin{equation}
\begin{gathered}
c_L=\\
\begin{aligned}
&(\Nc\Nf+\Nc^2)
 \underbrace{\Bigl(2\smallgraph{\overviewFreea}
                     +2\smallgraph{\overviewFreeb}\Bigr)}_{6}\\
&+\Nc^2\Bigl[
 \underbrace{3\smallgraph{\overviewAuxa}}_{-6}
 +\underbrace{3\smallgraph{\overviewAuxc}}_{+3}\\
&\quad+
 \underbrace{\Bigl(\smallgraph{\overviewGaugeOnea}
 +\smallgraph{\overviewGaugeOneb}
 +\smallgraph{\overviewGaugeOned}
 +\smallgraph{\overviewGaugeOnee}\Bigr)}_{-2}
 +\underbrace{\smallgraph{\overviewGaugeTwof}}_{+1}\\
&\quad+
 \underbrace{\Bigl(\smallgraph{\overviewRighta}
 +\smallgraph{\overviewRightb}
 +\smallgraph{\overviewRightc}\Bigr)}_{-4}
 +\underbrace{\Bigl(\smallgraph{\overviewRightd}
 +\smallgraph{\overviewRighte}
 +\smallgraph{\overviewRightf}\Bigr)}_{+2}
 \Bigr]+O(\Nc^3/\Nf)
\end{aligned}\\
=6\Nc\Nf+O(\Nc^3/\Nf).
\end{gathered}
\label{eq:diagram-sum}
\end{equation}
The number under each bracket is the sum of its diagrams, over all the
components of the fields, in units of $p_-^4/(12\pi p^2)$. In the
diagrams with one induced line both stress insertions sit on one matter
loop, and in those with two induced lines each insertion sits on its
own matter loop (Fig.~\ref{fig:direct-topologies}). The auxiliary
triplet, the gauge field and the right gauginos, the three lines inside
the square bracket of~\eqref{eq:diagram-sum}, give $-3\Nc^2$, $-\Nc^2$
and $-2\Nc^2$, while the diagrams of the vector scalars and
the left gauginos cancel among themselves (Table~\ref{tab:stress}). This is the counting of the hyperk\"ahler
quotient, which removes $\Nc^2$ hypermultiplets. The D- and F-term
constraints fix $3\Nc^2$ real scalars and the gauge orbits remove
$\Nc^2$ more, and the right gauginos, which couple the fundamental
scalars to the left-moving fundamental fermions, remove $2\Nc^2$
complex left-moving fermions.

It may seem surprising that these diagrams contribute at all, since
every induced propagator vanishes in two dimensions. They survive
because a fundamental scalar that becomes soft inside a matter loop has
an IR pole, the same divergence that makes the induced propagator
small, and this pole compensates the small coefficient of the induced
line, as Fig.~\ref{fig:direct-soft} shows for the auxiliary field. For
this to happen the regulators must be removed as DDR
prescribes. In DDR the fundamental loops are regulated in $d=2+2\om$
dimensions and the induced loops in $D=d-\eps$~\cite{BRST}. We subtract
the ultraviolet (UV) pole of the induced loop in $\eps$ while $\om$ is
still positive, and take the two-dimensional limit $\om\to0$ last.
Setting $\om=0$ first would remove the induced contributions
in~\eqref{eq:diagram-sum}.

One may ask whether $c_L$, defined in this way, is really the central
charge. It is the coefficient for a particular operator, the stress
tensor $\mathcal T_{\min}$ obtained by varying the matter action with
respect to the metric, and it is the central charge only if this
operator is the stress tensor of the conformal field theory.
Translation invariance fixes the overall normalisation of a stress
tensor but not an improvement term~\cite{Callan:1970ze}, and a finite
renormalisation of the scalar or fermion kinetic term would rescale
part of $\mathcal T_{\min}$. A change of either kind at relative order
$\Nc/\Nf$ would shift the two-point function at order $\Nc^2$, the
order of the induced terms in~\eqref{eq:diagram-sum}. We rule out both
with Ward identities on fundamental scalar and fermion
lines,~\eqref{eq:open-residuals} and~\eqref{eq:local-open-results},
which involve the stress
vertex and the matter self-energies but not the two-point function of the stress tensor.
Since $\mathcal T_{\min}$ satisfies these identities as it stands, the
coefficient~\eqref{eq:diagram-sum} is the central charge, and the same
calculation for the other chirality gives $c_R=c_L$.

The result agrees with $c=6k$ for the level calculated
in~\cite{CurrentCalculation}, as small $\mathcal N=4$ superconformal
symmetry requires, and it does so separately for the diagrams with one
and with two induced lines, as we explain
below~\eqref{eq:susy-comparison}. Throughout we work at fixed $\Nc$, where the
next induced-loop order is of order $\Nc^3/\Nf$ and $\Nc/\Nf$.

This paper is organised as follows. In section~\ref{sec:setup} we
recall the induced theory, define the stress tensor and its two-point
function, and recall DDR. In section~\ref{sec:graphs} we find which
diagrams contribute and evaluate them, and in section~\ref{sec:local}
we show that the stress tensor needs neither a finite renormalisation
nor a finite improvement. Section~\ref{sec:ward-matching} compares the result with the
R-current level, and section~\ref{sec:result} contains our
conclusions. The conventions and the details of the calculations are in
the appendices.

\section{The induced theory and its stress tensor}
\label{sec:setup}

In this section we recall the induced
theory~\cite{Witten97,Aharony:1999dw} and how its perturbative
expansion at large $\Nf$ is organised~\cite{BRST}. We then define the
stress tensor whose two-point function we calculate, and recall the
DDR prescription of~\cite{BRST}.

\subsection{The induced theory}
\label{sec:induced}

The two-dimensional $\mathcal N=(4,4)$ $U(\Nc)$ gauge theory has a
vector multiplet, $\Nf$ fundamental hypermultiplets and one adjoint
hypermultiplet~\cite{Witten97}. The vector multiplet contains the gauge
field $A_\mu$, four real scalars $\phi^{\alpha\dot\alpha}$, an
auxiliary triplet $D^{\dot a\dot b}$ and two independent complex
gauginos of each chirality, $\psi_L^{\alpha\dot a}$ and
$\psi_R^{\dot\alpha\dot a}$. Each fundamental hypermultiplet contains
the scalars $H^{\dot a}$ and the fermions $\lambda_L^{\dot\alpha}$ and
$\lambda_R^\alpha$, and the adjoint hypermultiplet contains the scalars
$T^{a\dot a}$ and the fermions $\chi_{L,R}$, which obey the reality
conditions of~\cite{BRST}. The indices are doublet indices of $SU(2)$
symmetries: $\alpha$ and $\dot\alpha$ of the $SO(4)$ R-symmetry under
which $\phi$ is a vector, $\dot a$ of the R-symmetry of the
six-dimensional theory from which the multiplets descend, and $a$ of a
further $SU(2)$ that acts only on the adjoint
hypermultiplet~\cite{BRST}.

In the UV the action contains vector multiplet kinetic terms with an
overall coefficient $1/g_{\rm YM}^2$. Since the Yang--Mills coupling
has mass dimension one, these terms are irrelevant in the IR, and
following Witten~\cite{Witten97} we drop them. The IR action is then
the sum of the actions $S_H$ and $S_T$ of the fundamental and adjoint
hypermultiplets, including their couplings to the vector multiplet,
which now has no kinetic term. This action is classically conformal
when the hypermultiplet scalars have engineering dimension zero and
their fermions dimension $1/2$, while $A_\mu$ and $\phi$ have dimension
one, $\psi$ dimension $3/2$ and $D$ dimension two~\cite{Witten97}. In
Euclidean signature, with $\nabla_\mu=\partial_\mu-\ii A_\mu$,
$\nabla_\pm=\nabla_1\pm\ii\nabla_2$ and colour and flavour indices
implicit, the fundamental action is~\cite{BRST}
\begin{equation}
\begin{aligned}
 S_H=\int\dd^2x\,\Bigl[&\tfrac12(\nabla_\mu H)^\dagger_{\dot a}\nabla_\mu H^{\dot a}
  +\bar\lambda_{L\dot\alpha}\nabla_+\lambda_L^{\dot\alpha}
  +\bar\lambda_{R\alpha}\nabla_-\lambda_R^{\alpha}\\
 &+\tfrac14H^\dagger_{\dot a}\phi_{\alpha\dot\alpha}\phi^{\alpha\dot\alpha}H^{\dot a}
  -\tfrac{\ii}2H^\dagger_{\dot a}D^{\dot a\dot b}H_{\dot b}
  -\ii\bar\lambda_{R\alpha}\phi^{\alpha\dot\gamma}\epsilon_{\dot\gamma\dot\beta}\lambda_L^{\dot\beta}
  -\ii\bar\lambda_{L\dot\alpha}\phi^{\gamma\dot\alpha}\epsilon_{\gamma\beta}\lambda_R^\beta\\
 &+\sqrt2\bigl(H^\dagger_{\dot a}\bar\psi_L^{\alpha\dot a}\lambda_{R\alpha}
   -\bar\lambda_{R\alpha}\psi_L^{\alpha\dot a}H_{\dot a}\bigr)
  -\sqrt2\bigl(H^\dagger_{\dot a}\bar\psi_R^{\dot\alpha\dot a}\lambda_{L\dot\alpha}
   -\bar\lambda_{L\dot\alpha}\psi_R^{\dot\alpha\dot a}H_{\dot a}\bigr)\Bigr].
\end{aligned}
 \label{eq:SH}
\end{equation}
Its vertices are collected in Fig.~\ref{fig:feynman-rules}. The adjoint
action $S_T$ has the same structure, with the vector multiplet acting
on the adjoint fields by commutators~\cite{BRST}.

Away from the origin of the Higgs branch, integrating out the vector
multiplet gives the ADHM sigma model. Near the singular origin Witten
proposed instead to integrate out the fundamental
hypermultiplets~\cite{Witten97}. Writing $V$ for the fields of the
vector multiplet, this gives
\begin{equation}
\begin{gathered}
 \int[\dd V][\dd T][\dd H][\dd\lambda]\,e^{-S_H-S_T}
 =\int[\dd V][\dd T]\,e^{-\Nf\Gamma_1[V]-S_T},\\
 e^{-\Gamma_1[V]}=\int[\dd H][\dd\lambda]\,e^{-S_H}\Big|_{\Nf=1},
\end{gathered}
 \label{eq:induced-action}
\end{equation}
where $\Gamma_1[V]$ is the effective action of a single fundamental
hypermultiplet in the background of the vector multiplet, and the factor
$\Nf$ comes from the flavours running in the loop. The adjoint action is
unchanged, because the two kinds of hypermultiplet do not couple to each
other directly. Since $S_H$ is quadratic in $H$ and $\lambda$, the
integral over them is Gaussian and $\Gamma_1$ is the logarithm of a
superdeterminant. Its expansion in powers of $V$ is a sum of fundamental
loops, with $H$ and $\lambda$ running around the loop. The induced action $\Nf\Gamma_1[V]$ gives the
vector multiplet a kinetic term, from its quadratic part, and an
infinite set of nonlocal interactions, all proportional to $\Nf$. Each
induced propagator therefore carries a factor $1/\Nf$ and each induced
vertex a factor $\Nf$, and a connected graph with $L$ induced loops is
suppressed by $\Nf^{-L}$ relative to the free matter loop: the $1/\Nf$
expansion is the loop expansion of the induced theory.

The quadratic part of $\Nf\Gamma_1$ comes from fundamental loops
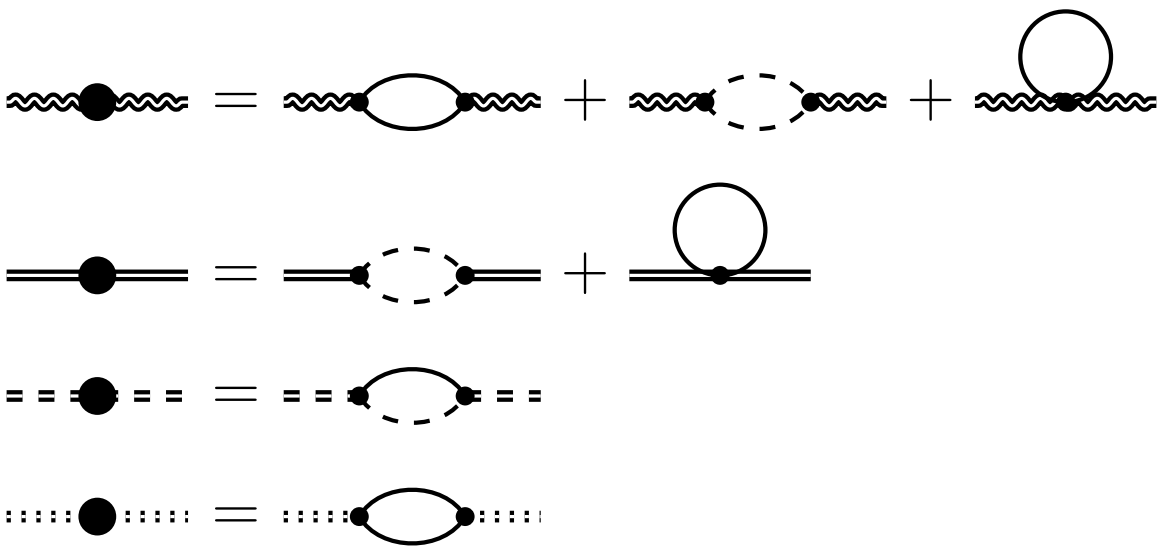
\begin{equation}\label{eq:induced-kernels}
\begin{aligned}
  \begin{tikzpicture}[baseline=-0.5ex]
    \draw [gluon] (-0.6cm,0) -- (0.6cm,0);
    \fill [] (0,0) circle [radius=0.125cm];
  \end{tikzpicture}
  &=
  \begin{tikzpicture}[baseline=-0.5ex]
    \coordinate (v1) at (-0.35cm,0); \coordinate (v2) at (0.35cm,0);
    \draw [gluon] (-0.85cm,0) -- (v1);
    \draw [gluon] (v2) -- (0.85cm,0);
    \draw [hyp scalar,out=60,in=120] (v1) to (v2);
    \draw [hyp scalar,out=300,in=240] (v1) to (v2);
    \fill [] (v1) circle [radius=0.0625cm];
    \fill [] (v2) circle [radius=0.0625cm];
  \end{tikzpicture}
  +
  \begin{tikzpicture}[baseline=-0.5ex]
    \coordinate (v1) at (-0.35cm,0); \coordinate (v2) at (0.35cm,0);
    \draw [gluon] (-0.85cm,0) -- (v1);
    \draw [gluon] (v2) -- (0.85cm,0);
    \draw [hyp fermion,out=60,in=120] (v1) to (v2);
    \draw [hyp fermion,out=300,in=240] (v1) to (v2);
    \fill [] (v1) circle [radius=0.0625cm];
    \fill [] (v2) circle [radius=0.0625cm];
  \end{tikzpicture}
  +
  \begin{tikzpicture}[baseline=-0.5ex]
    \draw [gluon] (-0.6cm,0) -- (0.6cm,0);
    \draw [hyp scalar] (0,0.3cm) circle [radius=0.3cm];
    \fill [] (0,0) circle [radius=0.0625cm];
  \end{tikzpicture}
  \\[4pt]
  \begin{tikzpicture}[baseline=-0.5ex]
    \draw [scalar] (-0.6cm,0) -- (0.6cm,0);
    \fill [] (0,0) circle [radius=0.125cm];
  \end{tikzpicture}
  &=
  \begin{tikzpicture}[baseline=-0.5ex]
    \coordinate (v1) at (-0.35cm,0); \coordinate (v2) at (0.35cm,0);
    \draw [scalar] (-0.85cm,0) -- (v1);
    \draw [scalar] (v2) -- (0.85cm,0);
    \draw [hyp fermion,out=60,in=120] (v1) to (v2);
    \draw [hyp fermion,out=300,in=240] (v1) to (v2);
    \fill [] (v1) circle [radius=0.0625cm];
    \fill [] (v2) circle [radius=0.0625cm];
  \end{tikzpicture}
  +
  \begin{tikzpicture}[baseline=-0.5ex]
    \draw [scalar] (-0.6cm,0) -- (0.6cm,0);
    \draw [hyp scalar] (0,0.3cm) circle [radius=0.3cm];
    \fill [] (0,0) circle [radius=0.0625cm];
  \end{tikzpicture}
  \\[4pt]
  \begin{tikzpicture}[baseline=-0.5ex]
    \draw [fermion] (-0.6cm,0) -- (0.6cm,0);
    \fill [] (0,0) circle [radius=0.125cm];
  \end{tikzpicture}
  &=
  \begin{tikzpicture}[baseline=-0.5ex]
    \coordinate (v1) at (-0.35cm,0); \coordinate (v2) at (0.35cm,0);
    \draw [fermion] (-0.85cm,0) -- (v1);
    \draw [fermion] (v2) -- (0.85cm,0);
    \draw [hyp scalar,out=60,in=120] (v1) to (v2);
    \draw [hyp fermion,out=300,in=240] (v1) to (v2);
    \fill [] (v1) circle [radius=0.0625cm];
    \fill [] (v2) circle [radius=0.0625cm];
  \end{tikzpicture}
  \\[4pt]
  \begin{tikzpicture}[baseline=-0.5ex]
    \draw [aux] (-0.6cm,0) -- (0.6cm,0);
    \fill [] (0,0) circle [radius=0.125cm];
  \end{tikzpicture}
  &=
  \begin{tikzpicture}[baseline=-0.5ex]
    \coordinate (v1) at (-0.35cm,0); \coordinate (v2) at (0.35cm,0);
    \draw [aux] (-0.85cm,0) -- (v1);
    \draw [aux] (v2) -- (0.85cm,0);
    \draw [hyp scalar,out=60,in=120] (v1) to (v2);
    \draw [hyp scalar,out=300,in=240] (v1) to (v2);
    \fill [] (v1) circle [radius=0.0625cm];
    \fill [] (v2) circle [radius=0.0625cm];
  \end{tikzpicture}
\end{aligned}
\end{equation}
for the kernels of $A$, $\phi$, $\psi$ and $D$. As
in~\eqref{eq:diagram-sum}, single solid and dashed lines are $H$ and
$\lambda$, and double wavy, solid, dashed and dotted lines are $A$,
$\phi$, $\psi$ and $D$. A large dot is the induced kernel, and the
tadpoles are scaleless. All four kernels are built on the same form
factor, the bubble of two massless scalars, which in $d=2+2\om$
dimensions is
\begin{equation}
 \ip d k\frac1{k^2(k+q)^2}=b_\om(q^2)^{\om-1},\qquad\qquad
 b_\om=\frac{\Gamma(1-\om)\Gamma(\om)^2}
 {(4\pi)^{1+\om}\Gamma(2\om)}
       =\frac1{2\pi\om}+O(1).
 \label{eq:b}
\end{equation}
Its pole at $\om=0$ is the IR divergence of the dimension-zero scalar
$H$ in two dimensions.

The induced action is gauge invariant, since the fundamental matter is
non-chiral in colour and integrating it out leaves no gauge
anomaly~\cite{BRST}. The gauge kernel in~\eqref{eq:induced-kernels} is
therefore transverse, proportional to $\delta_{\mu\nu}-q_\mu q_\nu/q^2$,
and as in an ordinary gauge theory it cannot be inverted until the gauge
is fixed. Following~\cite{BRST}, we add the gauge-fixing term
\begin{equation}
 \frac{\zeta\Nf}{2\xi}\tr\int\dd^dx\,(\partial\cdot A)\,\mathcal K\,
 (\partial\cdot A),\qquad\qquad \mathcal K=(-\partial^2)^{\om-1},
 \label{eq:gauge-fixing}
\end{equation}
together with its Faddeev--Popov ghost term. The two together are BRST
exact. The nonlocal operator $\mathcal K$ gives the longitudinal part
of the gauge kernel the same momentum dependence, $(q^2)^\om$, as the
transverse part induced by the fundamental loops, so the gauge
parameter $\xi$ is dimensionless and no new scale enters. We choose
$\zeta$ so that the two parts have the same coefficient at $\xi=1$,
where the gauge propagator is proportional to $\delta_{\mu\nu}$.
Gauge-invariant correlators do not depend on $\xi$~\cite{BRST}. The
ghosts couple only to the gauge field and have no vertex with the
stress tensor, so they first enter the two-point function at the next
order, and the variation of~\eqref{eq:gauge-fixing} under coordinate
changes enters the Ward identity~\eqref{eq:open-residuals}, where it
gives~\eqref{eq:gf-result}. With this gauge fixing we take the induced
propagators to be
\begin{equation}
\begin{gathered}
 G_D=\frac{(q^2)^{1-\om}}{2\Nf b_\om},\qquad\qquad
 G_\phi=\frac1{2\Nf b_\om(q^2)^\om},\qquad\qquad
 G_{A,\mu\nu}=\frac{\delta_{\mu\nu}}{2\Nf b_\om(q^2)^\om},\\
 G_{\psi_R}=\frac{-\ii q_+}{4\Nf b_\om(q^2)^\om},\qquad\qquad
 G_{\psi_L}=\frac{-\ii q_-}{4\Nf b_\om(q^2)^\om}.
\end{gathered}\label{eq:G0}
\end{equation}
Like the hypermultiplet propagators~\eqref{eq:fundamental-propagators},
they keep the chiral numerators in the physical plane and the full
continued square in the denominators. We denote them collectively by
$G_0$. They all carry $1/(\Nf b_\om)=O(\om/\Nf)$, and so vanish as the
dimension approaches two, because the matter loops they invert diverge
there. The interactions of the adjoint hypermultiplet
are suppressed by $\Nc/\Nf$, so at fixed $\Nc$ it enters only through
its free loop at the orders we keep.

\subsection{The stress tensor and its two-point function}
\label{sec:stress}

The left central charge is the coefficient of the two-point function
of one null component of the stress tensor, so we only need a source
for that component. Let $n_\pm=(1,\pm\ii)$ and $p_\pm=p_1\pm\ii p_2$
for vectors in the physical two-plane. We deform the metric in a null
direction, $\delta g^{ab}=2hn_-^an_-^b$, so that the source $h$ couples
to the component $\mathcal T=n_-^an_-^b\mathcal T_{ab}$ through
\begin{equation}
 S[h]-S[0]=\int\dd^2x\,h(\mathcal T_H+\mathcal T_{\rm adj}).
 \label{eq:stress-source}
\end{equation}
The operator $\mathcal T_{\min}=\mathcal T_H+\mathcal T_{\rm adj}$
defined in this way is the stress tensor of the matter action with no
improvement term. Its fundamental part is
\begin{equation}
 \mathcal T_H=(\nabla_-H^\dagger)\nabla_-H
     +\bar\lambda_L\nabla_-\lambda_L
     -(\nabla_-\bar\lambda_L)\lambda_L .
 \label{eq:fundamental-stress-covariant}
\end{equation}
Because the derivatives are covariant, $\mathcal T_H$ also gives $hA$
and $hAA$ vertices, in which the stress source meets one or two gauge
fields. Their coefficients follow from the same operator, as the
expansion~\eqref{eq:fundamental-stress-expanded} shows, and we include
them whenever a stress insertion meets an interaction. For the adjoint
hypermultiplet, whose covariant derivatives act by commutators, the
same metric variation gives
\begin{equation}
  \mathcal T_{\rm adj}=\tr\bigl[\tfrac12(\nabla_-T_{a\dot a})(\nabla_-T^{a\dot a})
 -\bar\chi_{L\dot\alpha a}\nabla_-\chi_L^{\dot\alpha a}
 +(\nabla_-\bar\chi_{L\dot\alpha a})\chi_L^{\dot\alpha a}\bigr].
 \label{eq:adjoint-stress-covariant}
\end{equation}

Since the vector multiplet has no kinetic term in the IR action, it
has no stress tensor of its own, and the vector fields enter the
two-point function only through their couplings to matter and the $hA$
and $hAA$ vertices. Together, \eqref{eq:fundamental-stress-covariant}
and~\eqref{eq:adjoint-stress-covariant} make up the whole operator
whose two-point function we calculate. We normal order all insertions,
removing their unsourced self-contractions, which are local tadpoles,
but keeping the $hA$ and $hAA$ vertices of
Fig.~\ref{fig:feynman-rules}.\footnote{The gauge-fixing and ghost
actions also depend on the metric, but their part of the stress tensor
is BRST exact, so the two-point function of the gauge-invariant
$\mathcal T_{\min}$ is independent of the gauge fixing.}

For external momentum in the physical two-plane we define the
coefficient $c_L$ of the connected two-point function of
$\mathcal T_{\min}$ by
\begin{equation}
 \langle\mathcal T_{\min}(p)\mathcal T_{\min}(-p)\rangle
 =c_L\frac{p_-^4}{12\pi p^2}
          +\text{polynomial contacts},\qquad\qquad p^2=p_+p_-,
 \label{eq:TT}
\end{equation}
and we write it $\langle\mathcal T\mathcal T\rangle$ from now on. At
separated points this is
$\langle\mathcal T_{\min}(x)\mathcal T_{\min}(0)\rangle
=2c_L/[\pi^2(x_1+\ii x_2)^4]$, since a polynomial in momentum only
gives a local contact. We call the coefficient $c_L$ because the Ward
identities~\eqref{eq:local-open-results} show that $\mathcal T_{\min}$
is the stress tensor of the conformal field theory, so that $c_L$ is
its left central charge. In this normalisation a free complex scalar
has $c_L=2$ and a complex fermion of the selected chirality has
$c_L=1$, by~\eqref{eq:free-scalar} and~\eqref{eq:free-fermion}. A
hypermultiplet has two of each, so the free loops give
\begin{equation}
 (\Nc\Nf+\Nc^2)\bigl[2(2)+2(1)\bigr]=6\Nc\Nf+6\Nc^2,
 \label{eq:free-total}
\end{equation}
where the reality condition on the adjoint fields leaves $\Nc^2$
adjoint hypermultiplets, with their fermions counted once, as explained
below~\eqref{eq:free-fermion}. For $c$ to count the
dimension of the Higgs branch, the induced exchanges have to give
$-6\Nc^2$.

\subsection{Double dimensional regularisation}
\label{sec:ordered}

The calculation has two kinds of loops, the fundamental loops that make
up the induced kernels and the induced loops in which these kernels
appear, and DDR regulates them separately~\cite{BRST}. We evaluate the
fundamental loops in $d=2+2\om$ dimensions and the induced loops in
$D=d-\eps$ dimensions, with the measure
\begin{equation}
 \int_q^{(D)}\equiv\mu^\eps\int\frac{\dd^Dq}{(2\pi)^D}.
 \label{eq:measure}
\end{equation}
We then subtract the UV pole of the induced loop
at fixed positive $\om$, and only after that take the two-dimensional
limit. We call this operation the DDR limit,
\begin{equation}
 \lim_{\rm DDR}\langle\cdots\rangle\equiv\lim_{\om\to0^+}
 \operatorname{FP}_{\eps=0}\langle\cdots\rangle_{d,D},
 \label{eq:ordered}
\end{equation}
where $\langle\cdots\rangle_{d,D}$ is a regulated amplitude, with the
fundamental loops in $d$ and the induced loops in $D$ dimensions, and
the finite part $\operatorname{FP}_{\eps=0}$ removes the pole in $\eps$
at fixed $\om$, as in minimal subtraction. A fundamental loop
keeps its dimension $d$ inside a $D$-dimensional induced integral, so
its loop momentum has $\eps$ components that the induced momentum does
not share. We call them the $\eps$ directions.

The DDR prescription is the natural one for an induced theory. The
fundamental loops fix the induced theory at each value of $\om$, the UV
divergences of that theory are removed within it, and only then does
the limit $\om\to0$ remove the IR regulator of the dimension-zero
scalars. The prescription matters for the result, because each induced
line brings a factor $b_\om^{-1}=O(\om)$, while a scalar $H$ inside a
fundamental loop can produce a $1/\om$ IR pole, the same divergence
that makes the induced propagator small, and the two compensate. This
is also how the right-gaugino exchanges contribute to the R-current
level~\cite{CurrentCalculation}. If we had set the dimension to two
first, this compensation would have been lost, and with it the induced
contributions to $c_L$. With two induced lines each compensating pole
is the IR pole of a soft scalar $H$~\eqref{eq:triangle-soft-limit}.
With one induced line it is the pole $1/\om$
of~\eqref{eq:D-adj-leading}, which comes from the derivative with
respect to $\eps$ of the IR factor of the soft scalar $H$, multiplied
by the UV pole of the induced loop, so the two dimensions must also be
kept distinct until the subtraction.

The chiral numerators need care as well. They contain only the
components of the momentum in the physical plane, whereas the
denominators of the propagators contain its full continued square, and
we write
\begin{equation}
 \widehat q^{\,2}=q^2-q_+q_-
 \label{eq:hat}
\end{equation}
for the square of the components outside the physical plane. A
numerator containing $\widehat q^{\,2}$, or other components in these
complementary directions, vanishes in two dimensions but can multiply
a UV pole before the finite part is taken, as evanescent terms do in
dimensional regularisation~\cite{Buras:1989xd,Dugan:1990df}. Like the
soft IR poles, such numerators must therefore be kept until the loop
integrals have been done.

\section{The two-point function at the first induced order}
\label{sec:graphs}
\label{sec:direct}

We now find the diagrams that contribute at the first induced-loop
order and evaluate them. At this order the two stress insertions sit
either on one fundamental loop, which an induced line
joins to itself, or on two fundamental loops joined by two induced
lines (Fig.~\ref{fig:direct-topologies}(a) and (b)).

\subsection{Which diagrams contribute}

Let us first count powers of $\Nf$, as in~\cite{CurrentCalculation}.
In the induced theory each fundamental loop is a vertex, which carries
a factor of $\Nf$, while each induced propagator, which joins two
points where vector fields attach to these loops, carries $1/\Nf$.
Inserting the stress tensor on a fundamental loop adds neither. In a
connected graph the number $L$ of induced loops is the number of
induced propagators minus the number of fundamental loops, plus one, so
the graph comes with $\Nf^{1-L}$. The free fundamental loop has $L=0$, and
the first correction comes from graphs with $L=1$. If we also count
colour, a single-trace ribbon graph~\cite{tHooft:1973jz} of genus $g$
comes with
\begin{equation}
 \Nf^{1-L}\Nc^{L+1-2g}
 =\Nc\Nf\left(\frac{\Nc}{\Nf}\right)^L\Nc^{-2g}.
 \label{eq:ribbon-count}
\end{equation}
At the next induced-loop order both $\Nc^3/\Nf$ and $\Nc/\Nf$ can
appear, and at fixed $\Nc$ they are of the same order in $1/\Nf$.

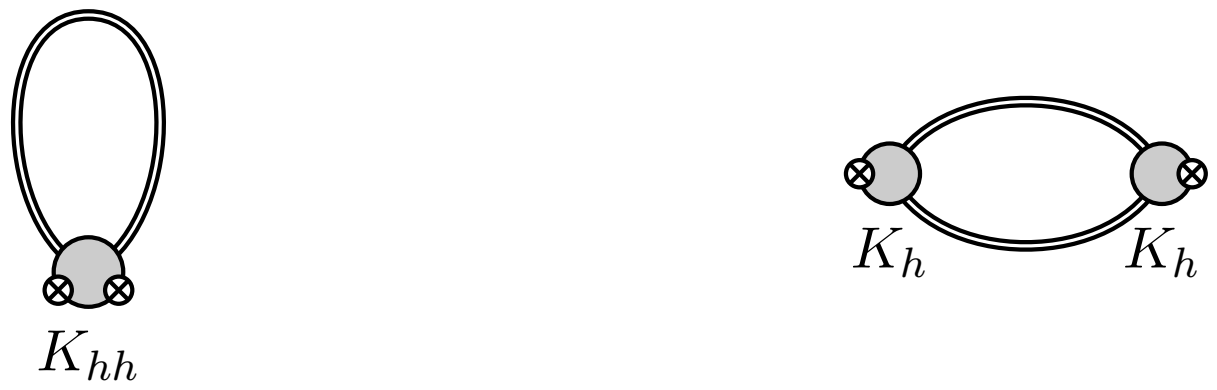
\begin{figure}[htbp]
\centering
\begin{tikzpicture}[font=\small,every node/.style={inner sep=2pt}]
 \begin{scope}[xshift=-3.1cm]
  \draw[induced] (0,0) to[out=155,in=180] (0,1.7)
                          to[out=0,in=25] (0,0);
    \draw[thick,fill=black!20] (0,0) circle(.23);
  \tins{-.2,-.12}\tins{.2,-.12}
  \node at (0,-.55) {$K_{hh}$};
  \node[align=center] at (0,-1.22) {(a) Both stress insertions\\on one fundamental loop};
 \end{scope}
 \begin{scope}[xshift=3.1cm]
  \draw[induced] (-.9,.65) to[out=65,in=115] (.9,.65);
  \draw[induced] (-.9,.65) to[out=-65,in=-115] (.9,.65);
    \draw[thick,fill=black!20] (-.9,.65) circle(.2);
  \draw[thick,fill=black!20] (.9,.65) circle(.2);
  \tins{-1.1,.65}\tins{1.1,.65}
  \node at (-.9,.13) {$K_h$};
  \node at (.9,.13) {$K_h$};
  \node[align=center] at (0,-1.22) {(b) One stress insertion on\\each of two fundamental loops};
 \end{scope}
\end{tikzpicture}
\caption{The two ways of placing the stress insertions at the first
induced-loop order. The shaded blobs are the fundamental loops with the
stress insertions (circled crosses) in every position, including the
$hA$ and $hAA$ vertices. Double lines are the induced propagators of any
field of the vector multiplet, not colour double lines. For one real
bosonic component the diagrams give~\eqref{eq:gaussian}. Arrangement
(a) gives the diagrams of \eqref{eq:diagram-sum} with one induced line,
and (b) those with two.}
\label{fig:direct-topologies}
\end{figure}

At $L=1$ there are as many induced propagators as fundamental loops, so
if one loop had more than two vector attachments, another would have
only one. A fundamental loop with a single vector attachment vanishes,
also when it carries one or two stress insertions. For $D$ the trace
over the index $\dot a$ of $H$ is the trace of a Pauli matrix, which is
zero, a single $\phi$ changes the
chirality of the matter fields, and a single gaugino has odd Grassmann
parity, while for $A_\mu$ the two orientations of the fundamental loop
cancel, the central $U(1)$ included (Fig.~\ref{fig:exclusions}). The
fundamental loops that survive therefore have two vector attachments,
and there are two ways to place the stress insertions, drawn in
Fig.~\ref{fig:direct-topologies}.

A shaded blob in Fig.~\ref{fig:direct-topologies} is a fundamental loop
together with the stress insertions on it, summed over their positions.
In (a) both stress insertions are on the same fundamental loop, and one
induced propagator joins its two vector legs. Drawn out, these are the
diagrams of~\eqref{eq:diagram-sum} with one induced line: boxes, with
the two stress insertions and the two ends of the induced line on one
loop of $H$ and $\lambda$, and, for the gauge field, also the triangles
of Fig.~\ref{fig:gauge-one}(d) and (e), in which a stress insertion
meets $A$ at an $hA$ vertex. In (b) the two stress insertions are on
different fundamental loops, triangles or, for the gauge field, the
loops of Fig.~\ref{fig:gauge-two}(a)--(e), and two induced propagators
join them. These are the diagrams of~\eqref{eq:diagram-sum} with two
induced lines. Since the source changes only the quadratic kernel of
the induced fields, both arrangements follow from their Gaussian
integral.

The fundamental loops with two vector attachments and no stress
insertion make up the quadratic kernel of the induced fields, so they
are already summed into the propagators $G_0$. With the source $h$ this
kernel becomes
\begin{equation}
 G_0^{-1}+K[h]-K[0],
 \label{eq:source-extension}
\end{equation}
where $K[h]$ is the kernel of the fundamental loops with the vertices
of Fig.~\ref{fig:feynman-rules}, with chiral numerators in the physical
plane. Its first and second derivatives with respect to $h$,
$K_h$ and $K_{hh}$, are the shaded blobs of
Fig.~\ref{fig:direct-topologies}, the fundamental loops with one or two
stress insertions in every position, including the $hA$ and $hAA$
vertices. The diagrams of Fig.~\ref{fig:direct-topologies} are the
second derivative with respect to $h$ of the logarithm of the Gaussian
integral over the induced fields with this kernel, and for one real bosonic component
they give
\begin{equation}
 -\frac12\Tr(G_0K_{hh})\qquad\text{and}\qquad
 \frac12\Tr(G_0K_hG_0K_h).
 \label{eq:gaussian}
\end{equation}
In components we add the signs of the fermions and the reality
constraints, and in both diagrams the colour trace gives $\Nc^2$.

\subsection{Free and induced contributions}

We have collected the induced contributions in Table~\ref{tab:stress},
sorted by the field of the vector multiplet that is exchanged and by the
number of induced lines. Added to the free loops~\eqref{eq:free-total},
they give
\begin{equation}
 c_L=6\Nc\Nf+6\Nc^2-6\Nc^2
          +O(\Nc^3/\Nf)
         =6\Nc\Nf+O(\Nc^3/\Nf).
 \label{eq:cmin}
\end{equation}

\begin{table}[htbp]
\centering
\begin{tabular}{@{}lrrrcc@{}}
\toprule
Induced fields & One line & Two lines & Sum & Result & Figures\\
\midrule
Auxiliary triplet $D$ & $-6$ & $+3$ & $-3$ & \eqref{eq:D-summary} & \ref{fig:auxiliary}\\
Gauge field $A$ & $-2$ & $+1$ & $-1$ & \eqref{eq:gauge-one-main}, \eqref{eq:gauge-two-main} & \ref{fig:gauge-one}, \ref{fig:gauge-two}\\
Right gauginos $\psi_R$ & $-4$ & $+2$ & $-2$ & \eqref{eq:R-values} & \ref{fig:right}\\
Scalars $\phi$ and left gauginos $\psi_L$ & $0$ & $0$ & $0$ & \eqref{eq:phiL-main-zero} & \ref{fig:scalar-left}\\
\midrule
Complete induced contribution & $-12$ & $+6$ & $-6$ & \eqref{eq:cmin} & \\
\bottomrule
\end{tabular}
\caption{The induced contributions to $c_L$, as coefficients of
$\Nc^2$, with one and with two induced lines. The scalars $\phi$ and
the left gauginos $\psi_L$ share a row because we evaluate their
diagrams with two induced lines together. The figures in the last
column draw the diagrams of each row in components.}
\label{tab:stress}
\end{table}

The rows follow the classical hyperk\"ahler quotient, which removes
$\Nc^2$ hypermultiplets. The three components of $D$ impose the D- and
F-term constraints, which remove $3\Nc^2$ real scalars, and they give
$-3\Nc^2$. The gauge field removes the $\Nc^2$ real scalars along the
gauge orbits and gives $-\Nc^2$. The right gauginos, which join $H$ to
$\lambda_L$, remove $2\Nc^2$ complex left-moving fermions and give
$-2\Nc^2$. The left gauginos $\psi_L$ join $H$ to $\lambda_R$ instead and remove
right-moving fermions, which count in $c_R$, while $\phi$ imposes no
constraint, and in $c_L$ the diagrams of these two fields cancel in
their sum. The same values, $-3$ from $D$, $-1$ from $A$ and $-2$ from
the gauginos and $\phi$, follow from the conformal anomaly of a vector
multiplet with an extra factor $\partial^{-2}$ in each kinetic
term~\cite{Beccaria:2014qea}, so that the propagators of this multiplet
are, up to normalisation, the induced propagators~\eqref{eq:G0} at
$\om=0$. In every row the diagrams with one induced line give $-2$
times those with two. This is how the two-point function changes when
the stress tensor of a set of free fields is subtracted from
$\mathcal T$: the cross term gives $-2$ times the free bubble of these
fields, and the square of the subtracted term gives the free bubble
once. The diagrams with two induced lines indeed have the value of the
free bubble of the fields that the quotient removes,
as~\eqref{eq:D-double-limit} shows for the auxiliary field.

The diagrams with the auxiliary field $D$ are
the simplest, and we evaluate them first, with the
result~\eqref{eq:D-summary}. Once integrated, the diagrams with the
gauge field $A$ have the values of one real component of $D$,
by~\eqref{eq:gauge-one-main} and~\eqref{eq:gauge-two-main}, the
diagrams with the right gauginos $\psi_R$ reduce to those of $D$ and to
the diagrams of the R-current level, by~\eqref{eq:R-values}, and the
diagrams with $\phi$ and $\psi_L$ cancel in their sum,
by~\eqref{eq:phiL-main-zero}.

\subsection{The auxiliary field}
\label{sec:auxiliary}

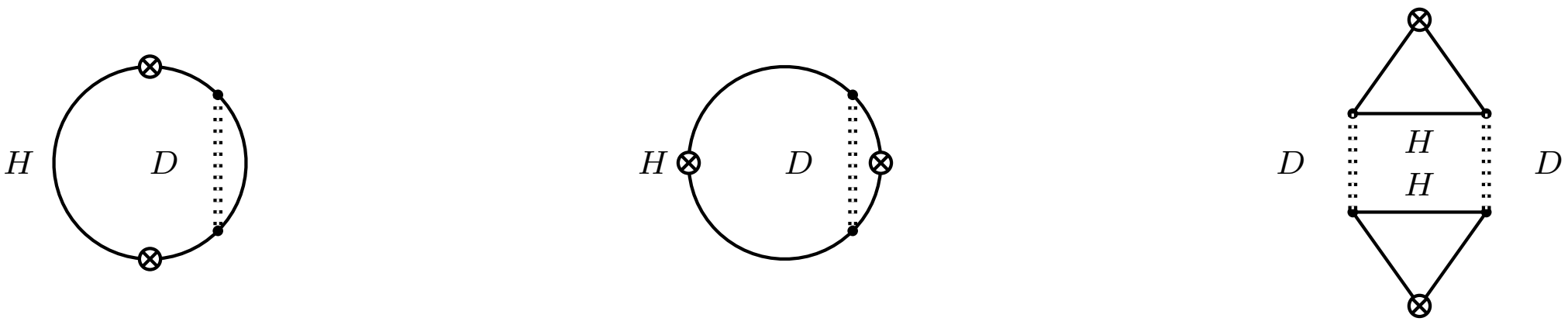
\begin{figure}[H]\centering
\begin{minipage}[t]{.315\linewidth}\centering
\drawAuxa\\[-2pt]{\small (a) Orders $\mathcal T\mathcal TDD$}\\[2pt]{\scriptsize Sum of four orders: $-2$ per real $D$}
\end{minipage}
\hfill
\begin{minipage}[t]{.315\linewidth}\centering
\drawAuxb\\[-2pt]{\small (b) Orders $\mathcal TD\mathcal TD$}\\[2pt]{\scriptsize Two orders: $0$}
\end{minipage}
\hfill
\begin{minipage}[t]{.315\linewidth}\centering
\drawAuxc\\[-2pt]{\small (c) Two triangles}\\[2pt]{\scriptsize Result: $+1$ per real $D$}
\end{minipage}
\caption{The diagrams of one real component of the auxiliary field $D$.
In (a) the two stress insertions are next to each other on the box, and
the four such orderings give $-2$. In (b) the vertices of $D$ separate
them, and these orderings vanish in the DDR limit. The
diagram (c), with two triangles, gives $+1$. The three components of
$D$ then give $-6$ and $+3$, as coefficients of $\Nc^2$.}
\label{fig:auxiliary}
\end{figure}

The diagrams with the auxiliary field $D$ are the first two brackets
inside the square bracket of~\eqref{eq:diagram-sum}, with one and with
two induced lines. Fig.~\ref{fig:auxiliary} draws them for one real
component of $D$: the two stress insertions sit next to each other on
the box in (a), the vertices of $D$ separate them in (b), and they sit
on two triangles in (c). In units of $p_-^4/(12\pi p^2)$ and
without the colour factor $\Nc^2$ these diagrams give
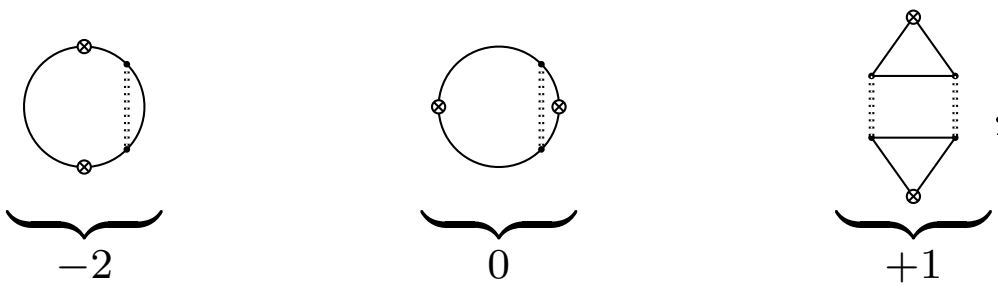
\begin{equation}
 \underbrace{\smallgraph{\overviewAuxa}}_{-2}\qquad\qquad
 \underbrace{\smallgraph{\overviewAuxb}}_{0}\qquad\qquad
 \underbrace{\smallgraph{\overviewAuxc}}_{+1},
 \label{eq:D-summary}
\end{equation}
and since $D$ is a triplet of real fields, the auxiliary row of
Table~\ref{tab:stress} is $3(-2+1)=-3$. The kernels and symmetry
factors are given in~\eqref{eq:D-kernels}--\eqref{eq:D-values}.

With one induced line the fundamental loop is a box of scalars $H$. In
four of the six orderings of its vertices the two stress insertions are
next to each other, Fig.~\ref{fig:auxiliary}(a), and in the other two
the vertices of $D$ separate them, Fig.~\ref{fig:auxiliary}(b).
The box of Fig.~\ref{fig:auxiliary}(a), with momentum $k$ in the
fundamental loop and $q$ in the induced line, integrated with the
measure~\eqref{eq:measure} against
the momentum dependence $(q^2)^{1-\om}$ of $G_D$ in~\eqref{eq:G0}, has
the finite part
\begin{equation}
 \operatorname{FP}_{\eps=0}\int_q^{(D)}(q^2)^{1-\om}\ip dk
 \frac{k_-^2(k+p)_-^2}{(k^2)^2(k+p)^2(k+q)^2}
 =\frac{p_-^4(p^2)^{\om-1}}{96\pi^2\om}\,[1+o(1)].
 \label{eq:D-adj-leading}
\end{equation}
The pole $1/\om$ cancels the small coefficient $b_\om^{-1}$ of the
induced line. With the symmetry factor and the four orderings, the
diagrams of Fig.~\ref{fig:auxiliary}(a) are $-8/b_\om$ times this
finite part,
\begin{equation}
 -\frac8{b_\om}\,\frac{p_-^4(p^2)^{\om-1}}{96\pi^2\om}
 \longrightarrow-\frac{p_-^4}{6\pi p^2}=-2\stressfactor.
 \label{eq:D-single-value}
\end{equation}
The box of Fig.~\ref{fig:auxiliary}(b) has no such pole. Its subtracted
integral stays bounded, so the factor $b_\om^{-1}$ sends it to zero, as
shown below~\eqref{eq:D-alt-residue}.

The pole in~\eqref{eq:D-adj-leading} comes from a soft fundamental
scalar, the line $k+q$ between the two vertices of $D$, and it survives
only because DDR keeps the dimension $d$ of the fundamental loop
distinct from the dimension $d-\eps$ of the induced loop. In the exact
parameter integral~\eqref{eq:D-adj-exact} it comes from the factor
$\Gamma(\om-\eps/2)$ of~\eqref{eq:D-Aeps}, the IR factor of a massless
scalar in $d-\eps$ dimensions. The term of this factor linear in
$\eps$, multiplied by the UV pole $1/\eps$ of the induced loop,
survives the finite part and gives $\psi(\om)\sim-1/\om$, which would
be lost if we set the two dimensions equal before the subtraction.

\begin{figure}[htbp]
\centering
\begin{tikzpicture}[font=\scriptsize,every node/.style={inner sep=2pt}]
 \begin{scope}
  \coordinate (tl) at (-.9,0);
  \coordinate (tr) at (.9,0);
  \coordinate (tt) at (0,1.4);
  \draw[line width=3pt,gray!30] (tl)--(tr);
  \draw[hyp scalar] (tl)--(tt)--(tr)--(tl);
  \tins{tt}\vins{tl}\vins{tr}
  \draw[aux] (-1.55,0)--(tl);
  \draw[aux] (tr)--(1.55,0);
  \draw[->] (0,2.1)--(0,1.53);
  \node at (0,2.28) {$p$};
  \node at (-.9,.85) {$k$};
  \node at (.9,.85) {$k+p$};
  \node at (0,-.32) {$k-q$};
  \node at (-1.3,-.25) {$q$};
  \node at (1.3,-.25) {$q+p$};
  \node[align=center] at (0,-.95) {(a) Soft scalar opposite $\mathcal T$\\in each triangle};
 \end{scope}
 \begin{scope}[xshift=4.2cm]
  \coordinate (ul) at (-.65,1.05);
  \coordinate (ur) at (.65,1.05);
  \coordinate (ut) at (0,1.85);
  \coordinate (dl) at (-.65,.05);
  \coordinate (dr) at (.65,.05);
  \coordinate (dt) at (0,-.75);
  \draw[line width=3pt,gray!30] (ul)--(ur);
  \draw[line width=3pt,gray!30] (dl)--(dr);
  \draw[hyp scalar] (ul)--(ut)--(ur)--(ul);
  \draw[hyp scalar] (dl)--(dt)--(dr)--(dl);
  \tins{ut}\tins{dt}
  \vins{ul}\vins{ur}\vins{dl}\vins{dr}
  \draw[aux] (ul)--(dl);
  \draw[aux] (ur)--(dr);
  \node at (-1.05,.55) {$G_D$};
  \node at (1.05,.55) {$G_D$};
  \node[align=center] at (0,-1.35) {(b) Two soft poles compensate\\the two induced coefficients};
 \end{scope}
 \draw[->,thick] (5.75,.55)--(6.85,.55);
 \node at (6.3,.85) {DDR};
 \begin{scope}[xshift=8.5cm]
  \draw[thick] (0,1.45) to[out=160,in=200] (0,-.35);
  \draw[thick] (0,1.45) to[out=20,in=-20] (0,-.35);
  \tins{0,1.45}\tins{0,-.35}
  \draw[->] (0,2.1)--(0,1.58);
  \draw[->] (0,-1)--(0,-.48);
  \node at (-1.1,.55) {$1/q^2$};
  \node at (1.3,.55) {$1/(q+p)^2$};
  \node[align=center] at (0,-1.55) {(c) The bubble integral\\of \eqref{eq:D-double-limit}};
 \end{scope}
\end{tikzpicture}
\caption{How the auxiliary diagram with two induced lines survives. The
shaded scalar line carries small momentum $k-q$, and its IR pole gives
the limit~\eqref{eq:triangle-soft-limit} of the triangle. With both
triangles in this limit, the DDR limit reduces the diagram to the
bubble integral on the right. The other momentum regions are controlled
by~\eqref{eq:D-fixed}--\eqref{eq:D-moving} and the bounds after them.}
\label{fig:direct-soft}
\end{figure}
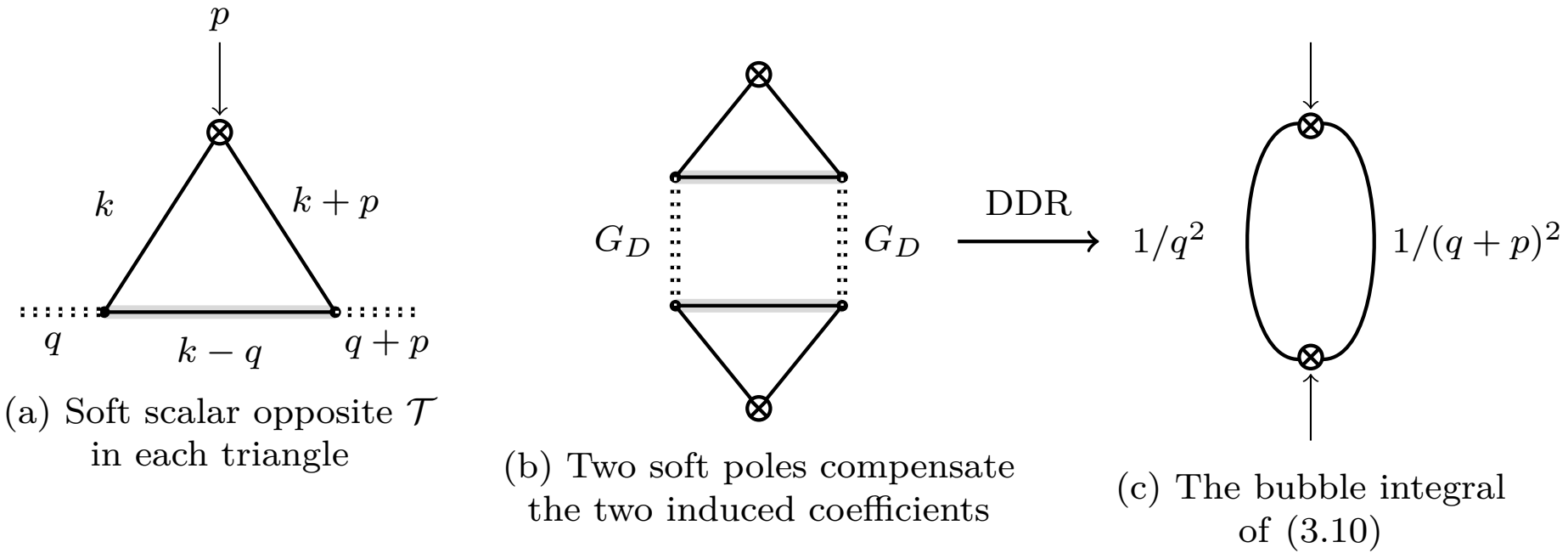

In Fig.~\ref{fig:auxiliary}(c) each of the two fundamental loops is the
triangle
\begin{equation}
 M(q,p)=\ip d k
  \frac{k_-(k+p)_-}{k^2(k+p)^2(k-q)^2}.
 \label{eq:M}
\end{equation}
The scalar line opposite the stress insertion becomes soft at $k=q$,
and at fixed nonexceptional physical momentum its IR pole gives
\begin{equation}
 \frac{2M(q,p)}{b_\om}
 \longrightarrow\frac{q_-(q+p)_-}{q^2(q+p)^2}.
 \label{eq:triangle-soft-limit}
\end{equation}
In this way each of the two triangles compensates the small
coefficient of one induced line, and what is left is the bubble of
Fig.~\ref{fig:direct-soft}(c), with momenta $q$ and $q+p$ on its two
lines.

Before we integrate this limit over $q$, we must also control large
$q$ and the regions near $q^2=0$ and $(q+p)^2=0$. At large $q$ the
terms that could survive the small coefficients of the induced lines,
with coefficients~\eqref{eq:D-fixed} and~\eqref{eq:D-moving}, are of
order $\om$, and the bounds after~\eqref{eq:D-moving} show that nothing
else survives. The result is
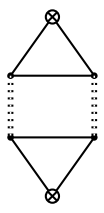
\begin{equation}
 \smallgraph{\overviewAuxc}=2\ip2q\,\frac{q_-^2(q+p)_-^2}{q^2(q+p)^2}
          =2\,\frac{p_-^4}{4\pi p^2}\,\frac{\Gamma(2)^2}{\Gamma(4)}=\stressfactor,
 \label{eq:D-double-limit}
\end{equation}
which is the same integral as the free scalar bubble.

\subsection{The gauge field}
\label{sec:gauge}

We work in the generalised Feynman gauge $\xi=1$
of~\eqref{eq:gauge-fixing}, in which the induced gauge
propagator~\eqref{eq:G0} is proportional to $\delta_{\mu\nu}$. The
diagrams with the gauge field $A$ are the four with one induced line
and the one with two in the third line of~\eqref{eq:diagram-sum}. They
are drawn in Fig.~\ref{fig:gauge-one}(a), (b), (d),
(e) and Fig.~\ref{fig:gauge-two}. Besides the vertices of $H$ and
$\lambda_L$ with one gauge field, they contain the seagull
$H^\dagger AAH$ and the vertices $hA$ and $hAA$ of
Fig.~\ref{fig:feynman-rules}, at which the stress tensor meets one or
two gauge fields, and the gauge propagator has a longitudinal part.
Their integrands therefore differ from those of $D$, but once integrated they give the same values as one real component of
$D$: $-2$ with one induced line, like Fig.~\ref{fig:auxiliary}(a) and
(b), and $+1$ with two, like Fig.~\ref{fig:auxiliary}(c). Rather than
evaluate the gauge diagrams directly, we calculate their
difference from the auxiliary diagrams,~\eqref{eq:rw-gauge-corrected}
with one induced line and~\eqref{eq:gauge-double-exact} with two, and
show that it vanishes in the DDR limit.

With one induced line, the numerators of the boxes of
Fig.~\ref{fig:gauge-one}(a) and (b) are those of the auxiliary boxes
plus terms equal to a propagator denominator~\eqref{eq:rw-gauge-dimensions}.
These terms cancel a propagator and leave triangles, which in turn
cancel against the diagrams of Fig.~\ref{fig:gauge-one}(d) and (e),
with an $hA$ vertex. What remains of the difference contains squares of
the fundamental loop momentum outside the physical plane, and by
\eqref{eq:rw-gauge-corrected}--\eqref{eq:gauge-inner} its finite part
is of order $\om$,
\begin{equation}
 \operatorname{FP}_{\eps=0}\Bigl[\smallgraph{\overviewGaugeOnea}
 +\smallgraph{\overviewGaugeOneb}
 +\smallgraph{\overviewGaugeOned}
 +\smallgraph{\overviewGaugeOnee}
 -\smallgraph{\overviewAuxa}-\smallgraph{\overviewAuxb}\Bigr]
 =-\frac{4\om}{3\pi}\,\frac{p_-^4}{p^2}\,[1+o(1)]\longrightarrow0.
 \label{eq:gauge-one-main}
\end{equation}
The $\eps$ directions of the fundamental loop give a finite
integral~\eqref{eq:gauge-inner}, which changes the coefficient of this
term of order $\om$ but not its limit.

With two induced lines, each end of the diagram is a fundamental loop
with one stress insertion and two gauge legs. There are five such
loops, drawn in Fig.~\ref{fig:gauge-two}(a)--(e): the scalar and
fermion triangles (a) and (d), the scalar loop (b) with the seagull
vertex, and the loops (c) and (e), in which the stress tensor meets one
gauge field at an $hA$ vertex. Their sum is the derivative $K_h$ of the
kernel~\eqref{eq:source-extension}, drawn as a shaded blob in
Fig.~\ref{fig:gauge-two}(f), so the diagram (f) contains all the
products of (a)--(e) at its two ends. As for $D$ in
Fig.~\ref{fig:direct-soft}, the IR pole of the soft scalar $H$ at each
end compensates the small coefficient of one induced line. The part of
$K_h$ enhanced by this pole is
\begin{equation}
 K_h\longrightarrow4\Nf b_\om\,(P_qn_-)\otimes(P_{q+p}n_-),
 \qquad\qquad (P_q)_{\mu\nu}=\delta_{\mu\nu}-\frac{q_\mu q_\nu}{q^2},
 \label{eq:gauge-endpoint-main}
\end{equation}
where $P_q$ projects transversely to the gauge momentum $q$ at one leg
and $P_{q+p}$ to the momentum $q+p$ at the other, and $n_-$ is the
null vector of the stress insertion. Gauge invariance of the
fundamental loop makes the sum of (a)--(e), and not the triangles
alone, transverse to both gauge momenta. Since $n_-^2=0$, the projected
vector has $(P_qn_-)^2=-q_-^2/q^2$, and joining the two ends with the
propagators $G_A$ in~\eqref{eq:gaussian} gives the integrand
$2q_-^2(q+p)_-^2/[q^2(q+p)^2]$ of the auxiliary
diagram~\eqref{eq:D-double-limit}. The other terms of $K_h$ have tensor
components outside the physical plane, and they do not change the
integral, as the exact difference~\eqref{eq:gauge-double-exact}, the
tensor subtraction~\eqref{eq:rw-soft-tensor} and the bounds after them
show, so that
\begin{equation}
 \lim_{\rm DDR}\Bigl(\smallgraph{\overviewGaugeTwof}
 -\smallgraph{\overviewAuxc}\Bigr)=0.
 \label{eq:gauge-two-main}
\end{equation}

\subsection{The right gauginos}
\label{sec:right}

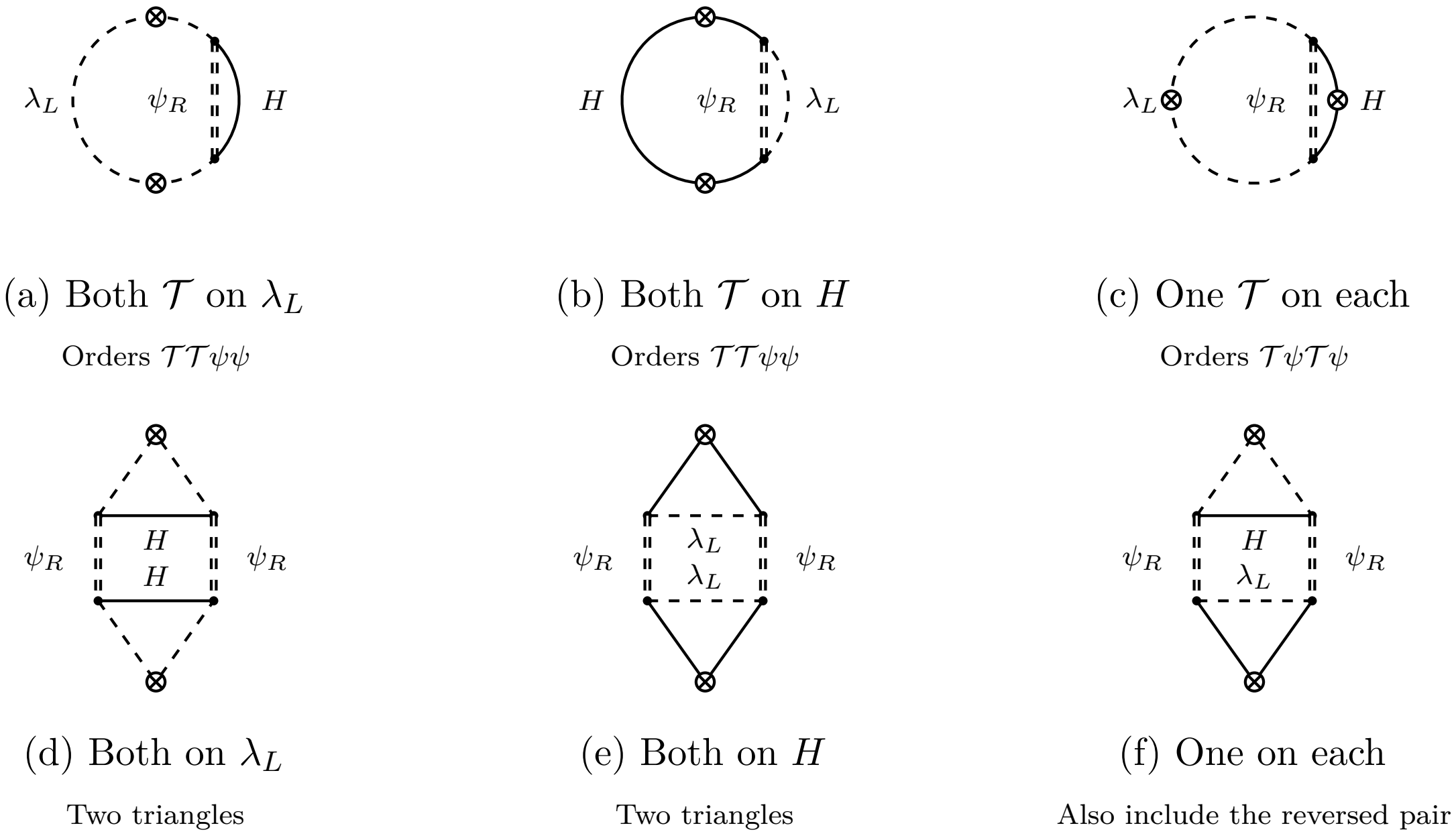
\begin{figure}[htbp]\centering
\begin{minipage}[t]{.315\linewidth}\centering
\drawRighta\\[-2pt]{\small (a) Both $\mathcal T$ on $\lambda_L$}\\[2pt]{\scriptsize Orders $\mathcal T\mathcal T\psi\psi$}
\end{minipage}
\hfill
\begin{minipage}[t]{.315\linewidth}\centering
\drawRightb\\[-2pt]{\small (b) Both $\mathcal T$ on $H$}\\[2pt]{\scriptsize Orders $\mathcal T\mathcal T\psi\psi$}
\end{minipage}
\hfill
\begin{minipage}[t]{.315\linewidth}\centering
\drawRightc\\[-2pt]{\small (c) One $\mathcal T$ on each}\\[2pt]{\scriptsize Orders $\mathcal T\psi\mathcal T\psi$}
\end{minipage}
\par\medskip
\begin{minipage}[t]{.315\linewidth}\centering
\drawRightd\\[-2pt]{\small (d) Both on $\lambda_L$}\\[2pt]{\scriptsize Two triangles}
\end{minipage}
\hfill
\begin{minipage}[t]{.315\linewidth}\centering
\drawRighte\\[-2pt]{\small (e) Both on $H$}\\[2pt]{\scriptsize Two triangles}
\end{minipage}
\hfill
\begin{minipage}[t]{.315\linewidth}\centering
\drawRightf\\[-2pt]{\small (f) One on each}\\[2pt]{\scriptsize Also include the reversed pair}
\end{minipage}
\begin{equation}
 \underbrace{(a)+(b)+(c)}_{\text{one induced line}}=-4,\qquad\qquad
 \underbrace{(d)+(e)+(f)}_{\text{two induced lines}}=+2.
 \label{eq:right-panels}
\end{equation}
\caption{Right-gaugino exchanges, with the stress insertions on the
fundamental scalar $H$ and the fundamental fermion $\lambda_L$. The
panels include the two independent complex components of $\psi_R$
and both orders of the labelled sources. The diagrams (a)--(c) with one
induced line sum to $-4$, and the diagrams (d)--(f) with two, with the
reversed mixed pair in (f), sum to $+2$.}
\label{fig:right}
\end{figure}

A right gaugino $\psi_R$ joins $H$ to $\lambda_L$, so in its diagrams,
the last line of~\eqref{eq:diagram-sum}, the stress tensor can sit on
an $H$ or a $\lambda_L$ line of the fundamental loop. There are three
diagrams with one induced line and three with two, drawn in
Fig.~\ref{fig:right}. Rather than evaluate them from the start, we
relate them to diagrams we know already, those of $D$ in
Fig.~\ref{fig:auxiliary} and the $\psi_R$ exchanges in the calculation
of the R-current level~\cite{CurrentCalculation}.

The two calculations are related through the numerators. Summed over
the positions of the two stress insertions, the fundamental loops of
Fig.~\ref{fig:right} reduce, by~\eqref{eq:R-source}, to the fundamental
loops of $D$ in~\eqref{eq:D-summary} and to the loops
of~\cite{CurrentCalculation}, in which the left
R-current takes the place of the stress tensor. In the orders of
Fig.~\ref{fig:right}(a) and (b), where the two stress insertions are
next to each other, the reduction uses
\begin{equation}
 (2k+p)_-^2-4(k+p)_-(k-q)_-=p_-^2+4q_-(k+p)_-,
 \label{eq:R-numerator}
\end{equation}
where the first term on the right gives the current diagram, and the
second, whose factor $q_-$ combines with the numerator $q_+$ of
$G_{\psi_R}$, gives the box of $D$ in Fig.~\ref{fig:auxiliary}(a). Counting the two complex
components of $\psi_R$, the diagrams of Fig.~\ref{fig:right} therefore
satisfy
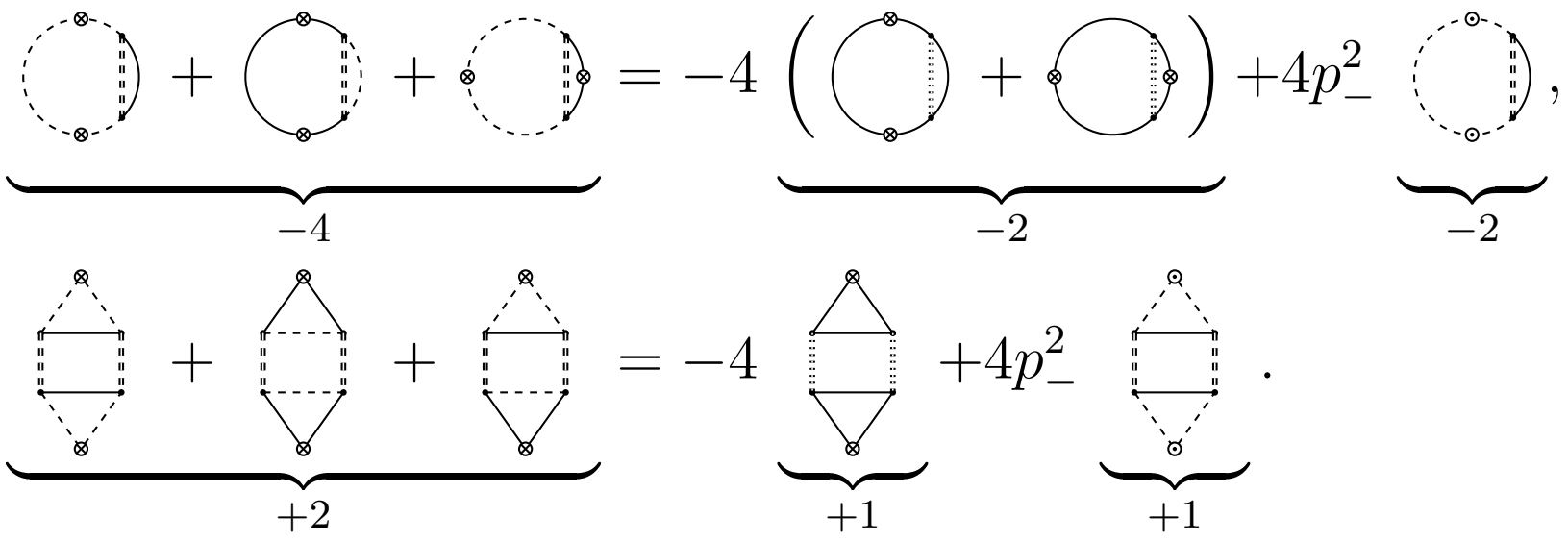
\begin{equation}
\begin{aligned}
 \underbrace{\smallgraph{\overviewRighta}+\smallgraph{\overviewRightb}
 +\smallgraph{\overviewRightc}}_{-4}
 &=-4\,\underbrace{\Bigl(\smallgraph{\overviewAuxa}
 +\smallgraph{\overviewAuxb}\Bigr)}_{-2}
  +4p_-^2\,\underbrace{\smallgraph{\overviewCurrenta}}_{-2},\\
 \underbrace{\smallgraph{\overviewRightd}+\smallgraph{\overviewRighte}
 +\smallgraph{\overviewRightf}}_{+2}
 &=-4\,\underbrace{\smallgraph{\overviewAuxc}}_{+1}
  +4p_-^2\,\underbrace{\smallgraph{\overviewCurrentb}}_{+1}.
\end{aligned}
 \label{eq:R-values}
\end{equation}
A circled dot is an insertion of the Cartan component $J^3$ of the left
R-current, normalised as in~\cite{CurrentCalculation}, and the current
diagrams are the single and double $\psi_R$ exchanges
of~\cite{CurrentCalculation}, which contribute $-2$ and $+1$ to the
level by (4.2) of~\cite{CurrentCalculation}. The numbers
under the diagrams with stress insertions are in units of
$p_-^4/(12\pi p^2)$, and those under the current diagrams are their
contributions to the level $k$, without the colour factor $\Nc^2$.
By~\eqref{eq:susy-comparison}, $4p_-^2$ times a current diagram is six
times its contribution to the level, in units of $p_-^4/(12\pi p^2)$,
so~\eqref{eq:R-values} reads $-4=-4(-2)+6(-2)$ and
$+2=-4(+1)+6(+1)$.

One subtlety remains. The vertices with the stress source are the
derivatives of the kernel~\eqref{eq:source-extension}, whose inverse at
$h=0$ is $G_0$, but for the gauginos the product of $G_0$ with the kernel
$K[0]$ of the fundamental loop is not one. Since the numerator of
$G_{\psi_R}$ lies in the physical plane while the kernel keeps the full
continued square, their product is the weight
\begin{equation}
 \frac{q_+q_-}{q^2}
        =1-\frac{\widehat q^{\,2}}{q^2}.
 \label{eq:chi}
\end{equation}
Contracting~\eqref{eq:R-source} with the gaugino propagators therefore
weights the auxiliary integrals in~\eqref{eq:R-values} by~\eqref{eq:chi}
at $q$, with one induced line, or at $q$ and $q+p$, with two. The weight
differs from one only through the components outside the physical
plane, but these can multiply poles of the regulated integrals, so we
evaluate the difference. It vanishes in the DDR
limit~\eqref{eq:rw-weighted-zero}, and~\eqref{eq:R-values} holds with
the unweighted auxiliary values~\eqref{eq:D-summary}.

The current diagrams survive for the same reason as the diagrams
here, because a soft $H$ line compensates each
induced coefficient. With these values,
\eqref{eq:R-values} gives the right-gaugino row of
Table~\ref{tab:stress}. We repeat the two
integrals of~\cite{CurrentCalculation}
in~\eqref{eq:psi-one-integral}--\eqref{eq:psi-two-value}, because the
integrals~\eqref{eq:scalar-one-zero} and~\eqref{eq:scalar-two-integral}
of $\phi$ and $\psi_L$ need the same steps.

\subsection{The scalars and left gauginos}
\label{sec:scalar-left}

The four real scalars $\phi$ and the two complex left gauginos
$\psi_L$ give the row of zeros in Table~\ref{tab:stress}, and for this
reason their diagrams are left out of~\eqref{eq:diagram-sum}. They are
drawn in Fig.~\ref{fig:scalar-left}. With one induced line the
diagrams of each field sum to zero separately,
Fig.~\ref{fig:scalar-left}(a)--(c), and with two induced lines the sum
over both fields vanishes, Fig.~\ref{fig:scalar-left}(d)--(g), once the
vertex $H^\dagger\phi\phi H$ of the scalar potential is included in the
fundamental loops of $\phi$~\eqref{eq:scalar-left-panels}.

The two fields are related already in their fundamental loops with one
stress insertion. A left gaugino $\psi_L$ joins $H$ to $\lambda_R$, and since
$\lambda_R$ has no stress vertex, its loop is the triangle at either end
of Fig.~\ref{fig:scalar-left}(g), with the insertion between two $H$
lines and a $\lambda_R$ line opposite, the integral $C$
of~\eqref{eq:CE}. The scalar $\phi$ joins
$\lambda_L$ to $\lambda_R$ through the Yukawa couplings, with the
stress insertion on $\lambda_L$, and also couples to $H$ through the
scalar potential, Fig.~\ref{fig:scalar-left}(d)--(f). The loop with the
vertex of the potential cancels the part of the Yukawa triangle with
only two propagators, and what is left is $(2q+p)_-$ times $C$, minus
twice the same integral with the numerator $(k-q)_+$ of the $\lambda_R$
line replaced by the square of the components of $k-q$ outside the
physical plane, the integral $E$ of~\eqref{eq:CE}, as~\eqref{eq:phiL-source}
shows. In the sum over the components of both fields, the terms
without $E$ vanish on their own, by~\eqref{eq:scalar-one-zero} with one
induced line and by~\eqref{eq:scalar-two-integral} with two.

What is left contains $E$ once with one induced line, and once or twice
with two, in the remainders $\Pi_1$ and $\Pi_2$
of~\eqref{eq:phiL-remainders}. The square of
the complementary components in $E$ vanishes in two dimensions but
multiplies poles of the regulated integrals, so we evaluate these
remainders. By~\eqref{eq:phiL-single-zero}
and~\eqref{eq:rw-scalar-double-zero} they vanish in the DDR limit,
\begin{equation}
 \lim_{\rm DDR}\Pi_1=0,\qquad\qquad
 \lim_{\rm DDR}\Pi_2=0.
 \label{eq:phiL-main-zero}
\end{equation}
As for the gauge diagrams in~\eqref{eq:gauge-one-main}, the
calculation with one induced line has to keep the finite contribution
of the $\eps$ directions of the fundamental loop, the last term
of~\eqref{eq:phiL-single-KE}. With two induced lines the poles of the
two regions at large induced momentum, where the fundamental loop
momentum is of order $q$ or stays of order $p$, combine before the
integration~\eqref{eq:rw-CE-hard-poles}, and the bounds
after~\eqref{eq:rw-connection} show that nothing else survives.

With these results the entries of Table~\ref{tab:stress} sum to $-6$,
which cancels the free adjoint term in~\eqref{eq:cmin}. Exchanging the
two physical null components, together with the chiral fields paired
with them, gives the same coefficient for the other chirality
(appendix~\ref{app:direct-inventory}), so $c_R=c_L$. In the next
section we show that this coefficient is the central charge.
\section{Why the coefficient is the central charge}
\label{sec:local}

The diagrams of~\eqref{eq:diagram-sum} give the coefficient $c_L$ of~\eqref{eq:TT} for one particular operator, the matter stress tensor
$\mathcal T_{\min}$ of~\eqref{eq:stress-source}, which we obtained by
varying the matter action with respect to the metric. The coefficient $c_L$
is the central charge only if $\mathcal T_{\min}$ is the stress tensor
of the conformal field theory, the operator that generates conformal
transformations with the right normalisation.

The stress tensor of the conformal field theory could differ from
$\mathcal T_{\min}$ in two ways, each of which would change $c_L$. A finite renormalisation of the scalar or
fermion kinetic term would rescale part of the operator. An improvement
term would add a total second derivative, and the fundamental scalar
makes one available: since $H$ has engineering dimension zero, so does
the density $U=\tfrac12H^\dagger H$, and $\partial_-^2U$ has the
dimension and spin of $\mathcal T$. In two dimensions such an improvement can be
physical: the background charge of a linear dilaton changes the central charge,
and it appears in the throat of this same theory near the Higgs-branch
singularity~\cite{Aharony:1999dw}. If either change had a coefficient of
relative order $\Nc/\Nf$, it would shift the free two-point
function, of order $\Nc\Nf$, at order $\Nc^2$, the order of the
induced contributions in Table~\ref{tab:stress}. Since the source $h$
is an internal singlet and even under charge conjugation, only three
changes with finite coefficients are allowed at quadratic order in the
matter fields,
\begin{equation}
  \delta \mathcal T=\frac{\Nc}{\Nf}\Bigl[z_B(\nabla_-H^\dagger)\nabla_-H
 +z_F\bigl(\bar\lambda_L\nabla_-\lambda_L-(\nabla_-\bar\lambda_L)\lambda_L\bigr)
 +z_U\partial_-^2U\Bigr].
 \label{eq:quadratic-changes}
\end{equation}
The first two rescale the scalar and fermion terms of $\mathcal T_H$
in~\eqref{eq:fundamental-stress-covariant}, and the third is the
improvement. The derivatives of the number currents of $H$ and $\lambda_L$ have
the same dimension and spin, but they are odd under charge conjugation
and cannot mix with the stress tensor, as their
vertices~\eqref{eq:local-reversal-vertices} show. Since $H$ has
dimension zero, terms with four or more matter fields, such as $U$
times the operators in~\eqref{eq:quadratic-changes}, are allowed as
well, and the trees~\eqref{eq:local-four-trees} and the
count~\eqref{eq:local-tree-count} exclude them.

To exclude these changes we need an identity that is sensitive to all
three. Translation invariance fixes the normalisation of a stress
tensor but not an improvement~\cite{Callan:1970ze}: the improvement
$(\partial_a\partial_b-\delta_{ab}\partial^2)U$ is identically
conserved, so it does not change the momentum, and the translation Ward
identity cannot see it. Its trace, however, does not vanish, and for a
conserved stress tensor a vanishing trace is the same condition as a
chiral null component, $\partial_+\mathcal T=0$. We therefore use the
conformal Ward identity on fundamental matter lines, which relates the
stress vertex to the self-energies of the matter fields and detects the
improvement as well as the two normalisations.

\subsection{The Ward identity on a matter line}
\label{sec:local-identity}

Away from other insertions $\partial_+\mathcal T=0$, but next to
another field $\partial_+\mathcal T$ has contact terms, fixed by how that field
transforms under a local coordinate change, and the Ward identity
states what these contact terms are. We derive it as one derives the
Ward--Takahashi identity of QED, with a coordinate change in place of
the gauge transformation. Under a local change of the two coordinates of the physical
plane, with parameter $\varepsilon$, the fundamental fields transform as
\begin{equation}
 \delta_\varepsilon H=\varepsilon\partial_-H,\qquad\qquad
 \delta_\varepsilon\lambda_L
 =\varepsilon\partial_-\lambda_L
       +\tfrac12(\partial_-\varepsilon)\lambda_L,
 \label{eq:local-probe-transformations}
\end{equation}
so that $H$ has weight zero and $\lambda_L$ weight $1/2$, and the same
holds for their conjugates. The other fields have weight zero
($\lambda_R$), $1/2$ ($\phi$ and $\psi_R$) or one ($D$ and $\psi_L$),
and the gauge field transforms by its Lie derivative,
\begin{equation}
 \delta_\varepsilon A_\mu=\varepsilon\partial_-A_\mu
                     +(\partial_\mu\varepsilon)A_- .
 \label{eq:coordinate-A}
\end{equation}
Interactions without
derivatives, such as $H^\dagger DH$, then have total weight one and
vary by a total derivative, while covariant derivatives transform as
ordinary ones. Since the vector multiplet has no kinetic term, the
action changes only through the kinetic terms of the matter fields and
the gauge fixing,
\begin{equation}
 \delta_\varepsilon S=\tfrac12\int\dd^dx\,(\partial_+\varepsilon)
 \mathcal T_{\min}+\mathcal Y+E_{\rm gf}.
 \label{eq:local-dS}
\end{equation}
The breaking term $\mathcal Y$ arises because $\varepsilon$ depends
only on the two coordinates of the physical plane, while the regulated
kinetic terms contain derivatives in all $d$ dimensions, including the
$d-2=2\om$ directions outside the plane, which we mark with a hat as
in~\eqref{eq:hat}. For $H$ it is the kinetic term outside the plane
multiplied by $-\partial_-\varepsilon$,
\begin{equation}
 \mathcal Y\supset-\frac12\int\dd^dx\,(\partial_-\varepsilon)\,
 (\widehat\nabla H)^\dagger\cdot\widehat\nabla H,
 \label{eq:local-Y-scalar}
\end{equation}
whose tree-level vertex gives the residual~\eqref{eq:local-tree-residual}
below, and for the fermions it comes in the same way from the parts
$\ii\widehat k^{\,2}/k_-$ and $\ii\widehat k^{\,2}/k_+$ of the regulated
inverse propagators $\ii k^2/k_-$ and $\ii k^2/k_+$ of $\lambda_L$ and
$\lambda_R$~\eqref{eq:fundamental-propagators}.
The term $E_{\rm gf}$ is the variation of the nonlocal gauge
fixing~\eqref{eq:gauge-fixing}. It is BRST exact, but at the ends of an
open line of charged matter it acts as a gauge
transformation~\eqref{eq:gf-Omega}.

The first term of~\eqref{eq:local-dS} is the source term
of~\eqref{eq:stress-source} with $\tfrac12\partial_+\varepsilon$ in
place of $h$, so the coordinate change of the fields together with the
shift $h\to h-\tfrac12\partial_+\varepsilon$ of the source leaves the
action unchanged up to $\mathcal Y$ and $E_{\rm gf}$. Changing
variables in the regulated path integral therefore equates the
variation of the fields at the other insertions with the insertion of
$\mathcal Y+E_{\rm gf}$. Since the change is linear in the fields, its
Jacobian does not depend on them.

We apply the identity to an open matter line, with momentum $k$ entering the
stress vertex and $l=k+p$ leaving it, and amputate the external legs
with their full propagators. In momentum space, with Fourier factors
$e^{\ii p\cdot x}$, the effective action of $H$ contains the two terms
\begin{equation}
 \ip dk\,H^\dagger(k)\Gamma_B(k)H(k)
 +\ip dk\ip2p\,h(p)H^\dagger(l)\Gamma_{h,B}H(k),
\end{equation}
where $\Gamma_B$ is the full inverse propagator of $H$, $k^2/2$
by~\eqref{eq:fundamental-propagators} minus the self-energy of $H$, and
$\Gamma_{h,B}$ is the amputated stress vertex, equal to $k_-l_-$ at
tree level (Fig.~\ref{fig:feynman-rules}). The coordinate change moves
$H$ from momentum $k$ to $l$ with the factor $\ii k_-\varepsilon(p)$
and $H^\dagger$ from $l$ to $k$ with the factor
$-\ii l_-\varepsilon(p)$, while the source shifts by
$-\tfrac12\ii p_+\varepsilon(p)$. The two terms therefore vary by
\begin{equation}
 \ii\varepsilon(p)H^\dagger(l)\bigl[k_-\Gamma_B(l)-l_-\Gamma_B(k)\bigr]H(k)
 \qquad\text{and}\qquad
 -\frac{\ii p_+}{2}\,\varepsilon(p)H^\dagger(l)\Gamma_{h,B}H(k),
\end{equation}
under the same integrals. The identity requires their sum to equal the
insertions of $\mathcal Y$ and $E_{\rm gf}$ on the $H$ line, whose
amputated parts are $\mathcal Y_B$ and $E_B$. For $\lambda_L$ the
weight $1/2$ adds $\tfrac12p_-$ to $k_-$ and subtracts it from $l_-$,
so that both factors become $(k_-+l_-)/2$. Multiplying by $2\ii$, we
obtain the Ward identities on the two lines,
\begin{equation}
 \begin{aligned}
 \mathcal R_B&=p_+\Gamma_{h,B}
       -2\bigl[k_-\Gamma_B(l)-l_-\Gamma_B(k)\bigr]-2\ii E_B
       =2\ii\mathcal Y_B,\\
 \mathcal R_F&=p_+\Gamma_{h,F}
       -(k_-+l_-)\bigl[\Gamma_F(l)-\Gamma_F(k)\bigr]-2\ii E_F
       =2\ii\mathcal Y_F,
 \end{aligned}
 \label{eq:open-residuals}
\end{equation}
where $\Gamma_F$ and $\Gamma_{h,F}$ are the full inverse propagator and
the amputated stress vertex on the $\lambda_L$ line, and all terms are
taken through the first induced order. The residuals vanish in the
DDR limit~\eqref{eq:ordered} if $\mathcal Y_B$ and $\mathcal Y_F$
do.

At tree level we can see how the identity works and where the regulator
breaks it. The free vertex on the $H$ line is $k_-l_-$, while the
inverse propagator $\Gamma_B(k)=k^2/2$ contains the full continued
square $k^2=k_+k_-+\widehat k^{\,2}$ of~\eqref{eq:hat}. Since $p$ lies
in the physical plane, $\widehat l^{\,2}=\widehat k^{\,2}$, and the
scalar residual is
\begin{equation}
 \mathcal R_B^{\rm tree}=p_+k_-l_--\bigl(k_-l^2-l_-k^2\bigr)
 =p_-\widehat k^{\,2},
 \label{eq:local-tree-residual}
\end{equation}
which is $2\ii$ times the tree-level $\mathcal Y_B$. If we divide
by $k^2l^2$, the identity takes the familiar form of a Ward identity,
\begin{equation}
 p_+\,\frac{k_-l_-}{k^2l^2}=\frac{k_-}{k^2}-\frac{l_-}{l^2}
 +\frac{p_-\widehat k^{\,2}}{k^2l^2}.
 \label{eq:local-tree-propagators}
\end{equation}
Without its last term this is the Ward--Takahashi identity of QED, with
the factors $k_-$ and $l_-$ fixed by the
weights~\eqref{eq:local-probe-transformations} in place of the charge:
the first two terms on the right are the contact terms of
$\partial_+\mathcal T$ at the two external points. For $\lambda_L$,
whose propagator is $-\ii k_-/k^2$ by~\eqref{eq:fundamental-propagators}
and whose stress vertex is $\ii(k+l)_-$, the same steps, divided by
$(k+l)_-$, give
\begin{equation}
 -\ii p_+\frac{k_-l_-}{k^2l^2}
 +\ii\left(\frac{k_-}{k^2}-\frac{l_-}{l^2}\right)
 =-\ii p_-\frac{\widehat k^{\,2}}{k^2l^2}.
 \label{eq:fermion-chirality-tree}
\end{equation}
The last terms of~\eqref{eq:local-tree-propagators}
and~\eqref{eq:fermion-chirality-tree} vanish for physical external
momenta, but inside a loop they carry the loop momentum and, like
numerators containing $\widehat q^{\,2}$~\eqref{eq:hat}, can cancel a pole of a regulated integral and
leave a finite term. The question is whether they survive the DDR limit
at the first induced order.

\begin{figure}[H]
\centering
\begin{tikzpicture}[x=.7cm,y=.78cm,font=\small]
 \begin{scope}[shift={(0,0)}]
  \draw[hyp scalar] (-1.2,0)--(1.2,0);
  \draw[aux] (-.65,0) to[out=65,in=115] (.65,0);
  \vins{-.65,0}\vins{.65,0}\tins{0,0}
  \node at (0,.95) {$D$};
  \node[below] at (-1.0,0) {$k$};
  \node[below] at (1.0,0) {$l$};
  \node at (0,-.95) {(a)};
 \end{scope}
 \node at (1.65,.25) {$+$};
 \begin{scope}[shift={(3.3,0)}]
  \draw[hyp scalar] (-1.2,0)--(1.2,0);
  \vins{-.65,0}\vins{.65,0}
  \draw[aux] (-.65,0)--(-.55,.75);
  \draw[aux] (.65,0)--(.55,.75);
  \draw[hyp scalar] (-.55,.75)--(0,1.4)--(.55,.75)--cycle;
  \vins{-.55,.75}\vins{.55,.75}\tins{0,1.4}
  \node at (-.95,.45) {$D$};
  \node at (.95,.45) {$D$};
  \node[below] at (-1.0,0) {$k$};
  \node[below] at (1.0,0) {$l$};
  \node at (0,-.95) {(b)};
 \end{scope}
 \draw[decorate,decoration={brace,amplitude=4pt}] (-1.3,1.75)--(4.6,1.75)
   node[midway,above=4pt] {$p_+\Gamma_{h,B}$};
 \node at (5.25,.25) {$+$};
 \begin{scope}[shift={(7.3,0)}]
  \draw[hyp scalar] (-1.2,0)--(1.2,0);
  \draw[aux] (-.65,0) to[out=65,in=115] (.65,0);
  \vins{-.65,0}\vins{.65,0}
  \node at (0,.95) {$D$};
  \node[below] at (0,-.05) {$k$ or $l$};
  \node at (0,-.95) {(c)};
 \end{scope}
 \draw[decorate,decoration={brace,amplitude=4pt}] (6.0,1.75)--(8.6,1.75)
   node[midway,above=4pt] {$-2[k_-\Gamma_B(l)-l_-\Gamma_B(k)]$};
 \node at (9.6,.25) {$+$};
 \begin{scope}[shift={(11.4,0)}]
  \draw[hyp scalar] (-1.2,0)--(.8,0);
  \draw[gluon] (-.5,0) to[out=70,in=110] (.92,.11);
  \vins{-.5,0}
  \draw[thick,fill=white] (.8,-.12) rectangle (1.04,.12);
  \node at (.2,.95) {$A$};
  \node[below] at (-1.0,0) {$k$};
  \node[below] at (.92,-.14) {$l$};
  \node at (0,-.95) {(d)};
 \end{scope}
 \draw[decorate,decoration={brace,amplitude=4pt}] (10.1,1.75)--(12.7,1.75)
   node[midway,above=4pt] {$-2\ii E_B$};
 \node at (13.4,.25) {$=$};
 \begin{scope}[shift={(15.1,0)}]
  \draw[hyp scalar] (-1.2,0)--(1.2,0);
  \draw[aux] (-.65,0) to[out=65,in=115] (.65,0);
  \vins{-.65,0}\vins{.65,0}
  \draw[thick] (-.1,-.1)--(.1,.1) (-.1,.1)--(.1,-.1);
  \node at (0,.95) {$D$};
  \node[below] at (0,-.08) {$\widehat q^{\,2}$};
  \node[below] at (-1.0,0) {$k$};
  \node[below] at (1.0,0) {$l$};
 \end{scope}
 \node at (16.75,.25) {$+$};
 \begin{scope}[shift={(18.4,0)}]
  \draw[hyp scalar] (-1.2,0)--(1.2,0);
  \vins{-.65,0}\vins{.65,0}
  \draw[aux] (-.65,0)--(-.42,.78);
  \draw[aux] (.65,0)--(.42,.78);
  \draw[thick,fill=black!12] (0,1.1) circle[radius=.5];
  \node at (0,1.1) {\footnotesize$\mathcal Y_D$};
  \node at (-.95,.45) {$D$};
  \node at (.95,.45) {$D$};
  \node[below] at (-1.0,0) {$k$};
  \node[below] at (1.0,0) {$l$};
 \end{scope}
 \node at (16.75,-.95) {(e)};
 \draw[decorate,decoration={brace,amplitude=4pt}] (13.8,1.75)--(19.7,1.75)
   node[midway,above=4pt] {$2\ii\mathcal Y_B$};
\end{tikzpicture}
\caption{The Ward identity~\eqref{eq:open-residuals} on the fundamental
scalar line $H$ at the first induced order, summed over the fields of the
vector multiplet and drawn for $D$. The stress source (circled cross)
sits on the matter line in (a) and on the fundamental loop in (b), the
self-energy (c) is taken at $k$ and at $l$, and (e) are the last two
terms of~\eqref{eq:D-residual}, with the cross marking
$\widehat q^{\,2}$. Only the gauge field has the graph (d),
in which the square is the gauge transformation~\eqref{eq:gf-Omega} of
the external $H$, at $l$ or at $k$.}
\label{fig:local-probes}
\end{figure}
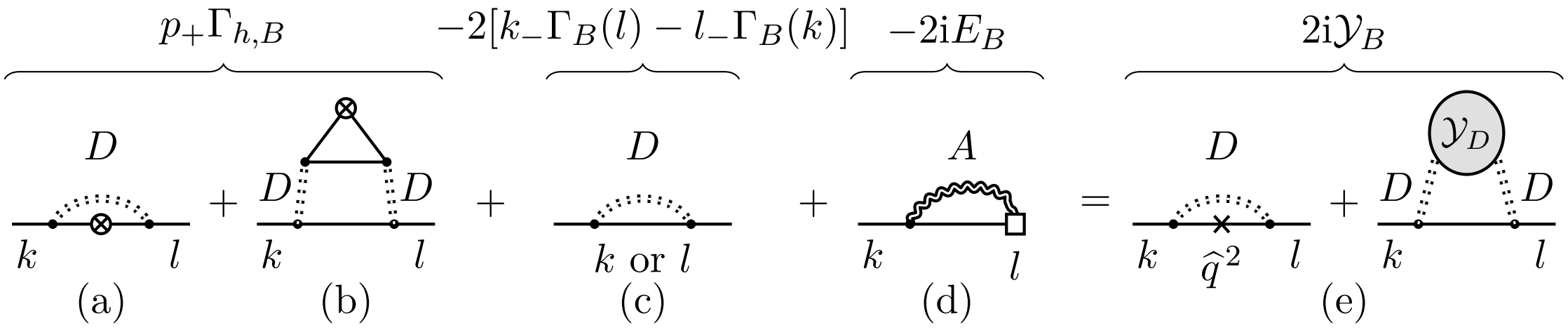

At this order the stress vertex $\Gamma_{h,B}$ is the self-energy of
$H$ with the source inserted on its matter line,
Fig.~\ref{fig:local-probes}(a), or on a fundamental loop inside the
induced propagator, which then splits into two induced lines,
Fig.~\ref{fig:local-probes}(b), together with the $hA$ and $hAA$
vertices. Fig.~\ref{fig:local-probes} draws the
identity~\eqref{eq:open-residuals} at this order. As in the diagrammatic
proof of the Ward--Takahashi identity, $p_+$ times the vertex graphs
turns into the self-energies (c) at the two external momenta, and what
is left besides the gauge-fixing graph (d) are the breaking terms (e).

\subsection{The Ward identity at the first induced order}
\label{sec:local-first-order}

In this subsection we summarise the check of the Ward
identity~\eqref{eq:open-residuals} at the first induced order, using the
diagrams of Fig.~\ref{fig:local-probes} with the auxiliary field $D$.
The diagrams with the other fields of the vector multiplet, and those on
the $\lambda_L$ line, go through in a similar way, with the breaking terms of their kernels
in~\eqref{eq:local-B} and the details in appendix~\ref{app:local-other}.
The diagrams with the gauge field $A$ also contain the variation of the
nonlocal gauge-fixing term~\eqref{eq:gauge-fixing}, which survives the
DDR limit, so the identity closes only with this term, and here the
BRST construction of the gauge fixing in~\cite{BRST} enters a result
explicitly. We discuss them at the end of this subsection, with the
gauge-fixing term computed in~\eqref{eq:gf-open}.

For $D$ the fundamental loop that carries the source in
Fig.~\ref{fig:local-probes}(b) has the kernel $K_{hD}=-8\Nf M$, with the
triangle $M$ of~\eqref{eq:M}. Contracting its
stress vertex with $p_+$ by~\eqref{eq:local-tree-propagators} gives the
kernel identity, which we derive in~\eqref{eq:D-p-triangle},
\begin{equation}
 p_+K_{hD}=2(q+p)_-G_D^{-1}(q+p)-2q_-G_D^{-1}(q)+2\ii\mathcal Y_D,
 \qquad\qquad \mathcal Y_D=4\ii\Nf p_-E_0 ,
 \label{eq:D-kernel-identity}
\end{equation}
where $E_0$ is the triangle~\eqref{eq:local-E0} with the complementary
square $\widehat k^{\,2}$ of its loop momentum in the numerator. The
kernels at the two ends are multiplied by their own momenta, as the
weight one of $D$ requires, and $\mathcal Y_D$ is the breaking term of
the kernel. Up to the factor of the two $H^\dagger DH$ vertices, with
induced momentum $q$, the graph (a) is
$4\int_q^{(D)}G_D(q)(k-q)_-(l-q)_-/[(k-q)^2(l-q)^2]$ and the graph (b)
is $2\int_q^{(D)}G_D(q)K_{hD}G_D(q+p)/(k-q)^2$.
By~\eqref{eq:local-tree-propagators} on the matter line, (a) contracted
with $p_+$ leaves $(k-q)_-$ in front of the self-energy integrand at
$k$, and by~\eqref{eq:D-kernel-identity}, (b) leaves $(q+p)_-$. Since
$H^\dagger DH$ has total weight one, $(k-q)_-+(q+p)_-=l_-$, and likewise
$k_-$ at $l$, so that
\begin{equation}
 \begin{aligned}
 p_+\bigl[\text{(a)}+\text{(b)}\bigr]={}&4\int_q^{(D)}G_D(q)\biggl[\frac{l_-}{(k-q)^2}-\frac{k_-}{(l-q)^2}\biggr]
 +4p_-\int_q^{(D)}G_D(q)\frac{\widehat q^{\,2}}{(k-q)^2(l-q)^2}\\
 &-16\Nf p_-\int_q^{(D)}\frac{G_D(q)E_0(q,p)G_D(q+p)}{(k-q)^2}.
 \end{aligned}
 \label{eq:D-residual}
\end{equation}
The first term is the first-order part of
$2[k_-\Gamma_B(l)-l_-\Gamma_B(k)]$, since $\Gamma_B$ is $k^2/2$ minus the
self-energy, and the other two are the contribution of $D$ to
$2\ii\mathcal Y_B$, the graphs of Fig.~\ref{fig:local-probes}(e).
By~\eqref{eq:G0} the second term carries $b_\om^{-1}=O(\om)$ and the
third $b_\om^{-2}=O(\om^2)$, so they survive the DDR limit only if their
integrals over $q$ grow as $1/\om$ and $1/\om^2$. In the second, a pole
$1/\om$ could only come from a soft matter line, at $q=k$ or $q=l$,
where $\widehat q^{\,2}$ vanishes because $k$ and $l$ are physical, and
the UV pole in $\eps$ leaves a bounded finite part, as shown
below~\eqref{eq:D-single}. In the third, every pole of $E_0$ comes with
$\widehat q^{\,2}$~\eqref{eq:D-E0-corner}, and the integral $J$
of~\eqref{eq:D-J} grows at most as $1/\om$, as the regions~\eqref{eq:D-matter-soft}--\eqref{eq:D-hard}
show. Both breaking terms of $D$ therefore vanish in the DDR limit.

The gauge field differs in two ways. First, the coordinate change
varies the nonlocal gauge fixing, and on the $H$ line this term,
Fig.~\ref{fig:local-probes}(d), survives the DDR limit, because the IR
poles of soft $H$ lines compensate the small induced coefficient as
in~\eqref{eq:triangle-soft-limit}. From~\eqref{eq:gf-open} we find, for
physical $k$ and $l$,
\begin{equation}
 \lim_{\rm DDR}(-\ii E_B)=\frac{\Nc}{8\Nf}(l^2k_--k^2l_-)
 =\frac{\Nc}{8\Nf}\,p_+k_-l_-,
 \label{eq:gf-result}
\end{equation}
while on the $\lambda_L$ line $E_F$ vanishes, because its chiral
numerators vanish at the soft points. The gauge-fixing term therefore
equals the shift of $\mathcal R_B$ that a change $z_B=1/4$
in~\eqref{eq:quadratic-changes} would give, by~\eqref{eq:scalar-detector},
and without it the test would call for a finite rescaling of the scalar
kinetic term. Being BRST exact, it does not enter the two-point function
of the gauge-invariant $\mathcal T_{\min}$. Second, the breaking term of
the gauge kernel has a part proportional to $b_\om$, with its pole
$1/(2\pi\om)$,
\begin{equation}
 \mathcal Y_{A,\rm pole}=-2\ii\Nf b_\om p_-P_{q+p}\widehat\delta_dP_q ,
 \label{eq:local-BA}
\end{equation}
with $P_q$ the projector of~\eqref{eq:gauge-endpoint-main} and
$\widehat\delta_d$ the part of the metric outside the physical plane,
which is nonzero even when $q$ is physical. Contracted with the leading
UV term of the matter amplitude, proportional to $P_q$, it gives the
factor $(D-2)(1-1/D)$. This vanishes at $D=2$, but its derivative $1/2$
multiplies the UV pole in $\eps$, and with the divisor $2\om+\eps$ of
the radial integral it leaves at most $1/\om$ against $b_\om^{-2}$, so
these terms vanish as well.

With the gauge-fixing term included, these results~\eqref{eq:local-zero} give
\begin{equation}
 \lim_{\rm DDR}\mathcal R_B(k,l)=\lim_{\rm DDR}\mathcal R_F(k,l)=0
 \quad\text{through order }\Nc/\Nf
 \label{eq:local-open-results}
\end{equation}
at any fixed physical momenta with $k$, $l$ and $p$ nonzero.

\subsection{The stress tensor needs no change}
\label{sec:local-open-tests}

As we showed in the previous subsection, the residuals of the
identity~\eqref{eq:open-residuals} for $\mathcal T_{\min}$, the operator
to which the source couples, vanish in the DDR
limit by~\eqref{eq:local-open-results}. Those of a changed operator do
not. The changes~\eqref{eq:quadratic-changes}
alter the stress vertices $\Gamma_{h,B}$ and $\Gamma_{h,F}$ but not the
action, so the inverse propagators, the gauge-fixing terms and the
breaking terms in~\eqref{eq:open-residuals} stay as they are, and at the
order we work the residuals shift by $p_+$ times the tree-level
vertices of the changes,
\begin{equation}
 \delta\mathcal R_B=\frac{\Nc}{\Nf}\,p_+
 \bigl(z_Bk_-l_--\tfrac12z_Up_-^2\bigr),\qquad\qquad
 \delta\mathcal R_F=\frac{\Nc}{\Nf}\,\ii z_Fp_+(k+l)_-.
 \label{eq:scalar-detector}
\end{equation}
Since $k_-l_-$ and $p_-^2$ are different functions of the momenta, the
scalar shift vanishes at all physical $k$ and $l$ only if $z_B=z_U=0$,
and the fermion shift only if $z_F=0$, as the two momentum
configurations~\eqref{eq:local-probe-momenta} show. The stress tensor therefore needs neither a kinetic
renormalisation nor an improvement at quadratic order,
\begin{equation}
 z_B=z_F=z_U=0.
 \label{eq:local-quadratic-result}
\end{equation}

Terms with four matter fields, such as $U=\tfrac12H^\dagger H$ times
the operators in~\eqref{eq:quadratic-changes}, cannot be seen on a single matter
line. The trees with four matter legs~\eqref{eq:local-four-trees} vanish
in the DDR limit and exclude them, and the
count~\eqref{eq:local-tree-count} shows that terms with more matter
fields are below our order. The adjoint
hypermultiplet is free at this order, so its stress tensor satisfies
the tree-level identities, and its interactions contribute below
order $\Nc^2$.

We conclude that $\mathcal T_{\min}$ is the stress tensor of the
conformal field theory at this order, so that $c_L$ in~\eqref{eq:TT} is the central charge, given by~\eqref{eq:cmin}.

It may appear strange that $\mathcal T_{\min}$ has a central term at
all, given that the terms which break the Ward identity on a matter
line vanish in the DDR limit. Next to a second stress tensor,
$\partial_+\mathcal T$ must give the local term
\begin{equation}
 -\frac{\ii p_+}{2}\left(c\,\frac{p_-^4}{12\pi p^2}\right)
 =-\frac{\ii c}{24\pi}\,p_-^3
\end{equation}
obtained from~\eqref{eq:TT}. When the second stress tensor takes the
place of the external matter fields, the breaking terms have to be
integrated once more before the DDR limit is taken. Their momentum
components outside the physical plane give a factor $\om$, and the
poles of this last integration can cancel it and leave a finite local
term. Dimensional regularisation produces the trace anomaly in the same
way~\cite{Capper:1974ic}. We have checked that in this way the breaking
terms, together with the variation of the second stress tensor, give
exactly $-\ii p_+/2$ times the induced part of~\eqref{eq:TT}. This is
an identity, which relates the central term to $c$ rather than
calculating it, and an improved stress tensor would satisfy it as well,
so we do not include the derivation.
\section{Supersymmetry and the R-current level}
\label{sec:ward-matching}

In a CFT with small $\mathcal N=4$ superconformal symmetry the central
charge and the level of the left $SU(2)$ R-current are related by
$c=6k$. To use this relation as a test we need both two-point functions
in the same conventions. With $J^3$ normalised as in~\cite{CurrentCalculation},
the parts of the connected two-point functions~\eqref{eq:TT} and of the
current that survive at separated points are
\begin{equation}
 \langle\mathcal T\mathcal T\rangle=\frac{c_Lp_-^4}{12\pi p^2},\qquad\qquad
 \langle J^3J^3\rangle=\frac{k_Lp_-}{8\pi p_+},
 \label{eq:susy-comparison}
\end{equation}
and since $p^2=p_+p_-$, the relation $c_L=6k_L$ is the statement that
$\langle\mathcal T\mathcal T\rangle=4p_-^2\langle J^3J^3\rangle$. The
level $k_L=k_R=\Nc\Nf+O(\Nc^3/\Nf)$ was calculated
in~\cite{CurrentCalculation} with the same induced propagators and
DDR, and it includes the free adjoint hypermultiplet. With~\eqref{eq:cmin}
it satisfies $c_L=6k_L$, as small $\mathcal N=4$ superconformal
symmetry requires.\footnote{A test of the full small $\mathcal N=4$
algebra needs products of supercurrents. In DDR these need
terms of order $\om$ in the regulated operators, $\mathcal T_{\min}$
included, and contact terms, each containing a field equation or a factor of the density
$U=\tfrac12H^\dagger H$ of~\eqref{eq:quadratic-changes}. Since $H$ has
dimension zero and logarithmic
correlations~\cite{Coleman:1973ci},
$\langle UU\rangle_0=\Nc\Nf/(\pi\om p^2)+O(1)$, and $U$ is not a
normalisable operator of the $\mathrm{CFT}_2$. These terms do not change
$c$, because their cross term with $\mathcal T_{\min}$ has no pole to
compensate the factor $\om$, and their square has one pole against two
factors of $\om$. Not every term of order $\om$ is harmless in this
way. A term whose correlators have more IR poles, for example one with
two factors of $U$, could change the two-point function~\eqref{eq:TT}.
The stress tensor $\mathcal T_{\min}$ contains only the terms of order
$\om$ that come from varying the regulated action with respect to the
metric, through the source~\eqref{eq:source-extension}, and these are
included in our calculation of $c$. Supersymmetry of the induced theory will
be discussed in~\cite{Stefanski:companion}.}

Why does the relation hold, and what does it test? The free loops give
$6(\Nc\Nf+\Nc^2)$ in $c$ and $\Nc\Nf+\Nc^2$ in $k$, six and one for
each free hypermultiplet, so the free parts agree on their own. For the
induced diagrams the agreement follows from~\eqref{eq:R-values}: the
diagrams of the right gauginos $\psi_R$ are $-4$ times those of one real
component of $D$ plus $4p_-^2$ times the current diagrams, which
by~\cite{CurrentCalculation} make up the whole induced part of
$\langle J^3J^3\rangle$. The three components of $D$ and the gauge field
$A$, which by~\eqref{eq:gauge-one-main} and~\eqref{eq:gauge-two-main}
has the values of one real component of $D$, add four times the diagrams of
$D$ and cancel the term $-4$ times the diagrams of $D$, while $\phi$ and
$\psi_L$ give zero~\eqref{eq:phiL-main-zero}. The induced part of $\langle\mathcal T\mathcal T\rangle$
is therefore $4p_-^2$ times the induced part of $\langle J^3J^3\rangle$,
separately with one and with two induced lines, and by~\eqref{eq:susy-comparison}
this is $c=6k$.

This argument never uses the values of the diagrams of $D$. For a given number of induced lines,
let $[X]$ be the sum of the diagrams of the field $X$ in
Table~\ref{tab:stress}, as a contribution to $\langle\mathcal T\mathcal T\rangle$,
and $[J]$ the sum of the current diagrams of~\eqref{eq:R-values}, as a
contribution to $\langle J^3J^3\rangle$. Without $\phi$ and $\psi_L$,
by~\eqref{eq:phiL-main-zero},
\begin{equation}
 3[D]+[A]+[\psi_R]-4p_-^2[J]
 =\bigl([A]-[D]\bigr)+\bigl([\psi_R]+4[D]-4p_-^2[J]\bigr).
 \label{eq:integrand-identity}
\end{equation}
The first bracket vanishes in the DDR limit by~\eqref{eq:gauge-one-main}
and~\eqref{eq:gauge-two-main}. In the second, the numerator
identities~\eqref{eq:R-source}, such as~\eqref{eq:R-numerator}, turn
the integrands of $\psi_R$ into $-4$ times those of $D$ with the gaugino
weight~\eqref{eq:chi}, plus $4p_-^2$ times the current integrands, so
the bracket is $-4$ times the difference between the weighted and the
unweighted integrands of $D$, which vanishes in the DDR limit
by~\eqref{eq:rw-weighted-zero}. The agreement with $c=6k$ therefore
tests these relations between $D$, $A$ and $\psi_R$, and not the values
of the diagrams of $D$~\eqref{eq:D-summary}. Those values decide how the
total $-6\Nc^2$ is shared among the rows of Table~\ref{tab:stress}, and
with it the counting of the hyperk\"ahler quotient.
\section{Conclusions}
\label{sec:result}

We have calculated the central charge of the Higgs-branch
$\mathrm{CFT}_2$ directly from the two-point function of the stress
tensor in Witten's induced gauge theory~\cite{Witten97}, finding
\begin{equation}
 c_L=c_R=6\Nc\Nf+O(\Nc^3/\Nf).
 \label{eq:conclusion-result}
\end{equation}
It agrees with $c=6k$ for the level calculated
in~\cite{CurrentCalculation}, as small $\mathcal N=4$ superconformal
symmetry requires, separately for the diagrams with one and with two
induced lines~\eqref{eq:R-values}.

The calculation shows how a vector multiplet without a kinetic term
removes degrees of freedom. The
free hypermultiplets give $6\Nc\Nf+6\Nc^2$, and the induced exchanges
remove $6\Nc^2$, so that the diagrams reproduce the hyperk\"ahler
quotient row by row: the auxiliary triplet gives $-3\Nc^2$, the gauge
field $-\Nc^2$ and the right gauginos $-2\Nc^2$, while $\phi$ and
$\psi_L$ cancel among themselves. While induced propagators vanish in
two dimensions, the exchanges survive because the IR pole of a soft
fundamental scalar compensates for this. This mechanism needs DDR, with the induced UV pole subtracted at fixed $\om$ and the
two-dimensional limit taken last, and it is also the mechanism of the
level calculation~\cite{CurrentCalculation}. We expect it wherever the
induced vector multiplet acts at leading order, so DDR should matter
well beyond the central charge.

The matter stress tensor needs no finite renormalisation and no finite
improvement at this order. Ward identities on matter lines exclude
both.

The perturbative prescription of~\cite{BRST} used here expands the
induced theory around $\phi=0$, in the conventional way of field
theory. Aharony and Berkooz studied the induced theory at large
$\phi$~\cite{Aharony:1999dw}, where integrating out the fundamental
hypermultiplets gives an expansion in derivatives of $\phi$ over its
size. There the theory describes the throat at the Higgs-branch
singularity, a linear dilaton times an $SU(2)$ WZW model, and its
stress tensor has a background-charge improvement. For a single colour
this throat has $c=6(\Nf-1)$, the value of~\eqref{eq:conclusion-result}
at $\Nc=1$ without the free adjoint hypermultiplet, most of it coming
from the background charge. The same central charge therefore arises
in two quite different ways, from free fields and induced exchanges at
$\phi=0$, and mainly from a background charge in the throat. It would
be interesting to understand whether the background charge is encoded
in $\mathcal T_{\min}$, and how the two expansions of the induced
theory translate into one another.

Since the central charge is fixed by the dimension of the Higgs
branch, the corrections at the next order, of order $\Nc^3/\Nf$ and
$\Nc/\Nf$, must cancel. Calculating them, with two induced loops,
interacting adjoint loops and ghost dressing, would test the induced
expansion beyond its first order. Both the central charge and the
R-current level are protected, however, and a more natural next test
might instead be a quantity that is not: the dimensions of low-lying
operators, which the QSC of the dual string theory gives at any
coupling~\cite{Ekhammar:2026ykk} and whose $\mathfrak{so}(4)$ sector is
integrable at one loop in the induced
theory~\cite{OhlssonSax:2014jtq}. The induced theory, with DDR, is a
setting in which these dimensions can be calculated directly.

\section*{Acknowledgements}
I would like to thank A.~Cavagli\`a, S.~Ekhammar, N.~Gromov,
O.~Ohlsson~Sax, C.~Thull and A.~Torrielli for related collaborations and
many valuable AdS${}_3/$CFT${}_2$ discussions, and O.~Aharony and A.~Sen for discussions about higgs branch physics. I
am grateful to A.~Tseytlin and K.~Zarembo for careful comments on the
manuscript. I would like to thank A.~Guerrieri for generously sharing his AI expertise. I acknowledge funding support from an STFC Consolidated Grant
`Theoretical Particle Physics at City, University of London' ST/T000716/1.
This research was supported in part by the International Centre for
Theoretical Sciences (ICTS) for participating in the program --
Worldsheet String Theory and String Field Theory 2026 (code:
ICTS/WSTSFT2026/11). I thank its organisers and participants for many
enjoyable discussions.
I am grateful to Anthropic and OpenAI for access to their models through
the Claude Team plan for scientists and the ChatGPT for Academic
Researchers programme. These have been used to test ideas, perform and
check computations and help with the editing of the manuscript. 
\appendix
\section{Component conventions and source vertices}
\label{app:source-conventions}

In this appendix we expand the stress tensor in components and collect
the Feynman rules. We use the continuation, auxiliary contour and reality constraints
of~\cite{BRST}.

\subsection{The stress insertions}

Expanding the covariant derivatives of $\mathcal T_H$
in~\eqref{eq:fundamental-stress-covariant} gives
\begin{align}
 \mathcal T_H={}&(\partial_-H^\dagger_{\dot a})(\partial_-H^{\dot a})
 +\ii H^\dagger_{\dot a}A_-\partial_-H^{\dot a}
 -\ii(\partial_-H^\dagger_{\dot a})A_-H^{\dot a}
 +H^\dagger_{\dot a}A_-A_-H^{\dot a}\notag\\
 &+\bar\lambda_{L\dot\alpha}\partial_-\lambda_L^{\dot\alpha}
 -(\partial_-\bar\lambda_{L\dot\alpha})\lambda_L^{\dot\alpha}
 -2\ii\bar\lambda_{L\dot\alpha}A_-\lambda_L^{\dot\alpha}.
 \label{eq:fundamental-stress-expanded}
\end{align}

Here flavour indices are summed, $A_-=A_-^AT^A$ with
$\tr(T^AT^B)=\delta^{AB}$ in a Hermitian basis of all of $U(\Nc)$, so
that the $\Nc^2$ generators include the central one, and the colour
matrices act in the order displayed. Multiplied by $h$, the terms linear and quadratic in $A_-$ give the
$hA$ and $hAA$ vertices. The fermion terms of $\mathcal T_{\rm adj}$
in~\eqref{eq:adjoint-stress-covariant} have the opposite sign to those
of $\lambda_L$ because of the Euclidean continuation. In Lorentzian
signature the fermion source is $\ii\chi_{\mathrm M}^{\dagger}
\overleftrightarrow\nabla_{\mathrm M,-}\chi_{\mathrm M}$, and the
continuation $\chi_{\mathrm M}^{\dagger}=-\ii\bar\chi_{\mathrm E}$,
$\chi_{\mathrm M}=\chi_{\mathrm E}$,
$\nabla_{\mathrm M,-}=-\nabla_{\mathrm E,-}$ turns it into the fermion
terms of~\eqref{eq:adjoint-stress-covariant}.

\subsection{Vertices for the induced diagrams}

The kinetic terms of~\eqref{eq:SH} give the fundamental propagators
\begin{equation}
 \langle HH^\dagger\rangle=\frac2{q^2},\qquad\qquad
 \langle\lambda_L\bar\lambda_L\rangle=-\frac{\ii q_-}{q^2},\qquad\qquad
 \langle\lambda_R\bar\lambda_R\rangle=-\frac{\ii q_+}{q^2},
 \label{eq:fundamental-propagators}
\end{equation}
and the induced propagators are~\eqref{eq:G0}. In~\eqref{eq:G0}
identity matrices in the components and in colour are left implicit,
the gauge propagator includes its longitudinal part, and each gaugino
propagator refers to one independent complex component, with no second
barred copy. The vertices
are collected in Fig.~\ref{fig:feynman-rules}, with the ordinary interactions on the left and the stress vertices on the right. We obtain the stress vertices by differentiating~\eqref{eq:fundamental-stress-expanded} with respect to the fields on their legs.
\newcommand{\ruleThree}[6]{%
 \begin{tikzpicture}[baseline=-2pt,font=\tiny]
 \draw[#1] (-.42,-.21)--(0,0);\draw[#2] (0,0)--(.42,-.21);\draw[#3] (0,0)--(0,.42);
 \fill (0,0) circle(.03);
 \node[below] at (-.42,-.21) {$#4$};
 \node[below] at (.42,-.21) {$#5$};
 \node[above] at (0,.42) {$#6$};
 \end{tikzpicture}}
\newcommand{\ruleFour}[8]{%
 \begin{tikzpicture}[baseline=-2pt,font=\tiny]
 \draw[#1] (-.42,-.21)--(0,0);\draw[#2] (0,0)--(.42,-.21);
 \draw[#3] (-.3,.34)--(0,0);\draw[#4] (0,0)--(.3,.34);
 \fill (0,0) circle(.03);
 \node[below] at (-.42,-.21) {$#5$};\node[below] at (.42,-.21) {$#6$};
 \node[above] at (-.3,.34) {$#7$};\node[above] at (.3,.34) {$#8$};
 \end{tikzpicture}}
\newcommand{\ruleSource}[3]{%
 \begin{tikzpicture}[baseline=-2pt,font=\tiny]
 \draw[#1] (-.42,-.21)--(0,0)--(.42,-.21);\tins{0,0}
 \node[below] at (-.42,-.21) {$#2$};\node[below] at (.42,-.21) {$#3$};
 \node[above] at (0,.09) {$h$};
 \end{tikzpicture}}
\newcommand{\ruleSourceA}[4]{%
 \begin{tikzpicture}[baseline=-2pt,font=\tiny]
 \draw[#1] (-.42,-.21)--(0,0)--(.42,-.21);\draw[gluon] (0,0)--(0,.42);\tins{0,0}
 \node[below] at (-.42,-.21) {$#2$};\node[below] at (.42,-.21) {$#3$};
 \node[above] at (0,.42) {$#4$};
 \end{tikzpicture}}
\newcommand{\ruleSourceAA}{%
 \begin{tikzpicture}[baseline=-2pt,font=\tiny]
 \draw[hyp scalar] (-.42,-.21)--(0,0)--(.42,-.21);
 \draw[gluon] (-.3,.34)--(0,0);\draw[gluon] (0,0)--(.3,.34);\tins{0,0}
 \node[below] at (-.42,-.21) {$H^\dagger$};\node[below] at (.42,-.21) {$H$};
 \node[above] at (-.3,.34) {$A_\mu^A$};\node[above] at (.3,.34) {$A_\nu^B$};
 \end{tikzpicture}}

\begin{figure}[H]
\centering\small
\begin{minipage}{.97\linewidth}
Single lines are fundamental fields and double lines induced fields,
drawn as in~\eqref{eq:diagram-sum}, and a circled cross is the stress
source $h$. The matter momentum $k$ flows into the unbarred leg and $l$
out of the conjugate leg, and $n_\pm$ are the null vectors defined
above~\eqref{eq:stress-source}. The numerical entries are vertex factors,
the derivatives of $S_H+\int h\,\mathcal T_H$ with respect to the
fields on the legs. For the
nonderivative couplings of $D$, $\phi$ and the gauginos we give instead
the action monomial, so that its spectator indices and Grassmann order
stay visible, and the vertex is obtained by differentiating it. An
insertion of the action carries the minus sign from $e^{-S}$, and the
gaugino reality constraints are imposed before differentiating.
\end{minipage}
\medskip
\begin{minipage}[t]{.53\linewidth}
\centering\small Ordinary interactions\par\smallskip
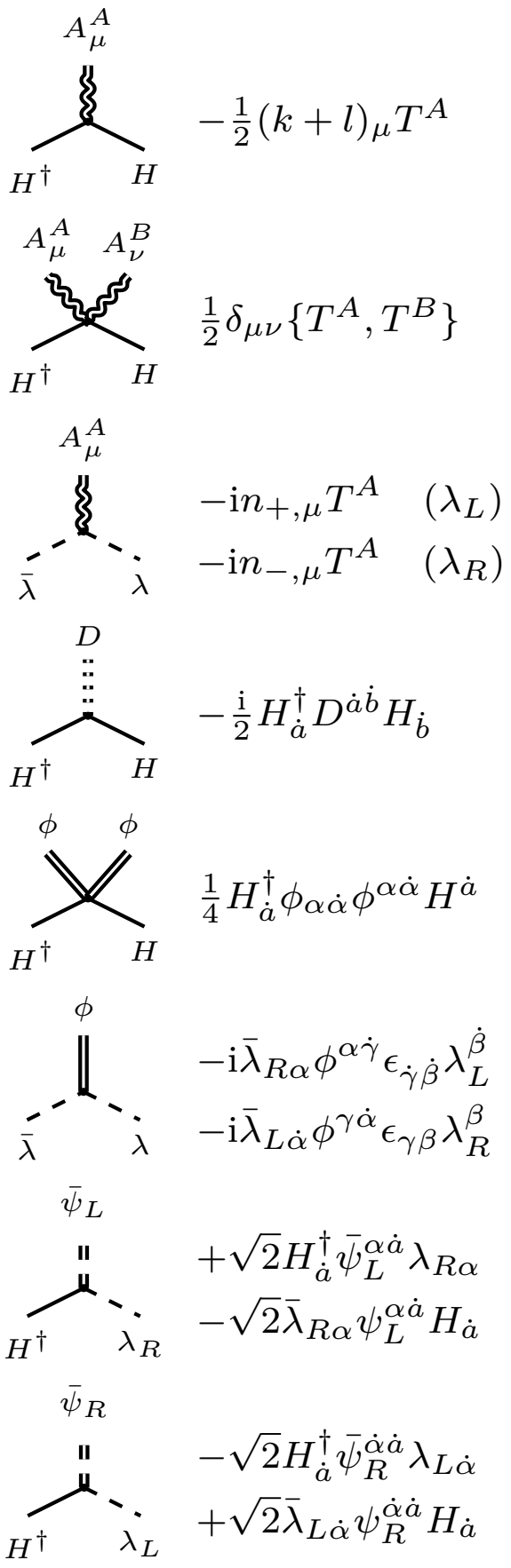
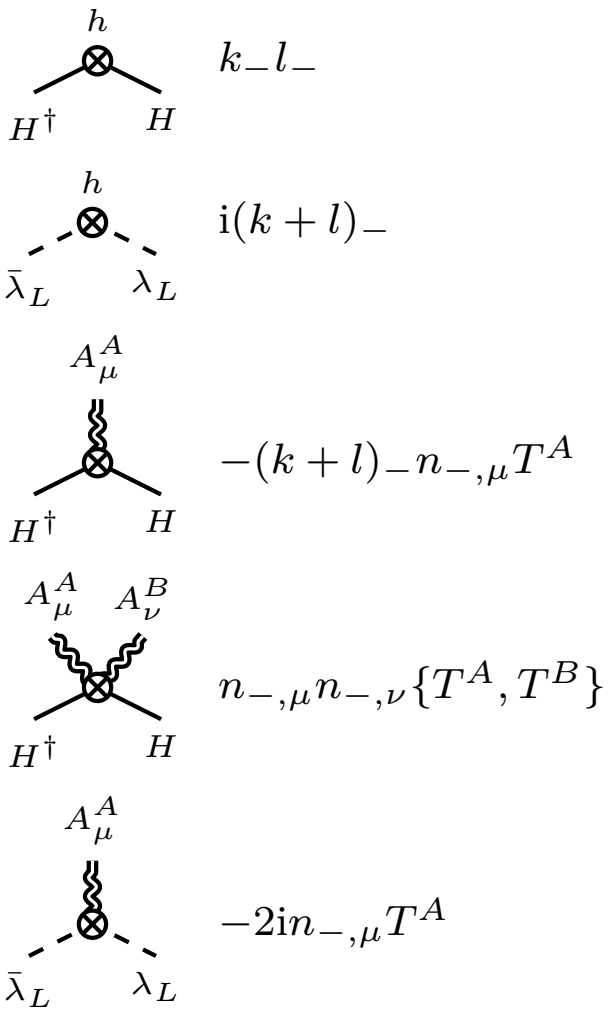
\scriptsize\setlength{\tabcolsep}{2pt}
\begin{tabular}{c l}
\ruleThree{hyp scalar}{hyp scalar}{gluon}{H^\dagger}{H}{A_\mu^A}
 & $-\tfrac12(k+l)_\mu T^A$\\[3pt]
\ruleFour{hyp scalar}{hyp scalar}{gluon}{gluon}{H^\dagger}{H}{A_\mu^A}{A_\nu^B}
 & $\tfrac12\delta_{\mu\nu}\{T^A,T^B\}$\\[3pt]
\ruleThree{hyp fermion}{hyp fermion}{gluon}{\bar\lambda}{\lambda}{A_\mu^A}
 & $\begin{gathered}
 -\ii n_{+,\mu}T^A\quad(\lambda_L)\\
 -\ii n_{-,\mu}T^A\quad(\lambda_R)
 \end{gathered}$\\[3pt]
\ruleThree{hyp scalar}{hyp scalar}{aux}{H^\dagger}{H}{D}
 & $-\tfrac{\ii}{2}H^\dagger_{\dot a}
          D^{\dot a\dot b}H_{\dot b}$\\[3pt]
\ruleFour{hyp scalar}{hyp scalar}{scalar}{scalar}{H^\dagger}{H}{\phi}{\phi}
 & $\tfrac14H^\dagger_{\dot a}
       \phi_{\alpha\dot\alpha}\phi^{\alpha\dot\alpha}H^{\dot a}$\\[3pt]
\ruleThree{hyp fermion}{hyp fermion}{scalar}{\bar\lambda}{\lambda}{\phi}
 & $\begin{gathered}
 -\ii\bar\lambda_{R\alpha}\phi^{\alpha\dot\gamma}
       \epsilon_{\dot\gamma\dot\beta}\lambda_L^{\dot\beta}\\
 -\ii\bar\lambda_{L\dot\alpha}\phi^{\gamma\dot\alpha}
       \epsilon_{\gamma\beta}\lambda_R^\beta
 \end{gathered}$\\[3pt]
\ruleThree{hyp scalar}{hyp fermion}{fermion}{H^\dagger}{\lambda_R}{\bar\psi_L}
 & $\begin{gathered}
 +\sqrt2H^\dagger_{\dot a}\bar\psi_L^{\alpha\dot a}
         \lambda_{R\alpha}\\
 -\sqrt2\bar\lambda_{R\alpha}\psi_L^{\alpha\dot a}H_{\dot a}
 \end{gathered}$\\[3pt]
\ruleThree{hyp scalar}{hyp fermion}{fermion}{H^\dagger}{\lambda_L}{\bar\psi_R}
 & $\begin{gathered}
 -\sqrt2H^\dagger_{\dot a}\bar\psi_R^{\dot\alpha\dot a}
         \lambda_{L\dot\alpha}\\
 +\sqrt2\bar\lambda_{L\dot\alpha}\psi_R^{\dot\alpha\dot a}H_{\dot a}
 \end{gathered}
 $\\
\end{tabular}
\end{minipage}\hfill
\begin{minipage}[t]{.44\linewidth}
\centering\small Stress insertions\par\smallskip
\scriptsize\setlength{\tabcolsep}{2pt}
\begin{tabular}{c l}
\ruleSource{hyp scalar}{H^\dagger}{H}
 & $k_-l_-$\\[5pt]
\ruleSource{hyp fermion}{\bar\lambda_L}{\lambda_L}
 & $\ii(k+l)_-$\\[5pt]
\ruleSourceA{hyp scalar}{H^\dagger}{H}{A_\mu^A}
 & $-(k+l)_-n_{-,\mu}T^A$\\[5pt]
\ruleSourceAA
 & $n_{-,\mu}n_{-,\nu}\{T^A,T^B\}$\\[5pt]
\ruleSourceA{hyp fermion}{\bar\lambda_L}{\lambda_L}{A_\mu^A}
 & $-2\ii n_{-,\mu}T^A$\\
\end{tabular}
\par\medskip\raggedright
At a vertex with only the stress source, $l-k=p$, while at a mixed
vertex $l-k$ includes both the source and the gauge momenta.
\par\smallskip
A Yukawa row has two monomials, which differ in which matter and
gaugino fields are barred, and both are included.
\par\smallskip
The elementary action has no $h^2$, $h\phi$, $hD$ or $h\psi$ vertex.
The numerators of the chiral source vertices are taken in the physical
plane, while the propagator denominators keep the full continued momentum.
\end{minipage}
\caption{Vertices for the diagrams of the stress-tensor two-point
function. The mixed source vertices in the right column accompany the
ordinary couplings in the left column.}
\label{fig:feynman-rules}
\end{figure}
\clearpage
\section{Derivations of the diagram contributions}
\label{app:integrals}

In this appendix we derive the contributions of
section~\ref{sec:graphs}, with enough of each calculation for the
reader to recover its normalisation and how DDR removes its
regulators. After the free loops and the diagrams that vanish, we
take the fields in the order of section~\ref{sec:graphs}: $D$ in
appendices~\ref{app:aux-sources} and~\ref{app:aux-integrals}, $A$ in
appendix~\ref{app:rw-gauge}, $\psi_R$ in appendices~\ref{app:bilinear}
and~\ref{app:weighted-auxiliary}, and $\phi$ and $\psi_L$ in
appendix~\ref{app:scalar-left}.

Since the induced UV pole is subtracted before $\om$ is
taken to zero, we must distinguish two kinds of $\eps$ dependence
throughout this appendix. A pole at $\eps=0$ is subtracted at fixed
positive $\om$. A denominator such as $\om+\eps/2$, on the other hand,
is regular at that stage, so we evaluate it at $\eps=0$ and only then
examine the result as $\om$ tends to zero. This distinction explains
why a numerator with components in the complementary directions can
contribute to a finite part even when the final remainder vanishes.

In the first case, consider a product of two functions with the
expansions $a(\eps)=a_0+\eps a_1+O(\eps^2)$ and
$b(\eps)=b_{-1}/\eps+b_0+O(\eps)$ at fixed $\om$. Its finite part is
\begin{equation}
 \operatorname{FP}_{\eps=0}[a(\eps)b(\eps)]
       =a_0b_0+a_1b_{-1}.
 \label{eq:finite-part-product}
\end{equation}
The second term, the $\eps$ derivative of $a$ multiplied by the pole
of $b$, is the dimension-derivative contribution that we keep below. In the second case, a function $f$ regular at $\eps=0$ divided by $\om+\eps/2$ gives instead
\begin{equation}
 \operatorname{FP}_{\eps=0}
       \frac{f(\om,\eps)}{\om+\eps/2}
       =\frac{f(\om,0)}{\om},\qquad \om>0.
 \label{eq:moving-finite-part}
\end{equation}
Here there is no UV pole to multiply an $\eps$ derivative,
but the behaviour of the result as $\om$ tends to zero must still be
checked.

\subsection{Free loops and component multiplicities}
\label{app:free-loops}

\begin{figure}[H]
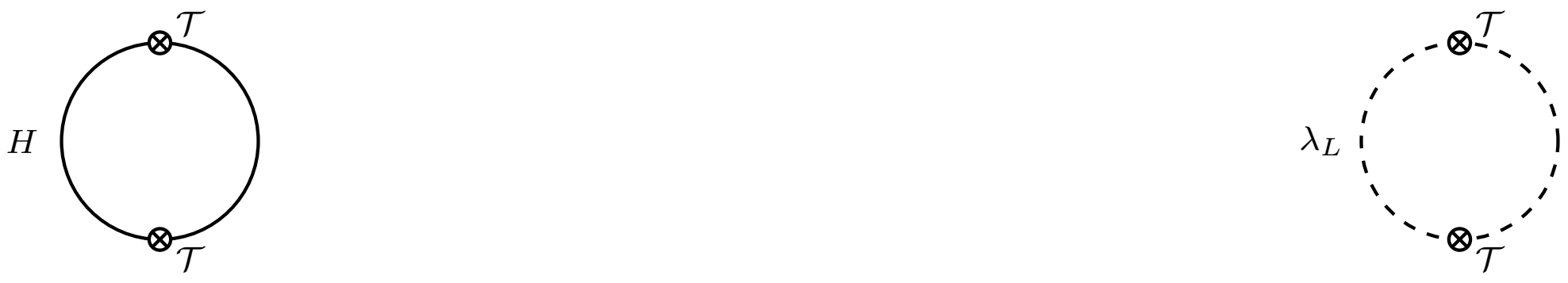
\centering
\begin{minipage}[t]{.315\linewidth}\centering
\drawFreea\\[-2pt]{\small (a) Complex scalar}\\[2pt]{\scriptsize Coefficient $+2$ per component}
\end{minipage}
\hfill
\begin{minipage}[t]{.315\linewidth}\centering
\drawFreeb\\[-2pt]{\small (b) Complex chiral fermion}\\[2pt]{\scriptsize Coefficient $+1$ per component}
\end{minipage}
\caption{Free matter loops with two stress insertions. A complex
scalar contributes $2$ to the coefficient and a complex fermion of the
selected chirality contributes $1$. Since a hypermultiplet has two of
each, the fundamental loops give $6\Nc\Nf$, and with the adjoint
reality condition the adjoint loops give $6\Nc^2$.}
\label{fig:free}
\end{figure}

The two free loops of Fig.~\ref{fig:free} check the normalisation
in~\eqref{eq:free-total}, and since the stress vertices give null
numerators, their Feynman-parameter integrals are simple.

We first fix the normalisation of the coefficient in~\eqref{eq:TT}
with the complex scalar, whose propagator is $2/k^2$. Once the two
denominators of its bubble are combined with a Feynman parameter $x$
and $k$ is shifted by the corresponding multiple of $p$, the numerator
is $x^2(1-x)^2p_-^4$, since every contraction of two null components of
the shifted loop momentum vanishes. With the Euler beta function
$\mathrm B(a,b)=\Gamma(a)\Gamma(b)/\Gamma(a+b)$, which we use throughout
the appendices, the integral is
\begin{equation}
 4\frac{\Gamma(1-\om)}{(4\pi)^{1+\om}}p_-^4(p^2)^{\om-1}\mathrm B(2+\om,2+\om)
 \ \longrightarrow\ 2\stressfactor.
 \label{eq:free-scalar}
\end{equation}
For the chiral fermion the stress vertices give instead the numerator
$(1-2x)^2$, and one complex fermion contributes
\begin{equation}
 \frac{\Gamma(1-\om)}{(4\pi)^{1+\om}}p_-^4(p^2)^{\om-1}
   \int_0^1\dd x\,[x(1-x)]^\om(1-2x)^2
 \ \longrightarrow\ \stressfactor.
 \label{eq:free-fermion}
\end{equation}
For the adjoint hypermultiplet we write the kinetic term of the
adjoint scalar in terms of its real components as $(\partial T_I^A)^2/2$.
The complex combinations $T_1^A+\ii T_2^A$ and $T_3^A+\ii T_4^A$ then
have the propagator $2/q^2$ of the fundamental scalar $H$. With the
reality constraint imposed, we can choose $\sqrt2\chi_L^{1a,A}$ and
$-\sqrt2\bar\chi_{L,1a}^A$ as the independent fermions. Their kinetic
terms have unit normalisation, so they have the same chiral propagator
and stress vertex as the fundamental fermion $\lambda_L$. An adjoint
component therefore contributes to the free loop, like a fundamental
hypermultiplet, two complex scalars and two complex fermions, and the
free loops give~\eqref{eq:free-total}.

\subsection{Vanishing diagrams and chiral reflection}
\label{app:direct-inventory}

\diagramlegend
\begin{figure}[htbp]
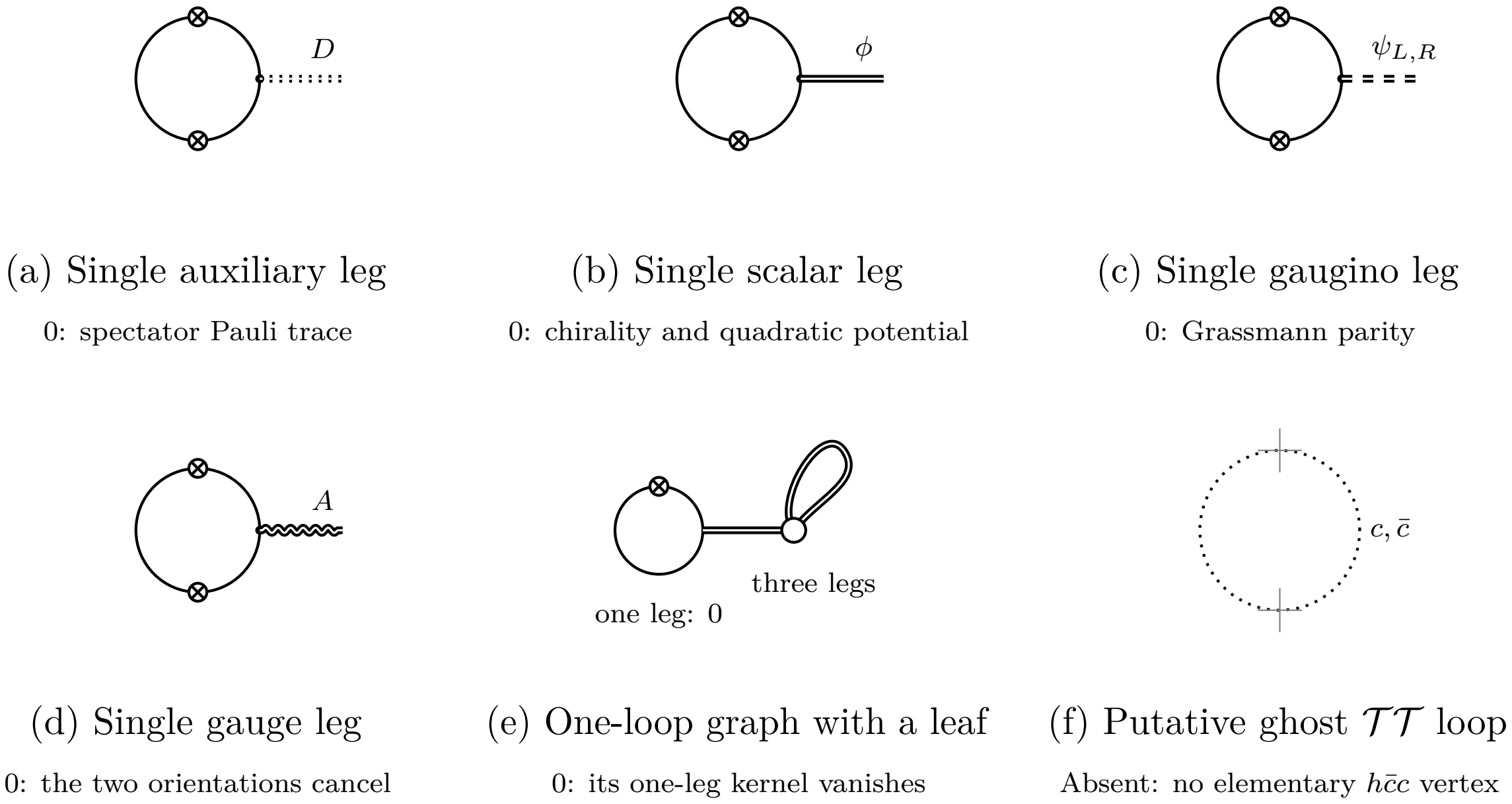
\centering
\begin{minipage}[t]{.315\linewidth}\centering
\drawExcludeda\\[-2pt]{\small (a) Single auxiliary leg}\\[2pt]{\scriptsize $0$: spectator Pauli trace}
\end{minipage}
\hfill
\begin{minipage}[t]{.315\linewidth}\centering
\drawExcludedb\\[-2pt]{\small (b) Single scalar leg}\\[2pt]{\scriptsize $0$: chirality and quadratic potential}
\end{minipage}
\hfill
\begin{minipage}[t]{.315\linewidth}\centering
\drawExcludedc\\[-2pt]{\small (c) Single gaugino leg}\\[2pt]{\scriptsize $0$: Grassmann parity}
\end{minipage}
\par\medskip
\begin{minipage}[t]{.315\linewidth}\centering
\drawExcludedd\\[-2pt]{\small (d) Single gauge leg}\\[2pt]{\scriptsize $0$: the two orientations cancel}
\end{minipage}
\hfill
\begin{minipage}[t]{.315\linewidth}\centering
\drawExcludede\\[-2pt]{\small (e) One-loop graph with a leaf}\\[2pt]{\scriptsize $0$: its one-leg kernel vanishes}
\end{minipage}
\hfill
\begin{minipage}[t]{.315\linewidth}\centering
\drawExcludedf\\[-2pt]{\small (f) Putative ghost $\mathcal T\mathcal T$ loop}\\[2pt]{\scriptsize Absent: no elementary $h\bar c c$ vertex}
\end{minipage}
\caption{Why only the two terms of~\eqref{eq:gaussian} remain. The
circles in (a)--(d) stand for fundamental loops with zero, one or two
stress insertions, including their $hA$ and $hAA$ vertices, and the two marks
drawn show the case of two. A vertex with a single vector attachment
vanishes for the reason given under its panel. For the gauge field the
two orientations of the matter loop cancel, also for the central
$U(1)$. At one induced loop a vertex with more than two attachments
would need a vertex with one attachment elsewhere, as in (e). The grey
marks in (f) are ghost source vertices, which the matter stress tensor
does not contain.}
\label{fig:exclusions}
\end{figure}

Replacing a fundamental loop by an interacting adjoint loop, dressing
a propagator with ghosts, or adding another induced loop costs a
further factor $\Nc/\Nf$.

The reflection used after~\eqref{eq:phiL-main-zero} exchanges the physical
components $+$ and $-$ together with the paired chiral fields. In the bispinor basis of $\phi$ it acts as a transpose, which
changes $\phi_2$ to $-\phi_2$, but this sign disappears in the sum over the four real scalars. The covariance weights and continuation phases are unchanged, and the barred
Grassmann variables remain analytic partners, so the reflected table
has the same real entries.

\subsection{The auxiliary source kernels}
\label{app:aux-sources}

We now derive the auxiliary values~\eqref{eq:D-summary}, without the
colour factor $\Nc^2$. For one real auxiliary component the source
vertices and the scalar propagators give the first and second source
derivatives of the kernel, the triangle $M$ of~\eqref{eq:M} and a sum
of scalar boxes,
\begin{equation}
  K_{hD}=-8\Nf M,\qquad\qquad K_{hhD}=8\Nf\sum_{j=1}^6 B_j.
 \label{eq:D-kernels}
\end{equation}
The six boxes $B_j$ correspond to the six cyclic orders of the two
labelled stress insertions and the two auxiliary insertions around the
scalar loop. In four of them the stress insertions are next to one
another, and in the other two the auxiliary insertions separate
them. The two kinds are represented by the integrals
\begin{align}
 B_{\rm adj}(q,p)&=\ip d k
 \frac{k_-^2(k+p)_-^2}{(k^2)^2(k+p)^2(k+q)^2},\notag\\
 B_{\rm alt}(q,p)&=\ip d k
 \frac{k_-(k+p)_-(k+q)_-(k+q+p)_-}
 {k^2(k+p)^2(k+q)^2(k+q+p)^2}.
 \label{eq:boxes}
\end{align}
With the measure~\eqref{eq:measure}, the symmetry factors
in~\eqref{eq:gaussian} then give
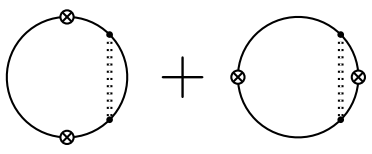
\begin{equation}
 \begin{split}
 \smallgraph{\overviewAuxa}+\smallgraph{\overviewAuxb}&=\lim_{\rm DDR}\left[-\frac2{b_\om}
              \int_q^{(D)}(q^2)^{1-\om}\sum_j B_j\right],\\
 \smallgraph{\overviewAuxc}&=\lim_{\rm DDR}\left[\frac8{b_\om^2}
              \int_q^{(D)}(q^2)^{1-\om}((q+p)^2)^{1-\om}M^2\right].
 \end{split}
 \label{eq:D-values}
\end{equation}
The factor $-2/b_\om$ in the first line includes the symmetry factor
of the graph with one induced line, and in the second line the two identical
triangles are multiplied before the DDR limit is taken. Together
these formulas fix the normalisation of~\eqref{eq:D-summary}.

In the integrals below we write $c_B(\om)=(4\pi)^{-1-\om}\Gamma(1-\om)$
for the prefactor of the scalar parameter integrals, and we use the
convolution of two scalar propagators raised to arbitrary powers,
\begin{equation}
  \ip d q\frac1{(q^2)^a((q+p)^2)^b}
 =\frac{(p^2)^{d/2-a-b}}{(4\pi)^{d/2}}
 \frac{\Gamma(a+b-d/2)\Gamma(d/2-a)\Gamma(d/2-b)}
 {\Gamma(a)\Gamma(b)\Gamma(d-a-b)}.
 \label{eq:master}
\end{equation}
For a $d$-dimensional momentum we also need the normalised angular
integrals of its physical null components,
\begin{equation}
\begin{aligned}
  \frac1{\Omega_{d-1}}\int_{S^{d-1}}\dd\Omega\,(q_+q_-)^j
 &=\frac{2^j j!(q^2)^j}{d(d+2)\cdots(d+2j-2)},\\
 \frac1{\Omega_{d-1}}\int_{S^{d-1}}\dd\Omega\,q_+^a q_-^b
 &=0\qquad(a\ne b).
\end{aligned}
 \label{eq:angular}
\end{equation}
Here $\Omega_{d-1}=2\pi^{d/2}/\Gamma(d/2)$ is the area of the unit
sphere. Both formulas are continued analytically from a domain in which
the integrals converge, and in the induced loops we use them with $D$
in place of $d$.

\subsection{Evaluating the auxiliary integrals}
\label{app:aux-integrals}

\subsubsection{The box of Fig.~\ref{fig:auxiliary}(a) and its surviving pole}

Since the induced line brings a factor $b_\om^{-1}=O(\om)$, the
value~\eqref{eq:D-single-value} with one induced line needs only the $1/\om$
coefficient in the finite part of the outer integral
$J_{\rm adj}=\int_q^{(D)}(q^2)^{1-\om}B_{\rm adj}$. The fundamental loop
and the outer integral live in different dimensions, so we introduce
Schwinger parameters $x,y,z,t$ for $(k^2)^2$, $(k+p)^2$, $(k+q)^2$ and
$(q^2)^{\om-1}$, which keep both dimensions throughout. The Gaussian
integral over the $D$ components common to $k$ and $q$, and over the
additional $\eps$ components of the fundamental loop, gives
\begin{equation}
  \mathsf M=\begin{pmatrix}x+y+z&z\\z&z+t\end{pmatrix},
 \qquad\qquad
 (\det\mathsf M)^{-D/2}(x+y+z)^{-\eps/2}.
 \label{eq:D-Gaussian}
\end{equation}
The matrix $\mathsf M$ acts on the components common to $k$ and $q$,
while the additional components of the fundamental loop belong to $k$
alone and have quadratic coefficient $x+y+z$, which gives the separate
factor $(x+y+z)^{-\eps/2}$. Since every contraction of the covariance
with two null vectors vanishes, only the shift of the loop momenta
contributes to the null numerator. The factor $(x+y+z)^{-\eps/2}$ must
be kept when the outer pole is expanded, as
in~\eqref{eq:finite-part-product}, and integrating over the projective
parameters gives
\begin{align}
 \operatorname{FP}_{\eps=0}J_{\rm adj}
 &=\frac{(4\pi)^{-2-2\om}\Gamma(1-\om)(\om-1)
           \mathrm B(2+\om,2+\om)}
  {(1+\om)\Gamma(1+\om)}p_-^4(p^2)^{\om-1}\notag\\
  &\times\left\{\frac{\om}{1-\om}-\log\frac{4\pi\mu^2}{p^2}
 -\psi(1-\om)+\psi(2)-\psi(2+\om)
 +\psi(\om)-\psi(4+2\om)\right\}.
 \label{eq:D-adj-exact}
\end{align}

We can see where the finite term of $J_{\rm adj}$ comes from before
doing the last parameter integrals. Combining $z$ and $t$, we set
$z=w(z+t)$ and scale $x+y+(z+t)w(1-w)$ to one, so that
$(z+t)w(1-w)=1-x-y$. At fixed $x$ and $y$ the $w$ integral then contains
$\mathrm B(2-\eps/2,\om)\,
{}_2F_1(\eps/2,2-\eps/2;2+\om-\eps/2;x+y)$, and in the connection
formula about $x+y=1$ the coefficient of the analytic series is
\begin{equation}
  \frac{\Gamma(2+\om-\eps/2)\Gamma(\om-\eps/2)}
 {\Gamma(2+\om-\eps)\Gamma(\om)}.
 \label{eq:D-Aeps}
\end{equation}
The zeroth term of the analytic series contains
$\mathrm B(-1+\eps/2,2)$, and the first adds $1/(1-\om)$ to the finite
part, while the higher analytic terms and the second series of the
connection formula are $O(\eps)$ at fixed $\om$. The resulting
${}_4F_3$ series at unit argument has convergence excess three, so this
expansion is valid for $0<\om<1/2$.

The $\eps$ derivative of~\eqref{eq:D-Aeps}, multiplied by the outer
pole, gives the term $\psi(\om)=-1/\om+O(1)$
in~\eqref{eq:D-adj-exact}, which with the prefactor $-1/(96\pi^2)$
gives~\eqref{eq:D-adj-leading}.

\subsubsection{Why the box of Fig.~\ref{fig:auxiliary}(b) vanishes}
\label{app:aux-alt}

Below~\eqref{eq:D-single-value} we used that the two orders of
Fig.~\ref{fig:auxiliary}(b) give zero, and we now show this. In their
box there are two
distinct regions in which a fundamental loop momentum becomes of the order of
the large outer momentum, and their sum has the UV residue
\begin{equation}
 \frac{4(4\pi)^{-D/2}}{\Gamma(D/2)}
  c_B(\om)p_-^4(p^2)^{\om-1}\frac{D-2}{D+2}
 \left[\mathrm B(2+\om,2+\om)
       +\frac4D\mathrm B(3+\om,1+\om)\right].
 \label{eq:D-alt-residue}
\end{equation}
At $D=d$ the factor $D-2$ makes the residue $O(\om)$, and its first
derivative with respect to $D$ is bounded. Once both large-momentum
Taylor terms are subtracted, the region where the fundamental loop and outer momenta are hard together has scaling degree $-2+2\om-\eps$. The
numerator vanishes at the corners where a fundamental loop momentum is soft,
and where two such corners collide the integral reduces to finite null
bubbles of rank two. The finite part of
$\int_q^{(D)}(q^2)^{1-\om}B_{\rm alt}$, the analogue of $J_{\rm adj}$,
therefore remains bounded, also with the dimension derivative of the angular integrals, and the factor $b_\om^{-1}$ of
the induced line sends these graphs to zero.

\subsubsection{The two-triangle graph}
\label{app:aux-two}

We now derive the value~\eqref{eq:D-double-limit} with two induced lines. Both
matter triangles have a soft corner, where the $H$ propagator opposite
the stress insertion carries small momentum, and in each triangle this
corner contributes to $2M/b_\om$
\begin{equation}
  -Z_\om q_-(q+p)_-
       \frac{(q^2)^{\om-1}-((q+p)^2)^{\om-1}}{q^2-(q+p)^2},\qquad\qquad
 Z_\om=\frac{\Gamma(1+2\om)}{\Gamma(1+\om)^2}.
 \label{eq:D-endpoint}
\end{equation}
The difference quotient is smooth at $q^2=(q+p)^2$, where it is
understood as a derivative, and at fixed nonexceptional physical
momentum the whole expression tends to $q_-(q+p)_-/[q^2(q+p)^2]$. In
this limit the factor $b_\om$ from the IR pole of the soft scalar
$H$ has cancelled the coefficient of the induced propagator.

This limit holds at fixed $q$, but in the graph with two induced lines the triangle
sits inside the outer integral, so we must justify using the soft-scalar
form~\eqref{eq:D-endpoint} there. At large $|q|$ there are two further
regions. In the hard region the fundamental loop momentum is of order $q$, and
in the source-soft region it remains of order $p$. With
$\eta=\widehat q^{\,2}/q^2$, the source-soft region contributes to
$2M/b_\om$
\begin{equation}
 \frac{p_-^2(p^2)^{\om-1}}{1+2\om}\left[-\frac{\om}{q^2}
 +\frac{\om\,q\cdot p}{(q^2)^2}
 +\frac{p^2(\eta+\om)}{(3+2\om)(q^2)^2}
 -\frac{2\om(\om+2)(q\cdot p)^2}{(3+2\om)(q^2)^3}\right]+\cdots,
\end{equation}
and the hard region, minus \eqref{eq:D-endpoint} divided by
$Z_\om$, contributes
\begin{equation}
 p_-^2(q^2)^{\om-2}
 \left[-\frac{(1-\om)(2-\om)}6\eta
            +\frac{\om(1+\om)}6\right]+\cdots .
 \label{eq:D-regions}
\end{equation}
In the source-soft region the vector integral is $-p_\mu/2$ times the
scalar integral, and the $\eta$ term comes from the complementary
components of the rank-two covariance. The $\eta$
coefficients of the hard and source-soft regions cancel pointwise as
$\om\to0$, but as they multiply $(q^2)^\om$ and $(p^2)^\om$
respectively, we keep them apart in the outer integration.

In the outer integral the mixed product of the hard and source-soft
terms has a UV pole at $\eps=0$ for fixed $\om$, with
coefficient
\begin{equation}
 \begin{split}
 &\frac{8Z_\om(1-\om)c_B(\om)}{b_\om}
 \frac{2(4\pi)^{-D/2}}{\Gamma(D/2)}p_-^4(p^2)^{\om-1}\\
 &\quad\times\biggl\{\mathrm B(1+\om,1+\om)
 \left[\frac{1+\om}D-\frac{2\om(2\om+5)}{3D(D+2)}\right]
 -\frac{8\mathrm B(3+\om,1+\om)}{D(D+2)}\biggr\}.
\end{split}
 \label{eq:D-fixed}
\end{equation}
The braces equal $1/6$ at $D=2$ and $\om=0$, so the factor
$b_\om^{-1}$ makes both the residue and its finite dimension derivative
$O(\om)$. The square of the source-soft terms has instead a denominator
$\om+\eps/2$, of the second kind discussed at the beginning of this
appendix, with coefficient
\begin{equation}
\begin{split}
  &\frac{\om^2}{(1+2\om)^2}\left[(1-\om)(1-2\om/D)
       -4(1-\om)/D+1/D\right]
 \\
 &-\frac{2\om}{(1+2\om)^2(3+2\om)}\left[\frac{D-2}D+\om\right]
 +\frac{4\om^2(\om+2)}{(1+2\om)^2(3+2\om)D}.
\end{split}
 \label{eq:D-moving}
\end{equation}
At $D=d$ this is $-\om^2/2+O(\om^3)$. Since the denominator is
regular at $\eps=0$ for $\om>0$, the finite part follows by setting $\eps=0$, with no dimension derivative, leaving $O(\om)$. The preceding power denominator $\om+\eps/2-1$ is also regular, with an $O(\om^2)$ coefficient.

So far we have checked the terms that could survive the small induced
coefficients. It remains to justify integrating the rest of the
expansion term by term, which could fail in the large-$q$ tail or at
the two collisions where one of the induced momenta $q$ and $q+p$
vanishes. For $|q|>4|p|$ the
expansion parameter of the exact connection formula for the triangle
is below $1/36$, and combining the hard and source-soft terms through
second order leaves a remainder of the triangle bounded by
$\om r^{2\om-5}$, where $r=|q|/|p|$. Here and in the rest of this
appendix, a bound holds up to a constant and powers of $1+|\log r|$.
The mixed outer radial integral of this remainder is bounded by
$\om r^{-2+2\om-\eps}$, and at either collision, $q=0$ or $q=-p$, the
bound is $\om r^{1+4\om-\eps}$. These exponents lie strictly inside the
range where the integrals converge, also after a derivative with respect
to the dimension, so the remaining graph tends to the free null bubble
in~\eqref{eq:D-double-limit}. This completes the auxiliary calculation.

\subsection{The gauge comparison}
\label{app:rw-gauge}

Here we derive the gauge results~\eqref{eq:gauge-one-main}
and~\eqref{eq:gauge-two-main}, comparing the gauge and auxiliary graphs
at the level of their source kernels, with all the $hA$ and $hAA$
vertices included.

\subsubsection{One induced line}

\begin{figure}[htbp]\centering
\begin{minipage}[t]{.315\linewidth}\centering
\drawGaugeOnea\\[-2pt]{\small (a) Scalar box, $\mathcal T\mathcal TAA$}\\[2pt]{\scriptsize Four labelled cyclic orders}
\end{minipage}
\hfill
\begin{minipage}[t]{.315\linewidth}\centering
\drawGaugeOneb\\[-2pt]{\small (b) Scalar box, $\mathcal TA\mathcal TA$}\\[2pt]{\scriptsize Two labelled cyclic orders}
\end{minipage}
\hfill
\begin{minipage}[t]{.315\linewidth}\centering
\drawGaugeOnec\\[-2pt]{\small (c) Ordinary fermion box}\\[2pt]{\scriptsize Each ordering: $G_{A,++}=0$}
\end{minipage}
\par\medskip
\begin{minipage}[t]{.315\linewidth}\centering
\drawGaugeOned\\[-2pt]{\small (d) Scalar $(hA,A,h)$}\\[2pt]{\scriptsize Eight labelled triangle placements}
\end{minipage}
\hfill
\begin{minipage}[t]{.315\linewidth}\centering
\drawGaugeOnee\\[-2pt]{\small (e) Fermion $(hA,A,h)$}\\[2pt]{\scriptsize Eight labelled triangle placements}
\end{minipage}
\hfill
\begin{minipage}[t]{.315\linewidth}\centering
\drawGaugeOnef\\[-2pt]{\small (f) $(hA,hA)$ bubble}\\[2pt]{\scriptsize $0$: $n_-\!\cdot n_-=0$}
\end{minipage}
\par\medskip
\begin{minipage}[t]{.315\linewidth}\centering
\drawGaugeOneg\\[-2pt]{\small (g) $(hAA,h)$ bubble}\\[2pt]{\scriptsize $0$: direct null contraction}
\end{minipage}
\hfill
\begin{minipage}[t]{.315\linewidth}\centering
\drawGaugeOneh\\[-2pt]{\small (h) Ordinary $(AA,h,h)$}\\[2pt]{\scriptsize $0$: scaleless outer tadpole}
\end{minipage}
\begin{equation}
 \underbrace{(a)+(b)+(d)+(e)}_{-2}
 +\underbrace{(c)+(f)+(g)+(h)}_{0}=-2.
 \label{eq:gauge-one-panels}
\end{equation}
\caption{Graphs with one induced gauge line. A circled cross is a
stress insertion. Unlabelled, it is the ordinary stress vertex, and
labelled $hA$ or $hAA$, it is the vertex of
Fig.~\ref{fig:feynman-rules} at which the stress source and one or two
gauge fields meet the matter line. An $A$ at a black vertex
is the ordinary gauge coupling of $H$ or $\lambda_L$, $AA$ in (h) is the
seagull $H^\dagger AAH$, and an $A$ beside a wavy line names the induced
gauge propagator.
Panels (a) and (b) stand for the six cyclic orders of the scalar box,
and panels (d) and (e) contain the scalar and fermion $hA$ vertices.
Together with the longitudinal part of the gauge propagator, these
four panels give $-2$, as a coefficient of $\Nc^2$. The ordinary
fermion boxes in (c) vanish in every order, also when the two stress
insertions are next to each other. The bubble (f) and its fermion-loop
counterpart vanish, as do the direct $hAA$ contraction (g) and the
factorised outer tadpole (h).}
\label{fig:gauge-one}
\end{figure}

The gauge indices are contracted in $D$ dimensions, while the
matter loop is evaluated in $d=D+\eps$, so the loop momentum $k$ also
has components in $\eps$ directions that only the matter loop sees.
Writing $e_k$ for the square of $k$ in these inner-only directions,
the numerators reduce as
\begin{align}
 (2k+q)_D^2+q^2&=2k^2+2(k+q)^2-4e_k,\notag\\
  (\text{vector product in Fig.~\ref{fig:gauge-one}(b)})_D+q^2
   &=k^2+(k+p)^2+(k+q)^2+(k+p+q)^2\notag\\
   &\quad-2p^2-4e_k.
 \label{eq:rw-gauge-dimensions}
\end{align}
The terms equal to a box denominator cancel that propagator and
leave triangles, and once all the source vertices are summed these
triangles cancel against the diagrams with $hA$ vertices. Neither the
null contraction of two $hA$ vertices nor the direct $hAA$ contraction
removes
the $e_k$ terms, and with all six labelled box orders the difference
from the auxiliary graph is
\begin{equation}
 \smallgraph{\overviewGaugeOnea}+\smallgraph{\overviewGaugeOneb}
 +\smallgraph{\overviewGaugeOned}+\smallgraph{\overviewGaugeOnee}
 -\smallgraph{\overviewAuxa}-\smallgraph{\overviewAuxb}
  =-\frac{8p_-^2}{b_\om}J_{\hat{\ }}
  -\frac8{b_\om}(4J_{e,\mathrm{adj}}+2J_{e,\mathrm{alt}}),
 \label{eq:rw-gauge-corrected}
\end{equation}
where
\begin{equation}
 J_{\hat{\ }}=\int_q^{(D)}(q^2)^{-\om}\ip d k
 \frac{\widehat k^{\,2}(k+q)_-(k+q+p)_-}
 {k^2(k+p)^2(k+q)^2(k+q+p)^2},
 \label{eq:rw-Jhat-definition}
\end{equation}
and
\begin{equation}
 J_{e,\rm adj}=\int_q^{(D)}(q^2)^{-\om}\ip d k
 \frac{e_k k_-^2(k+p)_-^2}
 {(k^2)^2(k+p)^2(k+q)^2}.
 \label{eq:gauge-e-definition}
\end{equation}
The integral $J_{e,\mathrm{alt}}$ has the corresponding numerator
and the four distinct denominators of the box $B_{\rm alt}$
in \eqref{eq:boxes}. Unlike $e_k$, which contains only the inner-only $\eps$ directions, $\widehat k^{\,2}$ in $J_{\hat{\ }}$ contains every component of the fundamental loop momentum outside the
physical plane.

To find the finite part of $J_{\hat{\ }}$ we isolate its singular
projective factor, which, with $v=\om-\eps/2$, is
\begin{equation}
 -v\,\mathrm B(1+v,1+v)
 \mathrm B(\om,2-\eps/2)\mathrm B(\eps/2,1+\eps/2).
 \label{eq:rw-Jhat-restoration}
\end{equation}
Since $v$ depends on $\eps$, the finite part also contains the $v$
derivative of this factor, and the finite part has coefficient
$1/\om+O(1)$ before multiplication by the prefactor $1/\Gamma(\om)$. Once the endpoint is
subtracted, the remaining integral has a positive H\"older margin and
integrable endpoints, and this gives the first limit
in \eqref{eq:gauge-inner}.

For the inner-only integral $J_{e,\mathrm{adj}}$ we use
instead the Gaussian covariance, which gives
\begin{equation}
 \mathop{\rm FP}_{\eps=0}J_{e,\mathrm{adj}}
 =\frac{\Gamma(1-\om)}{(4\pi)^{2+2\om}\Gamma(\om)}
      \frac{\mathrm B(2+\om,3+\om)}{\om}\,p_-^4(p^2)^{\om-1}.
 \label{eq:rw-gauge-restoration}
\end{equation}
The finite part of $J_{e,\mathrm{alt}}$ vanishes for two reasons.
In the proper hard regions the residue and its dimension derivative
contain the angular integral of $q_-^2$, which vanishes
by~\eqref{eq:angular}, and in the
simultaneous-hard region the spin-four term is strictly convergent,
so the explicit $\eps$ of its inner-only covariance has no fixed pole
to compensate it. Collecting the limits,
\begin{equation}
  \begin{gathered}
 \operatorname{FP}_{\eps=0}J_{\hat{\ }}
  \longrightarrow\frac{p_-^2}{16\pi^2p^2},\qquad\qquad
 \operatorname{FP}_{\eps=0}J_{e,\rm adj}
  \longrightarrow\frac{p_-^4}{192\pi^2p^2},\\
 \operatorname{FP}_{\eps=0}J_{e,\rm alt}=0.
 \end{gathered}
 \label{eq:gauge-inner}
\end{equation}
Substituting these limits into \eqref{eq:rw-gauge-corrected} gives
the term of order $\om$ in~\eqref{eq:gauge-one-main},
$-4\om p_-^4/(3\pi p^2)$. Without the inner-only term we would find
$-\om p_-^4/(\pi p^2)$ instead, so the $\eps$ directions change the
coefficient of order $\om$, but in both cases it vanishes as $\om\to0$.

\subsubsection{Two induced lines}

\begin{figure}[htbp]\centering
\begin{minipage}[t]{.315\linewidth}\centering
\drawGaugeTwoa\\[-2pt]{\small (a) Scalar $(h,A,A)$}\\[2pt]{\scriptsize Matter triangle}
\end{minipage}
\hfill
\begin{minipage}[t]{.315\linewidth}\centering
\drawGaugeTwob\\[-2pt]{\small (b) Scalar $(h,AA)$}\\[2pt]{\scriptsize Ordinary seagull bubble: retained}
\end{minipage}
\hfill
\begin{minipage}[t]{.315\linewidth}\centering
\drawGaugeTwoc\\[-2pt]{\small (c) Scalar $(hA,A)$}\\[2pt]{\scriptsize Contact on each gauge line}
\end{minipage}
\par\medskip
\begin{minipage}[t]{.315\linewidth}\centering
\drawGaugeTwod\\[-2pt]{\small (d) Fermion $(h,A,A)$}\\[2pt]{\scriptsize Matter triangle}
\end{minipage}
\hfill
\begin{minipage}[t]{.315\linewidth}\centering
\drawGaugeTwoe\\[-2pt]{\small (e) Fermion $(hA,A)$}\\[2pt]{\scriptsize Contact on each gauge line}
\end{minipage}
\hfill
\begin{minipage}[t]{.315\linewidth}\centering
\drawGaugeTwof\\[-2pt]{\small (f) The two ends joined}\\[2pt]{\scriptsize Two induced lines: $+1$}
\end{minipage}
\par\smallskip
{\small The loops (a)--(e) sum to each shaded blob of (f), and (f) gives $+1$.}
\caption{Graphs with two induced gauge lines, which join two
fundamental loops with one stress insertion each. Since each shaded
blob in (f) is the sum of (a)--(e), the diagram (f) includes every
cross term, with the reverse kernel transposed as
in~\eqref{eq:gauge-double-exact}.}
\label{fig:gauge-two}
\end{figure}

At each end of the two gauge propagators we need the kernel $K_h$,
the sum of the loops of Fig.~\ref{fig:gauge-two}(a)--(e), with the $q$
index first and the $q+p$ index second. Its components are given
in~\eqref{eq:gauge-source-S} below. Closing it with the transposed
reverse kernel includes every product of these loops, and the
difference from the auxiliary graph with two induced lines is
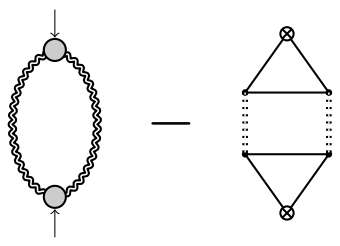
\begin{equation}
  \smallgraph{\overviewGaugeTwof}-\smallgraph{\overviewAuxc}
  =\frac8{b_\om^2}\int_q^{(D)}(q^2)^{-\om}((q+p)^2)^{-\om}
       \Bigl[\frac{K_{h,\mu\nu}K_{h,\mu\nu}}{64\Nf^2}-q^2(q+p)^2M^2\Bigr].
 \label{eq:gauge-double-exact}
\end{equation}
The kernel $K_h$ is evaluated in $d$ dimensions, with its open
indices contracted in $D$, and the product $K_{h,\mu\nu}K_{h,\mu\nu}$
involves no complex conjugation.

Recall that the vectors $n_\pm$ defined above~\eqref{eq:stress-source}
vanish
outside the physical plane. Besides the scalar and fermion triangles,
the kernel $K_h$ contains the bubble integrals
\begin{align}
 \mathcal I(p)&=\ip d k\,\frac{k_-(k+p)_-}{k^2(k+p)^2}
   =-\frac{\om b_\om\,p_-^2(p^2)^{\om-1}}{2(1+2\om)},\notag\\
 \mathcal C_\mu(q)&=\ip d k\,\frac{(2k-q)_-(2k-q)_\mu}{k^2(k-q)^2}
   =\frac{b_\om(q^2)^{\om-1}}{1+2\om}
       (q_-q_\mu-q^2n_{-,\mu}).
 \label{eq:gauge-bubbles}
\end{align}
In terms of these bubbles, and again with the $q$ gauge index first
and the $q+p$ index second, the kernel is
\begin{align}
 \frac{K_{h,\mu\nu}}{8\Nf}={}&\ip d k\,\frac{k_-(k+p)_-(2k-q)_\mu(2k+p-q)_\nu}
                           {k^2(k+p)^2(k-q)^2}
   -\delta_{\mu\nu}\mathcal I(p)\notag\\
 &-\tfrac12\mathcal C_\mu(q)n_{-,\nu}
   -\tfrac12 n_{-,\mu}\mathcal C_\nu(q+p)\notag\\
 &-\tfrac12\ip d k\,\frac{k_-(k+p)_-(k-q)_-(2k+p)_-}
                         {k^2(k+p)^2(k-q)^2}
                      n_{+,\mu}n_{+,\nu}\notag\\
 &+\tfrac12\mathcal I(-q)n_{+,\mu}n_{-,\nu}
   +\tfrac12\mathcal I(-q-p)n_{-,\mu}n_{+,\nu}.
 \label{eq:gauge-source-S}
\end{align}
The first two lines contain the scalar triangle, the seagull
$-\delta_{\mu\nu}\mathcal I(p)$ and the two loops with a scalar $hA$
vertex, and the last two lines the fermion triangle and its two loops
with an $hA$ vertex. The $hAA$ tadpole is scaleless and gives no
term.

Since the leading scalar-soft contractions agree with those of the
auxiliary graph, as in \eqref{eq:gauge-endpoint-main}, a difference
can come only from the full rank-two bubble of the source-soft
region. To write this bubble we let $\delta_d$ be the metric of the
fundamental loop and
$\widehat\delta_d^{\mu\nu}=\delta_d^{\mu\nu}
-\tfrac12(n_+^\mu n_-^\nu+n_-^\mu n_+^\nu)$ its part outside the
physical plane, so that
$\widehat\delta_{d,\mu\nu}k^\mu k^\nu=\widehat k^{\,2}$.
In terms of $\mathcal I(p)$ of \eqref{eq:gauge-bubbles} the bubble is
\begin{equation}
 \ip d k\,\frac{k^\mu k^\nu k_-(k+p)_-}{k^2(k+p)^2}
 =-\frac{\mathcal I(p)}{4(3+2\om)}
 \left[\frac{p^2}{\om}\widehat\delta_d^{\mu\nu}
       +p^2\delta_d^{\mu\nu}
       -2(2+\om)p^\mu p^\nu\right].
 \label{eq:rw-soft-tensor}
\end{equation}
The tensor reduction also gives terms in $n_-^\mu n_-^\nu$ and
$n_-^\mu p^\nu+p^\mu n_-^\nu$. Since
$p_-(n_-^\mu p^\nu+p^\mu n_-^\nu)-p^2n_-^\mu n_-^\nu
=p_-^2(\delta_d-\widehat\delta_d)^{\mu\nu}$, they cancel the pole of
the metric term in the physical plane, and only $\widehat\delta_d$
keeps a $1/\om$.
After transverse projection, the part of~\eqref{eq:rw-soft-tensor}
enhanced by $1/\om$ is
$-p^2\mathcal I(p)\,P_q\widehat\delta_D P_q/[\om(3+2\om)q^2]$, where
$P_q$ is the projector of~\eqref{eq:gauge-endpoint-main} and $\widehat\delta_D$ is defined as $\widehat\delta_d$ but
in $D$ dimensions. The metric in $P_q$ is $\delta_d$ in a fundamental-loop kernel and $\delta_D$ in the induced loop, as here. In the difference
between the gauge and auxiliary graphs, the fixed-pole coefficient of
this enhanced part is proportional to $q_-^2\widehat q^{\,2}/(q^2)^2$,
whose angular integral vanishes at every $D$, and so does its
dimension derivative.

The source-soft square instead has the angular factor
$(D-2)(1-1/D)$. Once $b_\om^{-2}$ is included its coefficient is
$O(\om^2)$, so that dividing by $\om+\eps/2$ leaves $O(\om)$. The
ordinary fixed-pole residues and their finite dimension-derivative
terms are also $O(\om)$.

It remains to show that the rest of the expansion can be integrated
term by term. The common leading contraction cancels in the
difference, and the exact connection~\eqref{eq:rw-connection} bounds
the remaining normalised tensor and scalar tails by
$\om r^{2\om-3}$ and $\om r^{2\om-5}$, while their cross term has
radial bound $\om r^{-2+2\om-\eps}$. Near a collision the tensor
contains two powers of the soft momentum in its numerator and is a
bounded angular function times $(q^2)^\om$, while the scalar triangle
is proportional to $q_-(q^2)^{\om-1}$. The resulting bound near a
collision is $\om r^{1-\eps}$, with no inverse power of a null
component. Since these estimates also control the first dimension
derivative, they establish~\eqref{eq:gauge-two-main}.

\subsection{The right-gaugino reduction and bilinear integrals}
\label{app:bilinear}

We obtain the right-gaugino coefficients \eqref{eq:R-values}, the
sums of the graphs of Fig.~\ref{fig:right}, in two steps. Summing over
the positions of the two stress insertions on the fundamental loop turns
the right-gaugino numerators into auxiliary numerators and those of a
fermion bilinear, whose integrals are those of the single and double
$\psi_R$ exchanges of sections 4.1 and 4.2 of~\cite{CurrentCalculation},
here in the present normalisation.

\subsubsection{Source identities and normalisation}

To name the bilinear integrals that enter \eqref{eq:R-values}, we add
a source $\rho$ for the fermion bilinear $\bar\lambda_L\sigma^3\lambda_L$,
with $\sigma^3$ acting on $\dot\alpha$, which is the fundamental part of
the current $J^3$ up to normalisation: through the exchanges below its
two-point function is $-4\langle J^3J^3\rangle$. Summed over the
positions of the stress insertions, the fundamental-loop numerators then
obey
\begin{equation}
 K_{hR}=\ii(2q+p)_-K_{hD},\qquad\qquad
  K_{hhR}+p_-^2K_{\rho\rho R}
       =16\ii \Nf q_-\sum_j B_j .
 \label{eq:R-source}
\end{equation}
For Fig.~\ref{fig:right}(a) and (b) we use~\eqref{eq:R-numerator}, and each
order of Fig.~\ref{fig:right}(c) is paired with its reverse.

Contracted with $G_{\psi_R}$ of~\eqref{eq:G0}, for the two independent
complex gauginos, these identities give $-4$ times the auxiliary
integrals with the weight~\eqref{eq:chi}, which
by~\eqref{eq:rw-weighted-zero} can be replaced by the unweighted ones,
so only the bilinear terms are new.

We strip the bilinear terms of their homogeneous momentum factor and
set $p_+=p_-=1$ and $\mu=1$, which leaves the dimensionless integrals
\begin{align}
 \mathcal J_1(\om,\eps)
 &=\frac{8\pi}{b_\om}
 \int_\ell^{(D)}\frac{\ell_+}{(\ell^2)^\om}
  \ip d k\frac{k_-^2}{(k^2)^2(k-\ell)^2}\left[\frac{(k+p)_-}{(k+p)^2}+\frac{(k-p)_-}{(k-p)^2}\right],
 \label{eq:psi-one-integral}\\
 \mathcal J_2(\om,\eps)
 &=-\frac{16\pi}{b_\om^2}\int_\ell^{(D)}
 \frac{\ell_+(\ell+p)_+M(\ell,p)^2}
 {(\ell^2)^\om((\ell+p)^2)^\om}.
 \label{eq:psi-two-integral}
\end{align}
These expressions include the components and both orders of the
sources, and their DDR limits, $-2$ and $+1$, are the contributions of
the current diagrams of~\eqref{eq:R-values} to $k$.

Setting $\mu=1$ loses nothing, since restoring $\mu$ only adds scale
logarithms multiplied by pole residues that vanish in the final
limit. For each of the two integrals we now isolate the finite term
that survives and bound the remainder.

\subsubsection{One induced line}

The two orders in \eqref{eq:psi-one-integral} are related by
reflection and so are equal. We first perform the integral over the
induced momentum $\ell$, a vector convolution whose residue is
$c_\psi(\om)k_+$, where
\begin{equation}
 c_\psi(\om)=\frac{2(4\pi)^{-1-\om}}{\Gamma(2+\om)}
 \longrightarrow\frac1{2\pi}.
 \label{eq:cpsi}
\end{equation}
After this convolution the remaining
fundamental-loop integral is
\begin{align}
  \mathcal Q(v,a)&=\ip{2+2v}k
 \frac{k_+k_-^2(k_-+1)}{(k^2)^{a+1}(k+p)^2}\notag\\
 &=-\frac{(4\pi)^{-1-v}\Gamma(a-v)\Gamma(2+v-a)\Gamma(1+v)}
 {\Gamma(a)\Gamma(3+2v-a)}
 \left[1-\frac{v(1+v)}{a(3+2v-a)}\right].
 \label{eq:Q}
\end{align}
The bracket in $\mathcal Q$ comes from writing
$k_+k_-=k^2-\widehat k^{\,2}$ and applying the scalar
convolution~\eqref{eq:master} to both terms, so $\mathcal Q$ keeps the complementary numerator
$\widehat k^{\,2}$ until the last limit.

In the end the induced and fundamental-loop integrations must be done in $D$
and $d$ dimensions. It is convenient to perform both first in the
common dimension $D=2+2v$, with $v=\om-\eps/2$ as
in~\eqref{eq:rw-Jhat-restoration}, and then restore the dimension of the fundamental loop.
In this common dimension the vector convolution has coefficient
\begin{equation}
 \frac{(4\pi)^{-1-v}\Gamma(\eps/2)\Gamma(v)\Gamma(2-\eps/2)}
 {\Gamma(\om)\Gamma(2+\om-\eps)}
 =\frac{c_\psi(\om)}{\eps}+C_0(\om)+O(\eps),
 \label{eq:aux-convolution}
\end{equation}
and $\mathcal J_1$, with both integrations in this dimension, is
$16\pi/b_\om$ times this coefficient times $\mathcal Q(v,1+\eps/2)$.
Expanding in $\eps$ differentiates both arguments of $\mathcal Q$.
The derivative with respect to $v$ changes the dimension of the fundamental loop and
is an artefact of the common intermediate dimension, whereas the
derivative with respect to $a$ changes the propagator exponent.
Restoring the fundamental loop to $d$ adds one half of the
derivative with respect to the dimension of the fundamental loop of the local pole residue, which
cancels the $-\partial_v\mathcal Q$ term. The exponent derivative
remains, so the finite part is
\begin{align}
 \operatorname{FP}_{\eps=0}\mathcal J_1
 &=\frac{16\pi}{b_\om}
 \left[C_0(\om)\mathcal Q(\om,1)
       +\frac{c_\psi(\om)}2
        \partial_a\mathcal Q(\om,a)\big|_{a=1}\right],\notag\\
 C_0(\om)&=\frac{c_\psi(\om)}2
 [\log(4\pi)-\psi(\om)-\psi(2)
               +2\psi(2+\om)-\gamma_E].
 \label{eq:psi-one-finite}
\end{align}
As $\om\to0$ the three ingredients of this finite part behave as
\begin{equation}
 C_0(\om)=\frac{c_\psi(\om)}{2\om}+O(1),\qquad\qquad
 \mathcal Q(\om,1)\longrightarrow-\frac1{4\pi},\qquad\qquad
 \partial_a\mathcal Q(\om,a)\big|_{a=1}=O(1).
 \label{eq:bilinear-one-leading}
\end{equation}
Since $b_\om^{-1}\sim2\pi\om$, only the $C_0\mathcal Q$ term
survives, and it gives $\lim_{\rm DDR}\mathcal J_1=-2$. The outer pole residue itself is
$16\pi c_\psi\mathcal Q(\om,1)/b_\om=O(\om)$, so restoring $\mu$
leaves no scale logarithm.

\subsubsection{Two induced lines}

The graph with two induced lines contains the same triangle $M$ as the auxiliary
calculation, and at unit external momentum its Feynman-parameter
representation is
\begin{align}
 \frac{2M}{b_\om}&=\frac{2(1-\om)\Gamma(2\om)}{\Gamma(\om)^2}\int_{x,y,z\geq0}
 \frac{(x\ell_- -z)(x\ell_-+1-z)
 \delta(1-x-y-z)\,\dd x\dd y\dd z}
 {[xy\ell^2+xz(\ell+p)^2+yz]^{2-\om}}.
 \label{eq:U-parameters}
\end{align}
The prefactor is $\om+O(\om^2)$, so $2M/b_\om$ has a nonzero limit
only where the parameter integral has a compensating $1/\om$. Since
the numerators vanish at the other corners, this happens only at the
corner $x=1$, which corresponds to the soft fundamental scalar and gives
$2M/b_\om\to\ell_-(\ell+p)_-/[\ell^2(\ell+p)^2]$.

Before using this limit in \eqref{eq:psi-two-integral} we must
control large $\ell$, where the triangle has the expansion
\begin{equation}
 \frac{2M}{b_\om}=(1-\om)\ell_-^2(\ell^2)^{\om-2}
       -\frac{\om}{1+2\om}\frac1{\ell^2}+\cdots .
 \label{eq:U-tail}
\end{equation}
The squares of the two displayed terms have nonzero angular spin, so
their mixed product is the only term with a fixed UV pole,
and at $v=\om-\eps/2$ its coefficient is
\begin{equation}
 A_\om(v)=\frac{32\pi\om(1-\om)(4\pi)^{-1-v}}
 {(1+2\om)\Gamma(3+v)}.
 \label{eq:psi-two-tail}
\end{equation}
Subtracting this term above a fixed radius $r_0$ leaves
$-\partial_vA_\om(\om)/2-A_\om(\om)\log r_0=O(\om)$. The rest of the
integrand has a radial tail bounded by $r^{-3+2\om_0}$ for
$0<\om\leq\om_0<1/4$, while each collision is bounded by
$r^{4\om}\dd r$. These estimates allow us to use the limiting
integral
\begin{equation}
  \lim_{\rm DDR}\mathcal J_2=-4\pi\ip2\ell
       \frac{\ell_-(\ell+p)_-}{\ell^2(\ell+p)^2}=1,
 \label{eq:psi-two-value}
\end{equation}
where at unit external momentum the normalised angular integral of
$1/[\ell_+(\ell_++1)]$ is $-1$ inside the unit circle and zero outside,
and the radial integral then gives $-1/(4\pi)$.
\subsection{The auxiliary integrals with gaugino weights}
\label{app:weighted-auxiliary}

The reduction \eqref{eq:R-source} of the right-gaugino numerators
multiplies the auxiliary graphs by the physical-plane factor
\eqref{eq:chi}, and by its product with the same factor at $q+p$.
Before we can use the auxiliary values in the right-gaugino result we
must show that their difference from unit weight vanishes,
\begin{equation}
\begin{gathered}
 \lim_{\rm DDR}\Bigl[\frac1{b_\om}\int_q^{(D)}(q^2)^{1-\om}\,\eta\sum_jB_j\Bigr]=0,\\
 \lim_{\rm DDR}\Bigl[\frac1{b_\om^2}\int_q^{(D)}(q^2)^{1-\om}((q+p)^2)^{1-\om}
 \Bigl(1-\frac{q_+q_-(q+p)_+(q+p)_-}{q^2(q+p)^2}\Bigr)M^2\Bigr]=0,
\end{gathered}
 \label{eq:rw-weighted-zero}
\end{equation}
with $\eta=\widehat q^{\,2}/q^2$ as in \eqref{eq:D-regions}. These are
the integrals of~\eqref{eq:D-values} with the weights of one and of two
gaugino lines. Both weights contain a complementary momentum square
with a small angular factor, and we must check whether this factor
multiplies a regulator pole.

\subsubsection{One induced line}

We begin with the weighted box of Fig.~\ref{fig:auxiliary}(a). With $v=\om-\eps/2$ as in
\eqref{eq:aux-convolution}, the Schwinger Gaussian common to the two
loops gives
\begin{align}
 J_{\hat{\ },\mathrm{adj}}
 &=\frac{\mu^\eps(4\pi)^{-(d+D)/2}\Gamma(1-v)
                              p_-^4(p^2)^{v-1}v}{\Gamma(\om)}\,\mathcal P,\notag\\
 \mathcal P&=\int_0^1\dd z\,z^{-2+\eps/2}(1-z)^{\om-1}
              \int_0^1\dd t\,t^{\om-1}(1-t)^{1-\eps/2}G(z,t),\notag\\
 G(z,t)&=\int_0^1\dd x\,(1-x)x^{1+v}
              (1-zt)^2[1-x(1-zt)]^{1+v}.
 \label{eq:rw-adjacent}
\end{align}
We subtract the singular endpoint $z=0$ with
$G(0,t)=\mathrm B(2+v,3+v)$ and $G_z(0,t)=t(v-1)G(0,t)$, and these
two terms give the residue
\begin{equation}
 \operatorname*{Res}_{\eps=0}\mathcal P
   =\frac{4(1-\om)\mathrm B(2+\om,3+\om)}
           {\om(\om+1)(\om+2)}.
 \label{eq:rw-adjacent-residue}
\end{equation}
The residue is $O(1/\om)$ and the finite parameter integral is
$O(1/\om^2)$, but the analytic prefactor is $O(\om^2)$ and its first
$\eps$ derivative is $O(\om)$, so the finite part of
$J_{\hat{\ },\mathrm{adj}}$ is bounded.
The remaining factor $b_\om^{-1}$ then sends the weighted stress
contribution to zero.

For the orders of Fig.~\ref{fig:auxiliary}(b) the corresponding angular
coefficient is
\begin{equation}
 \frac{D-2}{D+4}
      \left[\mathrm B(2+\om,2+\om)
       +\frac4{D+2}\mathrm B(3+\om,1+\om)\right].
 \label{eq:rw-alt-residue}
\end{equation}
Its dimension derivative is bounded and is included in the finite
part, and once both proper hard regions are subtracted, the
simultaneous-hard region is strictly integrable. The induced
coefficient $b_\om^{-1}$ then sends this ordering to zero as well.

\subsubsection{Two induced lines}

We first insert the scalar-soft triangle \eqref{eq:D-endpoint} in
the weighted graph. This part has no outer $\eps$ pole, the weight for two induced lines in \eqref{eq:rw-weighted-zero} lies between zero and one, and the complementary angular integral tends to zero. The difference
between the exact triangle and the scalar-soft triangle still
requires subtraction, and for its angular reduction we use the
normalised integrals
\begin{equation}
\begin{aligned}
 I[f]&=\frac1{\Omega_{D-1}}\int_{S^{D-1}}\dd\Omega\,f,\\
 J[f]&=\frac1{\Omega_{D-1}}\int_{S^{D-1}}\dd\Omega\,
                                        f\,\frac{(q\cdot p)^2}{p^2q^2},\\
 L[f]&=\frac1{\Omega_{D-1}}\int_{S^{D-1}}\dd\Omega\,
                                        f\,\frac{q_-^2(q\cdot p)^2}{(q^2)^2p_-^2}.
\end{aligned}
\label{eq:rw-angular-integrals}
\end{equation}
They obey, for integers $m\geq1$,
\begin{equation}
  \begin{gathered}
 I[\eta^m]=\frac{D-2}{D+2m-2},\qquad\qquad
 J[\eta^m]=\frac{I[\eta^m]}{D+2m},\\
 L[\eta^m]=\frac{2I[\eta^m]}{(D+2m)(D+2m+2)}.
 \end{gathered}
 \label{eq:rw-angular}
\end{equation}
For $f=1$ they equal $1$, $1/D$ and $2/[D(D+2)]$.
The mixed term generates three polynomials in $\eta$,
\begin{align*}
 S_0&=2\eta-\eta^2,\\
 S_1&=-(1+\om)\eta+(1+\om/2)\eta^2,\\
 S_2&=\left[1+\om/2+\om(1+\om)/3\right]\eta
       -\left[1+\om/2+\om(1+\om)/6\right]\eta^2 .
\end{align*}
In terms of these polynomials, the fixed-pole coefficient after the
endpoint subtraction is
\begin{equation}
  \frac{\om}{1+2\om}[-4L(S_2)-2J(S_1)+2L(S_1)+J(S_0)]
       -\frac{2\om(\om+2)}{(1+2\om)(3+2\om)}L(S_0).
 \label{eq:rw-H}
\end{equation}
This coefficient multiplies the common factor
$16Z_\om(1-\om)\,2(4\pi)^{-D/2}p_-^4(p^2)^{\om-1}/\Gamma(D/2)$. At
$D=d$ the coefficient is $13\om^2/72+O(\om^3)$ and its first $D$
derivative is $O(\om)$, so both contributions vanish in the last
limit.

The source-soft square, now weighted for two induced lines, has the
denominator $\om+\eps/2$ and the coefficient
\begin{align}
 &\frac{\om^2}{(1+2\om)^2}
 \Bigl\{I[(1-2\om)\eta+\om\eta^2]
       +4J[\om^2\eta-\tfrac12\om(\om+1)\eta^2]\notag\\
 &\hspace{28mm}-4J[(1-2\om)\eta+\om\eta^2]+J(S_0)\Bigr\}\notag\\
 &\quad-\frac{2\om}{(1+2\om)^2(3+2\om)}I[S_0(\eta+\om)]
       +\frac{4\om^2(\om+2)}{(1+2\om)^2(3+2\om)}J(S_0).
 \label{eq:rw-Cmove}
\end{align}
At $D=d$ this is $-4\om^2/9+O(\om^3)$, which differs from the
unweighted value $-\om^2/2$ of \eqref{eq:D-moving}. Since the
denominator is regular at $\eps=0$ for fixed $\om$, evaluating it
there leaves $O(\om)$. The preceding power denominator
$\om+\eps/2-1$ leaves no surviving term either.

It remains to control the finite remainder. For $|q|>4|p|$ we use the
exact triangle connection, whose expansion parameter is there below
$1/36$. Removing the full second-order hard and rank-two source-soft
terms leaves a remainder bounded by $\om r^{2\om-5}$, and the mixed
outer tail is then bounded by $\om r^{-2+2\om-\eps}$. Both external
collisions have positive radial margins, which the weight for two induced lines
preserves. For a correlated collision we split the physical radius at
$\sqrt\eta$ to control the angular derivative, recalling that the
normalised angular integral of $\eta^m$ is $O(D-2)$ for every
positive $m$, rather than $O((D-2)^m)$. These bounds establish
\eqref{eq:rw-weighted-zero}.

\subsection{The scalar and left-gaugino cancellation}
\label{app:scalar-left}

We now derive the cancellation~\eqref{eq:scalar-left-panels} of the
graphs of the four real scalars $\phi$ and the two independent
complex left gauginos $\psi_L$.

\begin{figure}[htbp]\centering
\begin{minipage}[t]{.315\linewidth}\centering
\drawScalarLefta\\[-2pt]{\small (a) One $\phi$ line}\\[2pt]{\scriptsize Sum over $\phi$: $0$}
\end{minipage}
\hfill
\begin{minipage}[t]{.315\linewidth}\centering
\drawScalarLeftb\\[-2pt]{\small (b) Potential vertex, $\mathcal T\mathcal T$}\\[2pt]{\scriptsize $0$: factorised outer tadpole}
\end{minipage}
\hfill
\begin{minipage}[t]{.315\linewidth}\centering
\drawScalarLeftc\\[-2pt]{\small (c) One $\psi_L$ line}\\[2pt]{\scriptsize Two $\mathcal T$ on $H$ only: $0$}
\end{minipage}
\par\medskip
\begin{minipage}[t]{.315\linewidth}\centering
\drawScalarLeftd\\[-2pt]{\small (d) $\phi$: triangle--triangle}\\[2pt]{\scriptsize Yukawa kernels}
\end{minipage}
\hfill
\begin{minipage}[t]{.315\linewidth}\centering
\drawScalarLefte\\[-2pt]{\small (e) $\phi$: triangle--potential}\\[2pt]{\scriptsize Also include the reversed pair}
\end{minipage}
\hfill
\begin{minipage}[t]{.315\linewidth}\centering
\drawScalarLeftf\\[-2pt]{\small (f) $\phi$: potential--potential}\\[2pt]{\scriptsize $0$ in the DDR limit}
\end{minipage}
\par\medskip
\begin{minipage}[t]{.315\linewidth}\centering
\drawScalarLeftg\\[-2pt]{\small (g) Two $\psi_L$ lines}\\[2pt]{\scriptsize Sources on $H$, not $\lambda_R$}
\end{minipage}
\begin{equation}
 (a)=(b)=(c)=0,\qquad\qquad (d)+(e)+(f)+(g)=0.
 \label{eq:scalar-left-panels}
\end{equation}
\caption{Contributions of the scalars $\phi$ and the left
gauginos $\psi_L$. With one induced line, the sum over the four real
$\phi$ and the sum over the two complex $\psi_L$ each vanish. With
two induced lines the combined sum (d)--(g) vanishes, and the
graph (f) with two potential vertices also vanishes by itself, while the mixed
products (e) remain in the sum. A potential bubble is an
$(h,\phi^2)$ insertion and has to be combined with the Yukawa triangle
before the two kernels are multiplied. No stress insertion acts on a
$\lambda_R$ segment.}
\label{fig:scalar-left}
\end{figure}

\subsubsection{Source kernels and grouped remainder}

We must keep the potential vertex even though the graph with two of
them vanishes after integration, because in each kernel with one stress
insertion it cancels a two-propagator part of the Yukawa
triangle. To write the kernels we introduce the two triangle integrals
\begin{equation}
 C=\ip d k\frac{k_-(k+p)_-(k-q)_+}{k^2(k+p)^2(k-q)^2},
 \qquad\qquad
 E=\ip d k\frac{k_-(k+p)_-(k-q)_{\hat{\ }}^2}
                         {k^2(k+p)^2(k-q)^2}.
 \label{eq:CE}
\end{equation}
The kernels with one stress insertion, including the potential vertex for $\phi$,
are then
\begin{equation}
 K_{h\phi}=4\Nf\bigl((2q+p)_-C-2E\bigr),\qquad\qquad
 K_{hL}=16\ii \Nf C.
 \label{eq:phiL-source}
\end{equation}

Once the scalar and gaugino multiplicities are combined, the parts
built only from the scalar bilinear integral vanish, by
\eqref{eq:scalar-one-zero} with one induced line and by
\eqref{eq:scalar-two-integral} with two, which we derive in the next
subsection. The complementary terms that remain in the sum over
components are
\begin{align}
 \Pi_1
  &=-\frac{16}{b_\om}\sum_\pm
       \int_q^{(D)}(q^2)^{-\om}\ip d k
       \frac{k_-^2(k\pm p)_-^2(k-q)_{\hat{\ }}^2}
            {(k^2)^2(k\pm p)^2(k-q)^2},\notag\\
 \Pi_2
  &=\frac{32}{b_\om^2}\int_q^{(D)}(q^2)^{-\om}((q+p)^2)^{-\om}
              \bigl[E^2-(2q+p)_-CE\bigr].
 \label{eq:phiL-remainders}
\end{align}
The bracket in $\Pi_2$ is a difference of squares,
\begin{equation}
 E^2-(2q+p)_-CE
 =\frac14\Bigl\{[(2q+p)_-C-2E]^2-[(2q+p)_-C]^2\Bigr\},
 \label{eq:phiL-grouped-square}
\end{equation}
the square of the kernel of $\phi$ in~\eqref{eq:phiL-source} less the
square of its part built from $C$, so that it contains no $C^2$ term:
the $C^2$ terms, which both fields give, are among the scalar bilinear
terms that vanish by~\eqref{eq:scalar-two-integral}.

\subsubsection{The scalar bilinear terms}

The graph of the scalar bilinear with one induced line has $(k-\ell)_+$ in place
of $\ell_+$ in \eqref{eq:psi-one-integral}, and at dimension $2+2v$
the two vector convolutions have ratio $v/(1+v-\om)$. With the same
restoration of the dimension of the fundamental loop as for $\mathcal J_1$, the
$\MS$-subtracted value of this graph is
\begin{equation}
 \frac{\om}{8\pi}\mathcal J_1^{\MS}
   +\frac{\om-1}{16\pi}\operatorname*{Res}_{\eps=0}\mathcal J_1\longrightarrow0.
 \label{eq:scalar-one-zero}
\end{equation}
Both terms vanish, since $\mathcal J_1^{\MS}$ has a finite DDR
limit and its pole residue is $O(\om)$.

With two induced lines the matter triangle is $C$ of \eqref{eq:CE}, and at
unit external momentum its leading hard and source-soft terms are
\begin{equation}
 -\frac{\om b_\om}{2(1+2\om)}\bigl[-2q_-(q^2)^{\om-1}
       +(1-\om)q_+q_-^2(q^2)^{\om-2}\bigr]
 \quad\text{and}\quad
 \frac{\om b_\om}{2(1+2\om)}\,\frac{q_+}{q^2}.
 \label{eq:scalar-tail}
\end{equation}
These coefficients stay finite as $\om\to0$. Only their mixed product has an outer pole,
and its residue and dimension derivative carry, once $b_\om^{-2}$ is
included, the factor $\om^2/[4(1+2\om)^2]=O(\om^2)$. After this term
is subtracted, the tail converges radially with a strict margin, and
at the collisions the integrand grows at most logarithmically, with
measure $r^{1-\eps}\dd r$. Consequently,
\begin{equation}
 \lim_{\rm DDR}\left[b_\om^{-2}\int_q^{(D)}
              (q^2)^{-\om}((q+p)^2)^{-\om}C(q,p)^2\right]=0 .
 \label{eq:scalar-two-integral}
\end{equation}
The scalar bilinear terms of the component reduction are multiplied
by finite component tensors, and so they vanish as well.

\subsubsection{The remainder with one induced line}

The first remainder in \eqref{eq:phiL-remainders} contains
$(k-q)_{\hat{\ }}^2$, and we evaluate it in the Schwinger
representation, which shows how the inner-only directions contribute
to the finite part. With the function $G(z,t)$ of
\eqref{eq:rw-adjacent}, the combined Gaussian gives
\begin{align}
  \mathcal P_E={}&\int_0^1\dd z\,z^{-1+\eps/2}(1-z)^\om
 \int_0^1\dd t\,t^{\om-1}(1-t)^{-\eps/2}G(z,t)\notag\\
 &\hspace{20mm}\times
  \left[v\left(\frac{1-t}{z}+t\right)+\frac{\eps}{2}\right],
 \label{eq:phiL-single-KE}\\
 \Pi_1
  ={}&-\frac{32\mu^\eps(4\pi)^{-(d+D)/2}\Gamma(1-v)}
              {b_\om\Gamma(\om)}
 p_-^4(p^2)^{v-1}\mathcal P_E .
 \label{eq:phiL-single-exact}
\end{align}
The last term $\eps/2$ in the bracket comes from the inner-only
covariance, and \eqref{eq:phiL-single-exact} includes both routings of the stress source.

As for the weighted box of Fig.~\ref{fig:auxiliary}(a), the endpoint values
$G(0,t)=\mathrm B(2+v,3+v)$ and $G_z(0,t)=t(v-1)G(0,t)$ isolate the
four singular terms of $\mathcal P_E$,
\begin{align}
 \mathcal P_{E,\rm sing}={}&\mathrm B(2+v,3+v)\Bigl\{
 v\,\mathrm B(\om,2-\eps/2)\mathrm B(\eps/2-1,1+\om)
 +\mathrm B(\eps/2,1+\om)\notag\\
 &\times\Bigl[v(v-1)\mathrm B(1+\om,2-\eps/2)
 +v\,\mathrm B(1+\om,1-\eps/2)
 +\frac{\eps}{2}\mathrm B(\om,1-\eps/2)\Bigr]\Bigr\}.
 \label{eq:phiL-single-subtractions}
\end{align}
Their pole residue is
\begin{equation}
  \operatorname*{Res}_{\eps=0}\mathcal P_E
 =\frac{2\om(\om-1)\mathrm B(2+\om,3+\om)}
        {(1+\om)(2+\om)}.
 \label{eq:phiL-single-residue}
\end{equation}
The last term in \eqref{eq:phiL-single-subtractions} has no pole, but
its factor $\eps$ multiplies the singularity of the beta function and
leaves the finite contribution $\mathrm B(2+\om,3+\om)/\om$, which we
keep.

The other subtracted coefficients stay bounded as $\om\to0$, since
$G(z,t)-G(0,t)-zG_z(0,t)=O(z^2t^2)$ and $G(z,t)-G(0,t)=O(zt)$
uniformly, also after the first dimension derivative, and their
parameter integrals have positive endpoint margins. Thus
$\operatorname{FP}\mathcal P_E=1/(12\om)+O(1)$, and keeping the
analytic prefactor together with its derivative multiplying the
residue gives
\begin{equation}
 \operatorname{FP}_{\eps=0}\Pi_1
  =-\frac{\om p_-^4}{3\pi p^2}+o(\om)
 \longrightarrow0 .
 \label{eq:phiL-single-zero}
\end{equation}

\subsubsection{The remainder with two induced lines}
\label{app:rw-scalar-double}

In the rest of this appendix we derive the second zero
in~\eqref{eq:phiL-main-zero}. The second remainder in
\eqref{eq:phiL-remainders} contains $E^2-(2q+p)_-CE$, and the
complementary factor $E$ cannot be set to zero at the outset, for two
reasons. The hard and source-soft regions have opposite poles of the fundamental loop with different momentum scale factors, and their products can
meet an outer UV pole. We therefore keep both regions
through the subtraction and only then bound their remainder. With
$\eta=\widehat q^{\,2}/q^2$ as before, the simplex integrals of the fundamental loop
are
\begin{align}
 C={}&c_B(\om)\int_{\mathcal S}
  \bigl[(2zq+(1-2y)p)_-\Delta^{\om-1}\notag\\
  &\qquad+(1-\om)(zq-yp)_-(zq+(1-y)p)_-((z-1)q-yp)_+\Delta^{\om-2}\bigr],\notag\\
 E={}&c_B(\om)\int_{\mathcal S}(zq-yp)_-(zq+(1-y)p)_-
  \left[\om\Delta^{\om-1}
       +(1-\om)(1-z)^2\widehat q^{\,2}\Delta^{\om-2}\right],
 \label{eq:rw-CE-simplex}
\end{align}
where $\Delta=xyp^2+xzq^2+yz(q+p)^2$ and
$\int_{\mathcal S}$ includes
$\delta(1-x-y-z)\dd x\dd y\dd z$.
The formula for $E$ keeps both the variance of the fundamental loop momentum,
which gives the term proportional to $\om$, and its shifted mean,
which gives the term with $(1-z)^2$.

\subsubsection{Matching the hard and source-soft terms}

We perform the hard expansion with the finite beta functional
\begin{equation}
 \Phi_{\alpha,n}[t^j(1-t)^m]
 =\frac{\Gamma(\alpha-\om-n)}{(4\pi)^{1+\om}\Gamma(\alpha)}
  (q^2)^{\om+n-\alpha}
 \mathrm B(1+\om+n-\alpha+j,\om+n+m).
 \label{eq:rw-hard-beta}
\end{equation}
At relative degree two the source numerator is
$-p^2k_-^2/(k^2)^3-2p_-k_-(k\cdot p)/(k^2)^3
+4k_-^2(k\cdot p)^2/(k^2)^4$, and keeping the full Wick variance we
find
\begin{equation}
 E_{{\rm hard},2}\big|_{\rm pole}
      =\frac{p_-^2(1-\eta)\eta}{12\pi\om}(q^2)^{\om-1},\qquad\qquad
 C_{{\rm hard},2}\big|_{\rm pole}
   =\frac{p_-^2q_+\eta}{12\pi\om}(q^2)^{\om-2}.
 \label{eq:rw-CE-hard-poles}
\end{equation}
For $E$, for example, the three residues are, in units of $1/(4\pi\om)$,
$\widehat q^{\,2}q_-^2/(q^2)^3$,
$\widehat q^{\,2}q_-(q\cdot p)/(q^2)^3-
\widehat q^{\,2}p_-/[2(q^2)^2]$, and
$\widehat q^{\,2}[p^2q_-^2/2+2p_-q_-(q\cdot p)]/[3(q^2)^3]
-\widehat q^{\,2}p_-^2/[4(q^2)^2]$.
Combined with the coefficients $-p^2,-2p_-,4$ they give
$p_-^2q_-q_+\widehat q^{\,2}/[3(q^2)^3]$, and the cancellation takes
place in the finite beta sum. The source-soft partner of this pole
has the opposite residue but a different scale factor $(p^2)^\om$,
and so it must be kept.

In the source-soft expansion the scalar, vector and rank-two
bubbles are $\mathcal I(p)$, $-p\,\mathcal I(p)/2$ and
\eqref{eq:rw-soft-tensor}, so the leading source-soft terms of $E$
and $C$ are $\eta\,\mathcal I(p)$ and $-q_+\mathcal I(p)/q^2$, and at
relative degree two they are
\begin{align}
 E_{{\rm soft},2}&=-\frac{\mathcal I(p)}{2(3+2\om)}\left\{
 \frac{p^2}{q^2}\left[1+\om-\frac{2(1-\eta)\eta}{\om}\right]
       -\frac{4(2+\om)\eta(q\cdot p)^2}{(q^2)^2}\right\},\notag\\
 C_{{\rm soft},2}&=\frac{\mathcal I(p)}{2(3+2\om)}\left\{
 \frac{p^2q_+(\om+2\eta)}{\om(q^2)^2}
       +\frac{2(2+\om)(q\cdot p)p_+}{(q^2)^2}
       -\frac{4(2+\om)q_+(q\cdot p)^2}{(q^2)^3}\right\}.
 \label{eq:rw-CE-soft-second}
\end{align}
In the grouped remainder $E^2-(2q+p)_-CE$ the leading term is
$(2\eta-\eta^2)\mathcal I(p)^2$, and the contribution enhanced by
$1/\om$ at relative degree two, with both cross terms included, is
\begin{equation}
 \begin{gathered}
 (E^2-(2q+p)_-CE)_{2,\mathrm{enh}}
       =\frac{2p^2\mathcal I(p)^2(1-\eta)^2\eta}{\om(3+2\om)q^2},\\
 \frac1{\Omega_{D-1}}\int_{S^{D-1}}\dd\Omega\,(1-\eta)^2\eta
       =\frac{8(D-2)}{D(D+2)(D+4)}.
 \end{gathered}
 \label{eq:rw-CE-moving}
\end{equation}
By~\eqref{eq:gauge-bubbles} its scale factor is
$\om b_\om^2p_-^4(p^2)^{2\om-1}/[2(1+2\om)^2(3+2\om)q^2]$, and at $D=d$
the normalised angular integral is $2\om/[(1+\om)(2+\om)(3+\om)]$.
The radial integral gives the denominator $2\om+\eps$, which is
regular at $\eps=0$ for fixed $\om$, so its finite part has no
additional dimension derivative, and including $b_\om^{-2}$ leaves
$O(\om)$. The preceding denominator $2\om+\eps-2$ is regular near the
final limit.

The product of a hard and a source-soft term has a UV pole
in $\eps$ at total relative degree two. At that degree at most one of
the two coefficients has a $1/\om$ enhancement, so the residue, its first $D$ derivative and the derivatives of the finite
prefactor are at most $O(1/\om)$ before we multiply by $b_\om^{-2}$,
and the result again vanishes. In this derivative the variance of the fundamental loop $\om$ is held fixed. Two enhanced coefficients first meet at the UV-convergent degree four, so their normalised
$\eta^2$ integral $(D-2)/(D+2)$ needs no dimension derivative.

\subsubsection{The finite remainder}

The pole terms are now isolated, but an expansion valid at fixed
momentum need not control the integrated tail or the collision
regions, so we check these regions with the exact simplex
expressions. We set $t=x/(x+y)$ and
$\vartheta=t(1-t)p^2/[tq^2+(1-t)(q+p)^2]$ in them, and for integers
$n$ and $j$ the common connection is
\begin{align}
 &\frac{\Gamma(\om+j+n)\Gamma(\om+j-1)}
         {\Gamma(2\om+2j+n-1)}
      (1-\vartheta)^{-\om-j-n}\notag\\
 &\quad+\frac{\vartheta^{\om+j-1}}{1-\om-j}
 {}_2F_1(2\om+2j+n-1,1;\om+j;\vartheta).
 \label{eq:rw-connection}
\end{align}
For $C$ the values of $n$ are $0,1$ at $j=1$ and $1,2,3$ at $j=0$,
and for $E$ they are $0,1,2$ and $2,3,4$, respectively, so there is
no term with $j=0$ and $n=0$. The hard residues are $-(n-1)$ for
$j=0,n\geq2$ and $+1$ for $j=1$, and the source-soft partners have
the opposite residues. Pairing each hard term with its source-soft
partner therefore gives differences of powers such as
$(X^\om-Y^\om)/\om$, which are bounded by logarithms in the last
limit.

For $|q|>4|p|$ we have $\vartheta<1/36$ uniformly, and the factor
$t(1-t)$ in the combined $j=0$ numerator controls the parameter
endpoints. After the hard and source-soft terms through degree two
are subtracted, the tails of $E$ and $C$ are bounded by
$r^{2\om-3}$ and $r^{2\om-4}$. The weighted mixed radial tail has
power $-2+2\om-\eps$, and the first allowed hard--hard term, of spin
four, has power $-3+2\om-\eps$, so both are integrable.

At either external collision the integrand grows at most
logarithmically, with radial weight $r^{1-\eps}\dd r$. For a
correlated collision we split the physical radius at
$\sqrt{\widehat q^{\,2}}$. The inner region is then bounded by its
area times logarithms and the outer region by
$\widehat q^{\,2}/r_{\rm phys}^2$, so their integral over the physical
plane is $O((\widehat q^{\,2})^\nu)$ for any fixed $\nu<1$. The
normalised transverse endpoint and its first dimension derivative are
finite, so this region introduces no further inverse power of $\om$.
Together with the pole subtractions, these bounds on the finite
domains prove
\begin{equation}
 \lim_{\rm DDR}\Pi_2=0.
 \label{eq:rw-scalar-double-zero}
\end{equation}
\section{The Ward identities on matter lines}
\label{app:local}

In this appendix we derive the results of section~\ref{sec:local}. In
appendix~\ref{app:local-ingredients} we derive the scalar breaking term
and show which changes of the stress tensor charge conjugation allows. In appendix~\ref{app:local-D} we
carry out the first-order calculation for the auxiliary field $D$ in
detail, in appendix~\ref{app:local-other} we show what changes for the
other fields without derivative couplings, and in
appendix~\ref{app:local-gauge} we treat the gauge field, including the
gauge-fixing term. Appendix~\ref{app:local-coverage} counts the terms
with four or more matter fields.

\subsection{The source and charge conjugation}
\label{app:local-ingredients}

Since every interaction without derivatives has total holomorphic
weight one, its coordinate variation combines with the equations of
motion of the matter and induced fields. Carrying out this cancellation
with the potential and $hA$ vertices of the action leaves
$-|\widehat\nabla H|^2$ in the scalar trace, the breaking
term~\eqref{eq:local-Y-scalar}, whose free vertex has
physical-plane trace $-\widehat k^{\,2}$, the tree-level
residual~\eqref{eq:local-tree-residual}. The variation of the fields
inside the source term itself is of order $h\varepsilon$ and enters only
the identity with two stress tensors.

Charge conjugation decides which quadratic changes of the stress
tensor these amplitudes can test. It exchanges $H$ with $H^\dagger$ and
$\lambda_L$ with $\bar\lambda_L$, with $A_\mu\to-A_\mu^{\rm T}$, and so
reverses the direction of a matter line. On the vertex of a bilinear operator between an incoming
$H$ (or $\lambda_L$) of momentum $k$ and an outgoing one of momentum
$l$, it acts by $(k,l)\to(-l,-k)$ at fixed $p=l-k$, with an extra sign
for $\lambda_L$ from the Grassmann order of $\bar\lambda_L$ and
$\lambda_L$. The vertices of the bilinears of dimension two and spin
two separate as
\begin{equation}
 \begin{array}{c|c|c}
  &\text{even under line reversal}&\text{odd under line reversal}\\ \hline
    H^\dagger H&k_-l_-,\ -\tfrac12p_-^2&-\tfrac12p_-(k+l)_-\\
  \bar\lambda_L\lambda_L&\ii(k+l)_-&\ii p_-
 \end{array}
 \label{eq:local-reversal-vertices}
\end{equation}
The even entries are the vertices of the scalar kinetic term
$(\nabla_-H^\dagger)\nabla_-H$, of the improvement $\partial_-^2U$ and of
the fermion kinetic term, and the odd entries, up to normalisation,
those of the derivatives of the number currents,
$\partial_-(H^\dagger\nabla_-H-(\nabla_-H^\dagger)H)$ and
$\partial_-(\bar\lambda_L\lambda_L)$. Charge conjugation is a
symmetry of the whole calculation: the $hA$ and $hAA$ vertices, the sums over
components, the induced propagators~\eqref{eq:G0} and the subtractions all respect
it. Since the source is even and an internal singlet, its regular quadratic changes are exactly those in~\eqref{eq:quadratic-changes}. With the vertices amputated on the
$H$ and $\lambda_L$ lines, as in~\eqref{eq:open-residuals},
multiplying the even vertices by $p_+$ gives the
shifts~\eqref{eq:scalar-detector}.

\subsection{The auxiliary field}
\label{app:local-D}

We now carry out the first-order identity for $D$, the graphs (a) and
(b) of Fig.~\ref{fig:local-probes}. Its source kernel, the fundamental
loop with the source in Fig.~\ref{fig:local-probes}(b), is
$K_{hD}=-8\Nf M$, with the triangle $M$ of~\eqref{eq:M}
by~\eqref{eq:D-kernels}. Contracting the stress vertex of $M$ with
$p_+$ by~\eqref{eq:local-tree-propagators} at the momenta $k$ and $k+p$
of its two scalar lines, and shifting the loop momentum, we find
\begin{equation}
 p_+M(q,p)=\tfrac12q_-b_\om(q^2)^{\om-1}
 -\tfrac12(q+p)_-b_\om((q+p)^2)^{\om-1}+p_-E_0,
 \label{eq:D-p-triangle}
\end{equation}
where the first two terms come from $\ip dk\,k_\mu/[k^2(k-q)^2]=\tfrac12q_\mu b_\om(q^2)^{\om-1}$
and the last is the triangle with the complementary square of its loop
momentum,
\begin{equation}
 E_0(q,p)=\ip d k\frac{\widehat k^{\,2}}{k^2(k+p)^2(k-q)^2}.
 \label{eq:local-E0}
\end{equation}
With $G_D^{-1}=2\Nf b_\om(q^2)^{\om-1}$ from~\eqref{eq:G0}, this gives
the kernel identity~\eqref{eq:D-kernel-identity}. In $M$ and $E_0$ the letter $k$ is the loop momentum of the
fundamental loop, and in the graphs (a)--(c) it is the momentum of the
external $H$.

Up to the factor of the two $H^\dagger DH$ vertices, common to (a),
(b) and (c), the graph (a) contains
$4G_D(q)(k-q)_-(l-q)_-/[(k-q)^2(l-q)^2]$, and
by~\eqref{eq:local-tree-propagators} at $k-q$ and $l-q$, with
$\widehat{(k-q)}^{\,2}=\widehat q^{\,2}$, its contraction with $p_+$
leaves the weight factors $(k-q)_-$ and $-(l-q)_-$ of the matter line in
front of the self-energy integrands at $k$ and at $l$. The graph (b)
contains $2G_D(q)K_{hD}G_D(q+p)/(k-q)^2$, and
by~\eqref{eq:D-kernel-identity}, after the shift $q\to q-p$ in its
second term, it leaves the factors $(q+p)_-$ and $-(q-p)_-$ of the
induced line. Since $H^\dagger DH$ has total weight one, these add up to
$l_-$ and $-k_-$, which gives~\eqref{eq:D-residual}. Its first term is
$2l_-$ times the self-energy integral at $k$ minus $2k_-$ times that at
$l$, the first-order part of $2[k_-\Gamma_B(l)-l_-\Gamma_B(k)]$, and the
graphs (a) and (b) enter $\Gamma_{h,B}$ with a plus sign,
because they are the source derivative of the self-energy graph and the
source derivative of a propagator carries a minus sign.

\paragraph{One induced line.} The second term of~\eqref{eq:D-residual} is
\begin{equation}
 \frac{2p_-}{\Nf b_\om}\int_q^{(D)}(q^2)^{1-\om}
 \frac{\widehat q^{\,2}}{(k-q)^2(l-q)^2}.
 \label{eq:D-single}
\end{equation}
The factor $b_\om^{-1}=O(\om)$ can only be compensated by a pole $1/\om$
of the integral over $q$, and near two dimensions such a pole can only come
from a matter line that becomes soft, at $q=k$ or $q=l$, where it gives
$1/(4\pi\om)$ multiplied by the rest of the integrand at that point, as
in~\eqref{eq:triangle-soft-limit}. Since the external momenta lie in the physical
plane, $\widehat q^{\,2}=\widehat{(q-k)}^{\,2}$ vanishes at $q=k$, and
likewise at $q=l$, so these regions give no pole. At $q=0$ the induced
propagator vanishes. In the UV the factor $(q^2)^{-\om}$ of the induced
propagator cancels the $2\om$ additional dimensions of the
measure~\eqref{eq:measure}, so the degree of divergence is $2-\eps$ for
every $\om$ and the only pole is the UV pole in $\eps$. The factor
$\widehat q^{\,2}$ counts as $q^2$ in this degree, and integrating it
over the $D-2$ complementary directions multiplies the integral by a
factor proportional to $D-2$. Its $\eps$ derivative, multiplied by the
UV pole, leaves a bounded term after the subtraction. The finite part
is therefore bounded as $\om\to0$, and the factor $b_\om^{-1}$
makes~\eqref{eq:D-single} vanish in the DDR limit. The two soft points
$q=k$ and $q=l$ are distinct because $p\neq0$.

\paragraph{Two induced lines.} The third term of~\eqref{eq:D-residual} is
\begin{equation}
 -\frac{4p_-}{\Nf b_\om^2}\,J,\qquad\qquad
 J=\int_q^{(D)}\frac{(q^2)^{1-\om}((q+p)^2)^{1-\om}}{(k-q)^2}\,E_0(q,p).
 \label{eq:D-J}
\end{equation}
Since $b_\om^{-2}=O(\om^2)$, it vanishes in the DDR limit unless the
finite part of $J$ grows as $1/\om^2$, and we now show that it grows at
most as $1/\om$. With the Feynman parameters and the $\Delta$
of~\eqref{eq:rw-CE-simplex},
\begin{equation}
 E_0=c_B(\om)\int_{\mathcal S}
 [\om\Delta^{\om-1}+(1-\om)z^2\widehat q^{\,2}\Delta^{\om-2}].
 \label{eq:local-simplex}
\end{equation}
At physical $q$ the second term is absent and $E_0=O(\om)$. Away from
the physical plane the corner $z=1$, where the line $k-q$ of the
fundamental loop is soft, gives a pole,
\begin{equation}
 E_0=\frac{\widehat q^{\,2}}{4\pi\om\,q^2(q+p)^2}+O(1),
 \label{eq:D-E0-corner}
\end{equation}
so every $1/\om$ of $E_0$ comes with $\widehat q^{\,2}$. The regions of
the integral in~\eqref{eq:D-J} are as follows.

\begin{enumerate}
\item The matter line becomes soft at $q=k$. This gives $1/(4\pi\om)$
times the rest of the integrand at $q=k$,
\begin{equation}
 J\supset\frac{(k^2)^{1-\om}(l^2)^{1-\om}}{4\pi\om}\,E_0(k,p)=O(1),
 \label{eq:D-matter-soft}
\end{equation}
since $k$ is physical and $E_0(k,p)=O(\om)$.
\item At $q=0$ and $q=-p$ one of the induced propagators vanishes, and
this factor removes the denominators $q^2$ and $(q+p)^2$
of~\eqref{eq:D-E0-corner}, so these regions give no pole.
\item At finite $q$ the pole~\eqref{eq:D-E0-corner} carries
$\widehat q^{\,2}$, and integrating it over the $D-2$ complementary
directions of $q$, as below~\eqref{eq:D-single}, gives a factor
$D-2=2\om-\eps$, which cancels the $1/\om$, so the result is $O(1)$.
\item At large $q$ the fundamental loop of $E_0$ has two regions. Where
its loop momentum stays of order $p$, we expand the line $k-q$ of the
fundamental loop and find
\begin{equation}
 \begin{gathered}
 E_0=\frac1{q^2}\Bigl(1-\frac{q\cdot p}{q^2}\Bigr)\ip dk\frac{\widehat k^{\,2}}{k^2(k+p)^2}
 +\frac{4q_mq_n}{q^6}\ip dk\frac{k_mk_n\widehat k^{\,2}}{k^2(k+p)^2}+\dots,\\
 \ip dk\frac{\widehat k^{\,2}}{k^2(k+p)^2}=-c_B(\om)(p^2)^\om\mathrm B(1+\om,1+\om)
 \longrightarrow-\frac1{4\pi}.
 \end{gathered}
 \label{eq:D-soft-expansion}
\end{equation}
The tensor integral is
\begin{align}
 \ip d k\frac{k_mk_n\widehat k^{\,2}}{k^2(k+p)^2}
 ={}&c_B(\om)(p^2)^{1+\om}\frac{\mathrm B(2+\om,2+\om)}{2(1+\om)}
 \left(\frac{\widehat\delta_{d,mn}}{\om}+\delta_{d,mn}\right)\notag\\
 &-c_B(\om)(p^2)^\om\mathrm B(3+\om,1+\om)\,p_mp_n,
 \label{eq:local-H}
\end{align}
and its pole at $\om=0$, $p^2\widehat\delta_{d,mn}/(48\pi\om)$, lies in
the complementary components only. Multiplied by the outer factor of~\eqref{eq:D-J}, the leading term
of~\eqref{eq:D-soft-expansion} is a pure power and gives no pole, while
the terms of relative order $1/q^2$ give a radial pole $1/(2\om+\eps)$,
whose finite part is $1/(2\om)$ by~\eqref{eq:moving-finite-part}. The angular
average $q_mq_n\to q^2\delta_{mn}/D$ over the $D$ directions of $q$
contracts~\eqref{eq:local-H} with the metric of these directions. At
$\eps=0$ this is the full trace of~\eqref{eq:local-H}, which vanishes,
and at $\eps\neq0$ the $\eps$ directions leave a term of order
$\eps/\om$, which the finite part~\eqref{eq:moving-finite-part} discards. The other
terms of relative order $1/q^2$, from the expansion of the outer factor
and from $q\cdot p/q^2$, add up to $k\cdot l$ times the scalar integral
in~\eqref{eq:D-soft-expansion}, so this region gives
$-k\cdot l/(16\pi^2\om)+O(1)$. Where the loop momentum of $E_0$ is of
order $q$,
\begin{equation}
 E_0=c_B(\om)(q^2)^{\om-1}\frac{\Gamma(1+\om)^2}{\Gamma(1+2\om)}
 \Bigl(1+\frac{1-\om}{\om}\,\frac{\widehat q^{\,2}}{q^2}\Bigr)+\dots,
 \label{eq:D-hard}
\end{equation}
and the outer powers combine into a UV pole $1/\eps$,
and by~\eqref{eq:finite-part-product} the finite part keeps the $\eps$
derivative of its coefficient. In the term with $\widehat q^{\,2}/(\om
q^2)$ the normalised angular integral $I[\eta]=(D-2)/D$
of~\eqref{eq:rw-angular} gives $(2\om-\eps)/(D\om)$, whose $\eps$ derivative is of order
$1/\om$, so this region also gives at most $1/\om$.
\end{enumerate}
No region gives more than $1/\om$, so the finite part of $J$ is
$O(1/\om)$ and~\eqref{eq:D-J} is $O(\om)$. The breaking terms of $D$
vanish in the DDR limit.

\subsection{The other fields without derivative couplings}
\label{app:local-other}

The fields $\phi$, $\psi_L$ and $\psi_R$ couple to the matter lines
without derivatives, through the Yukawa, gaugino and potential vertices
of~\eqref{eq:SH}. Which matter line runs between the two vertices of an
induced line depends on the field: $H$ for $D$, $\lambda_L$ for
$\psi_R$ and $\lambda_R$ for $\psi_L$ on the $H$ line, and $H$ for
$\psi_R$ and $\lambda_R$ for $\phi$ on the $\lambda_L$ line, while
$\phi$ joins the $H$ line only through the vertex
$H^\dagger\phi\phi H$ of the potential.

With one induced line the breaking term is again the complementary
square between the two matter propagators. For an internal $\lambda_L$,
\eqref{eq:fermion-chirality-tree} at $k-q$ and $l-q$ gives
$-\ii p_-\widehat q^{\,2}/[(k-q)^2(l-q)^2]$, the same complementary square as in~\eqref{eq:D-residual}. For an internal $\lambda_R$, which has no stress
vertex, the regulated inverse propagator differs from its
two-dimensional form by the defect $\ii\widehat k^{\,2}/k_+$, and the
neighbouring propagators cancel the inverse null components, leaving a
numerator proportional to $\widehat q^{\,2}(l^2-k^2)/(k^2l^2)$ at the
internal momenta. Only the induced propagator changes, and every
induced propagator in~\eqref{eq:G0} carries $(q^2)^{-\om}$, so the
counting below~\eqref{eq:D-single} applies without change. The vertex
$H^\dagger\phi\phi H$ gives a tadpole, and tadpoles with one potential
or gauge vertex and no source are scaleless. Inserting the source on
their induced line gives terms with two induced lines, which we treat
next.

With two induced lines the source sits on the induced kernel between
them, and besides $E_0$ the kernels contain
\begin{equation}
 C_{\hat{\ }}=\ip d k
 \frac{\widehat k^{\,2}(k-q)_+}{k^2(k+p)^2(k-q)^2}.
 \label{eq:local-Chat}
\end{equation}
The breaking insertion of an induced kernel is the difference between
its coordinate variation and $\ii p_+K_h/2$. With the exact inverses
of the original induced propagators we find
\begin{align}
  \mathcal Y_R&=-4\Nf(2q+p)_-p_-E_0
 -2\Nf b_\om(2q+p)_-\widehat q^{\,2}
 \left[\frac{((q+p)^2)^{\om-1}}{(q+p)_+}-\frac{(q^2)^{\om-1}}{q_+}\right],
 \notag\\
 \mathcal Y_L&=4\Nf\left\{-\frac{b_\om\om}{1+2\om}\Delta_\om
                         +2p_-C_{\hat{\ }}\right\},\notag\\
 \mathcal Y_\phi&=\ii \Nf\left\{
 \frac{b_\om\om(2q+p)_-}{1+2\om}\Delta_\om
              -2(2q+p)_-p_-C_{\hat{\ }}+4p_+E\right\},\notag\\
 \Delta_\om&=\bigl[(q+p)^2+\widehat q^{\,2}\bigr]((q+p)^2)^{\om-1}
   -\bigl[q^2+\widehat q^{\,2}\bigr](q^2)^{\om-1} .
 \label{eq:local-B}
\end{align}
Here $E$ is the integral of~\eqref{eq:CE}, defined with the
subtraction from the potential vertex. The exact inverses matter. For example, the bubble in this reduction is $-b_\om(q^2)^\om(1+\om q_+q_-/q^2)/[2(1+2\om)]$, and the second term of $\mathcal Y_R$ is part of the resulting inverse, which would be lost if the bubble were projected before inversion.
The inverse null components in~\eqref{eq:local-B} cancel against the neighbouring propagators before the outer integration. In the
Feynman parameters of~\eqref{eq:local-simplex},
\begin{equation}
 C_{\hat{\ }}=c_B(\om)\int_{\mathcal S}((z-1)q-yp)_+
 [\om\Delta^{\om-1}+(1-\om)z^2\widehat q^{\,2}\Delta^{\om-2}],
 \label{eq:local-simplex-other}
\end{equation}
and $E$ is given in~\eqref{eq:rw-CE-simplex}.
At fixed nonexceptional physical $q$, all these breakings are $O(\om)$,
but this pointwise bound does not control the outer integral.

The regions of the outer integral are those
of~\eqref{eq:D-matter-soft}--\eqref{eq:D-hard}, with fewer enhancements. A matter line that becomes soft gives
$1/\om$ only if it is a scalar $H$, which happens for $D$ on the $H$
line and for $\psi_R$ on the $\lambda_L$ line. There the residue
contains $\mathcal Y_R$ at physical $q=k$, which is $O(\om)$ as for $D$.
A soft fermion line goes as $1/(k-q)_+$, which is integrable, and the
vertex $H^\dagger\phi\phi H$ has no internal matter line at all, so its
graph depends only on $p$, and in the DDR limit its breaking term can only
be a number times $p_+p_-^2$, the improvement shift $z_U$
of~\eqref{eq:scalar-detector}. Its vanishing is what keeps $\phi$ from
imitating an improvement. At
fixed $q$ only $E_0$ has a pole, from the corner $z=1$, because the
numerators of $C_{\hat{\ }}$ and $E$ in~\eqref{eq:local-simplex-other}
and~\eqref{eq:rw-CE-simplex} vanish there. The second term of $\mathcal Y_R$ carries
$b_\om\widehat q^{\,2}$, so against $b_\om^{-2}$ it counts as a term
with one induced line and a complementary square, and the counting
below~\eqref{eq:D-single} applies. The terms with $\Delta_\om$ in
$\mathcal Y_L$ and $\mathcal Y_\phi$ have the coefficient
$b_\om\om=O(1)$, so with the two induced lines they are $O(\om^2)$
before the outer integral. In the UV every induced propagator carries
$(q^2)^{-\om}$, so the same moving and fixed poles appear as for $D$.
The chiral numerators raise the degree, and the expansion at large $q$
involves tensor integrals of higher rank than~\eqref{eq:local-H}. Their
poles at $\om=0$ again lie in the complementary components only: after
the shift of the loop momentum, which leaves its complementary
components unchanged, symmetric integration either contracts
$\widehat k^{\,2}$ with itself, which gives $d-2=2\om$ and cancels the
pole, or ties it to the outer indices with a complementary
$\widehat\delta_{d,mn}$. Contracted with $q$, this gives
$\widehat q^{\,2}$, and the angular factor $(D-2)/D$
cancels a factor $1/\om$ as for $D$. Subtracting through relative hard
degree two leaves radial power $-2-\eps$ in the common hard region and
$-2-2\om-\eps$ in the source-soft region, and the fermion amplitudes
converge at least as well. These breaking terms also vanish
in the DDR limit.

\subsection{The gauge field}
\label{app:local-gauge}

The gauge field differs from the other fields in two ways: the local
coordinate change also varies its nonlocal gauge fixing, and the pole
of its breaking insertion does not vanish at physical momentum. We take
them in this order.

\paragraph{The gauge-fixing term.}
\label{app:gauge-fixing}
The local coordinate change varies the nonlocal operator
$\mathcal K$ of the gauge-fixing term~\eqref{eq:gauge-fixing}, which
together with its ghost term is the BRST variation of the gauge fermion
$\Psi=\zeta\Nf\tr\int\bar c\,\mathcal K(\ii\partial\cdot A+\xi b/2)$
once the Nakanishi--Lautrup field $b$ is integrated out~\cite{BRST}. We take $c$, $\bar c$ and $b$ to be
coordinate scalars, and the transformation then commutes with BRST,
since~\eqref{eq:coordinate-A} is the Lie derivative of a connection.
Integrating by parts in the $\bar c$ variation and replacing $b$ by
its conditional Gaussian mean $b=-\ii\partial\cdot A/\xi$, we find
\begin{align}
 \delta\Psi&=\ii\zeta\Nf\tr\int\bar c\,\mathcal Z,\notag\\
 \mathcal Z&=\mathcal K\bigl[(\partial_\mu\varepsilon)
       (\partial_-A_\mu+\partial_\mu A_-)
       +(\partial^2\varepsilon)A_-\bigr]\notag\\
 &\quad+\tfrac12[\mathcal K,\varepsilon]\partial_-\partial\cdot A
       -\tfrac12(\partial_-\varepsilon)\mathcal K\partial\cdot A.
 \label{eq:gf-Z}
\end{align}
The commutator term records that multiplication by the local
parameter $\varepsilon$ does not commute with $\mathcal K$, and for
this nonlocal gauge fixing it must be kept.

On an open pair of charged fields, the BRST identity
$\langle I\,s\delta\Psi\rangle=-\langle(sI)\delta\Psi\rangle$
moves the variation onto the external fields, and the inverse of the
ghost operator then turns it into a gauge transformation with
parameter
\begin{equation}
  \Lambda=(\partial^2)^{-1}\mathcal K^{-1}\mathcal Z,\qquad\qquad
 \Lambda(p+q)=\varepsilon(p)\Lambda^\mu(p,q)A_\mu(q),
 \label{eq:gf-Omega}
\end{equation}
where the coefficient of the gauge field is
\begin{equation}
 \Lambda_\mu=\frac{q_-p_\mu+[(q+p)\cdot p]n_{-,\mu}
       +\tfrac12\bigl[q_--(q+p)_-\bigl(q^2/(q+p)^2\bigr)^{\om-1}\bigr]q_\mu}{(q+p)^2}.
 \label{eq:gf-C}
\end{equation}
Attaching the gauge vertex of the scalar action to the external $H$
line and amputating, we find
\begin{equation}
 -\ii E_B
  =\frac{\Nc}{4\Nf b_\om}\int_q^{(D)}(q^2)^{-\om}\Lambda^\mu
 \left[\frac{l^2(2k-q)_\mu}{(k-q)^2}
       -\frac{k^2(2l+q)_\mu}{(l+q)^2}\right].
 \label{eq:gf-open}
\end{equation}
The integral has two regions in which the internal $H$ line is soft. Both have residue $1/(4\pi\om)$, and the sum of their
numerators tends to $l^2k_--k^2l_-$, so they compensate the small
factor $b_\om^{-1}$. The region $q=-p$ adds nothing,
because the bracket in~\eqref{eq:gf-open} vanishes there. When $l=-k$
the two soft regions coincide and their denominators add: the bracket
becomes $2k^2(2k-q)_\mu/(k-q)^2$, which has a simple pole,
and~\eqref{eq:gf-result} is unchanged.

Before the outer subtraction we must also check the UV
region. There the angular contraction is
$q\cdot\Lambda=p_-[-1/2+(1+\om)/D]=\eps p_-/(2D)$,
and the finite dimension derivative leaves
$-(k^2+l^2)p_-/(8\pi)$ before multiplication by $b_\om^{-1}$.
Since this term is bounded, it disappears as $\om\to0$, and only the
two matter-soft contributions remain, which
gives~\eqref{eq:gf-result}.
Two momentum configurations separate the three
changes~\eqref{eq:quadratic-changes},
\begin{equation}
 (k,l)=\bigl((1,0),(1,1)\bigr)\quad\text{and}\quad
 (k,l)=\bigl((2,1),(3,0)\bigr),
 \label{eq:local-probe-momenta}
\end{equation}
with components $(k_1,k_2)$ in the physical plane. The ratio
$k_-l_-/p_-^2$ is $-1+\ii$ in the first and $-\tfrac32(1+2\ii)$ in the
second, so the scalar shifts~\eqref{eq:scalar-detector} vanish at both
only if $z_B=z_U=0$, and the fermion shift at the first only if
$z_F=0$. At these configurations $\lim_{\rm DDR}(-\ii E_B)$ equals
$\Nc(1+\ii)/(8\Nf)$ and $\Nc(3-9\ii)/(8\Nf)$.
For the $\lambda_L$ pair the bracket is instead
$l_+(k-q)_-/(k-q)^2-k_+(l+q)_-/(l+q)^2$. Its chiral numerators
vanish at both matter-soft points, the bracket vanishes at $q=-p$ as
well, and the UV finite part is again bounded before
$b_\om^{-1}$, so $\lim_{\rm DDR}E_F=0$. These are the two values
used in~\eqref{eq:local-open-results}.

\paragraph{The breaking insertions.} With one induced line the gauge
field adds the terms in $\widehat A$ of the kinetic insertion
$-|\widehat\nabla H|^2$ outside the plane, and the $hA$ vertex is included in
the same sum. The
counting below~\eqref{eq:D-single} applies to it unchanged.

With two induced lines the transverse kernel of the gauge field is
$2\Nf b_\om(q^2)^\om P_q$. Writing the source indices as
$A_m(-q-p)K_{mn}(q+p,q)A_n(q)$ reverses their order relative to the
matter triangle, which has $q$ first. With this transposition, and
with all $hA$ and $hAA$ vertices kept, the pole of the gauge breaking insertion
is~\eqref{eq:local-BA}, nonzero even when $q$ is physical. The open scalar
amplitude contains the two orderings of the gauge vertices and the
seagull, and their combined leading hard term is proportional to
$P_q$. Contracted with~\eqref{eq:local-BA}, it gives the factor
$(D-2)(1-1/D)$, which vanishes at $D=2$ but has first dimension
derivative $1/2$. This derivative contributes to the finite part of
the fixed pole and must be kept. Combined with the moving divisor
$2\om+\eps$, it again leaves at most $1/\om$ before $b_\om^{-2}$.
The complementary contraction of~\eqref{eq:rw-soft-tensor} includes the
scalar-potential seagull. On the $\lambda_L$ line the two vertex
orderings cancel the leading odd $1/|q|$ term, and the remaining
second-order fundamental-loop integral is strictly radially
integrable, so it cannot produce a second moving logarithmic
enhancement.

With the results for $D$, for the other fields and for the gauge field,
no region leaves the $1/\om^2$ that would be needed to compensate the
two induced coefficients, and no soft matter line compensates the
single coefficient of one induced line, so
\begin{equation}
 \lim_{\rm DDR}\mathcal Y_B(k,l)
 =\lim_{\rm DDR}\mathcal Y_F(k,l)=0
 \label{eq:local-zero}
\end{equation}
at fixed physical momenta with $k$, $l$ and $p$ nonzero. The estimates
use only that the external momenta lie in the physical plane and that
the soft regions at $q=0$ and $-p$ and those of the matter lines are
separate.

\subsection{Terms with four or more matter fields}
\label{app:local-coverage}

A test on a single matter line cannot see terms in the stress tensor
with four or more matter fields, such as $U(\nabla_-H^\dagger)\nabla_-H$,
which has the dimension and spin of $\mathcal T$ because $H$ has
dimension zero, so we count them separately. In the operator to which
the source couples, such terms are generated from the bilinear source
by connected trees of the induced theory, in which a fundamental loop
is a vertex, as in~\eqref{eq:ribbon-count}. With four matter legs there are two, drawn here for
$D$,
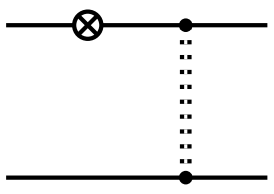
\begin{equation}
 \begin{tikzpicture}[baseline=-0.5ex,x=.72cm,y=.72cm]
  \draw[hyp scalar] (-1.2,.7)--(1.2,.7);
  \draw[hyp scalar] (-1.2,-.7)--(1.2,-.7);
  \draw[aux] (.45,.7)--(.45,-.7);
  \vins{.45,.7}\vins{.45,-.7}\tins{-.45,.7}
 \end{tikzpicture}
 =O\Bigl(\frac{\om}{\Nf}\Bigr),\qquad\qquad
 
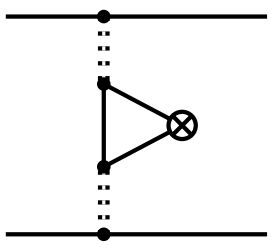
\begin{tikzpicture}[baseline=-0.5ex,x=.72cm,y=.72cm]
  \draw[hyp scalar] (-1.2,1)--(1.2,1);
  \draw[hyp scalar] (-1.2,-1)--(1.2,-1);
  \draw[aux] (-.3,1)--(-.3,.38);
  \draw[aux] (-.3,-1)--(-.3,-.38);
  \draw[hyp scalar] (-.3,.38)--(-.3,-.38)--(.42,0)--cycle;
  \vins{-.3,1}\vins{-.3,-1}\vins{-.3,.38}\vins{-.3,-.38}\tins{.42,0}
 \end{tikzpicture}
 =O\Bigl(\frac{\om}{\Nf}\Bigr).
 \label{eq:local-four-trees}
\end{equation}
In the first the source sits on one matter line, which an induced line
joins to the other, and in the second it sits on a fundamental loop
between two induced lines, the combination $G_0K_hG_0$. A tree with
$2m$ external matter legs joins $m$ matter lines, so it has $m-1$ more
induced lines than fundamental loops, one and none in the first tree
of~\eqref{eq:local-four-trees}, two and one in the second. Since each
fundamental loop brings one flavour trace and each induced line a
factor $\Nf^{-1}$, the tree is of order $\Nf^{1-m}$. Two such terms
paired freely at separated points have two coefficients and at most $m$
independent flavour sums, one for each closed matter loop, so that
\begin{equation}
 (\Nf^{1-m})^2\Nf^m=\Nf^{2-m},\qquad\qquad
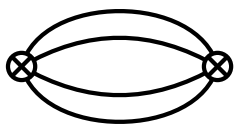
 \begin{tikzpicture}[baseline=-0.5ex,x=.72cm,y=.72cm]
  \draw[hyp scalar] (-.9,0) to[out=75,in=105] (.9,0);
  \draw[hyp scalar] (-.9,0) to[out=30,in=150] (.9,0);
  \draw[hyp scalar] (-.9,0) to[out=-30,in=-150] (.9,0);
  \draw[hyp scalar] (-.9,0) to[out=-75,in=-105] (.9,0);
  \tins{-.9,0}\tins{.9,0}
 \end{tikzpicture}
 \ \propto\ (\Nf^{-1})^2\Nf^2=\Nf^0,
 \label{eq:local-tree-count}
\end{equation}
where the pairing of two quartic terms, whose four $H$ lines close into
two flavour loops, is drawn on the right for $m=2$. Pairing terms of
different degree would need an internal contraction, which the
normal-product prescription removes, while a contraction already inside
a fundamental loop is part of a sourced kernel of lower degree. The
count by degree therefore applies to the source used in the diagram
calculation, with each term counted once. For closures with
interactions the count~\eqref{eq:ribbon-count} gives the same
restriction, with every surviving induced vertex bivalent, as
in~\eqref{eq:gaussian}.

Our order is $\Nf^0$, that of the induced terms in
Table~\ref{tab:stress}, so for $m\geq3$ these terms contribute below it,
and only $m=2$ needs a test, with the trees~\eqref{eq:local-four-trees}.
They have no outer integral. At generic momenta of the four matter legs
no induced momentum and no invariant of the matter triangle vanishes, so
the induced propagators are $O(\om/\Nf)$ by~\eqref{eq:G0}, and the
source kernel is at most $O(\Nf/\om)$, since the soft $H$ line of its
triangle gives at most the pole of~\eqref{eq:triangle-soft-limit}. The first
tree is therefore of order $\om/\Nf$, and so is the second,
$O(\om/\Nf)\,O(\Nf/\om)\,O(\om/\Nf)$, including their associated
contacts and endpoints. Both vanish in the DDR limit. A quartic change
of the stress tensor with a finite coefficient would add to the identity
with four matter legs a finite polynomial, as the changes
of~\eqref{eq:quadratic-changes} do in~\eqref{eq:scalar-detector}, and
nothing would be left to match it. At
fixed momenta the regulator limit can be taken in the amplitude itself.

\end{document}